\documentclass[11pt]{article}
\usepackage{zeroerror}
\running{Shannon capacity of finite graphs}
\title{Shannon Capacity of Finite Graphs: From Finite Codes to Product Laws}
\author{Siwei Chen \and Siqi Chen \and Ziheng Liang \and Shangqing Mao \and Junqi Zuoning}
\date{}
\hypersetup{pdftitle={Shannon Capacity of Finite Graphs: From Finite Codes to Product Laws},pdfauthor={Siwei Chen, Siqi Chen, Ziheng Liang, Shangqing Mao, Junqi Zuoning},pdfsubject={Zero-error information theory and graph powers}}
\newcommand{\al}[2]{\alpha_{#1}(#2)}
\newcommand{\Rate}[2]{R_{#1}(#2)}
\newcommand{\MaxR}[2]{M_{#1}(#2)}

\newcommand{\bad}{\mathcal{B}}
\newcommand{\zero}[1]{[ #1 ]_0}
\newcommand{\thmref}[1]{Theorem~\ref{#1}}
\newcommand{\att}{\mathcal S}

\newcommand{\gain}{\Lambda}
\newcommand{\af}{\alpha_{\mathrm f}}
\newcommand{\wit}{\mathsf W}
\newcommand{\bits}{\mathsf R_0}

\newcommand{\mx}[2]{G^{\str #1}\str H^{\str #2}}
\newcommand{\trackref}[1]{\par\smallskip\noindent{\raggedright\small\sffamily\color{slate}Proof files\enspace #1\par}}
\newcolumntype{Y}[1]{>{\raggedright\arraybackslash}p{#1}}
\newcommand{\Len}{\mathcal L}
\newcommand{\op}[1]{\operatorname{#1}}
\newcommand{\pow}[2]{#1^{\str #2}}
\newcommand{\D}[1]{\overline K_{#1}}
\newcommand{\fives}{\mathcal E}

\newcommand{\ZZd}{\ZZ^5}
\newcommand{\pr}{\mathcal P}
\newcommand{\mass}{\mu}
\newcommand{\chg}{\gamma}

\begin{document}
\articletop{Preprint}{Shannon Capacity of Finite Graphs:\\From Finite Codes to Product Laws}{%
Siwei Chen\textsuperscript{1}\quad Siqi Chen\textsuperscript{2}\quad
Ziheng Liang\textsuperscript{1}\quad Shangqing Mao\textsuperscript{1}\quad Junqi Zuoning\textsuperscript{1}}
\summary{How much can short zero-error codes tell us about Shannon capacity, and which patterns of finite-length behavior can occur? Write $\alpha_n(G)$ for the maximum code size at length $n$ and $T$ for the capacity of $G$.
We answer Question 5 of Alon and Lubetzky negatively for every fixed $k\ge3$. For any fixed $k\ge1$ and $\varepsilon>0$, at every sufficiently large order $N$ two connected graphs can agree on their first $k$ code sizes and their Lov\'asz number while their capacities differ by a factor greater than $N^{1/2-\varepsilon}$. The same pair exhibits this separation already at length $2k$ in the per-use rates.
We classify the possible sets of lengths attaining capacity. Every additive submonoid $S$ of the nonnegative integers occurs as $\{n:\alpha_n(G)=T^n\}$ for a connected graph of integer capacity. Thus the first positive attaining length can be prescribed arbitrarily, answering Question 3 of Lavi and Sason.
Fix $S$, a prefix length and a positive lower bound on the normalized counts $\alpha_n(G)/T^n$ in that prefix. If $S$ contains a positive length, the elementary feasibility conditions suffice to realize the prefix and $S$ together on $O(T)$ vertices for every sufficiently large $T$. If $S=\{0\}$, fix integers $b,r\ge1$ and $D\ge0$. At every sufficiently large $T=(m/b)^{1/r}$ with $m$ integral, the same feasible prefix admits connected realizations on $O(T)$ vertices with $\alpha_n(G)\asymp T^n/(n+1)^{d/2}$ for each $0\le d\le D$, one graph per integer $d$. Thus even the capacity, all attaining lengths and the exact short counts together can leave the polynomial order of loss undetermined.}

\subsection*{Finite blocklengths and asymptotic rates}
A code for $n$ uses of a channel consists of messages that a receiver
can distinguish without error. Write $\alpha_n$ for its largest possible
size and $T$ for the exponential growth factor. Consider the following
measurements from a single graph on 1,280 vertices.
\[
\begin{array}{c|rrr|c}
 n&1&2&3&\text{positive attaining lengths}\\ \hline
 \alpha_n&36&1\,536&65\,536&3,6,9,\ldots
\end{array}
\qquad T=32\sqrt[3]2 .
\]
At length three the upper bound $T^n$ is attained. At length four it
is missed again. Section~\ref{sec:cubic} proves both assertions by
tracking the numbers of two kinds of letters in each codeword.

The same accounting principle works when no word length attains capacity.
Normalized by $T^n$, the counts can stay bounded below, or they can
decay as a prescribed inverse power of $\sqrt n$. Taking $n$th roots
erases that distinction. Theorem~\ref{thm:jointloss} shows how to vary
the decay while preserving even the exact short counts. The last part
of the paper asks which distinctions survive parallel composition and
what changes when the coding task is a coloring problem.

\medskip
\noindent{\small\sffamily\bfseries\color{sea}Lean 4 proofs}\enspace
{\small\url{https://github.com/pkuchensw/shannon-capacity-lean}}\\
{\small See Appendix~\ref{sec:audit} for the exact revision, theorem index and verification procedure.}
\clearpage
\begingroup\small
\let\oldaddvspace\addvspace
\renewcommand{\addvspace}[1]{\oldaddvspace{6pt}}
\tableofcontents\endgroup\clearpage
\section*{Notation and conventions}
All graphs are finite, simple and nonempty unless indicated. A pair of letters \emph{clashes} if they coincide or form an edge. Two words are confusable if they clash in every position. A pair that does not clash is called separated.
\begin{center}\small
\begin{tabular}{@{}p{.25\linewidth}p{.69\linewidth}@{}}
\toprule
Symbol & Meaning\\ \midrule
$G\str H$ & Strong product. Two distinct pairs are adjacent if both coordinates clash.\\
$G\union H$, $G\join H$ & Disjoint union, and complete join obtained by adding every cross edge.\\
$E_m$ & Edgeless graph on $m$ vertices. A disjoint union of $m$ copies of $G$ is $E_m\str G$.\\
$\alpha_n,R_n,\Theta$ & Optimal code size, its $n$th root, and the supremum of these roots. We put $\alpha_0=1$.\\
$F_n,\Len(G)=\att(G)$ & Fraction $\alpha_n/\Theta^n$ and the set of equality lengths, including zero.\\
$\vartheta,\af,\omega$ & Lov\'asz number, fractional independence number with clique constraints, and clique number.\\
$\gain,\wit$ & Optimal auxiliary factor for capacity, and exponential Witsenhausen rate.\\
\bottomrule
\end{tabular}
\end{center}
Here $\NN$ includes zero. Unless explicitly stated, an existence theorem can use different graphs for different targets. The constants in $\asymp$ may depend on the fixed graph but never on blocklength.
\subsection*{How to read the results}
\runin{Forward question}
Sections~\ref{sec:statement} onward compare channels with identical
finite observations. The capacity ratio is a worst-case obstruction
to prediction. One pair supplies the bounds for many later lengths.

\runin{Inverse question}
Theorem~\ref{thm:joint} classifies equality sets up to scaling.
Theorem~\ref{thm:prefix} gives exact counts and an exact scale.
Theorem~\ref{thm:jointloss} adds the asymptotic order of the normalized
counts when the equality set is trivial. The lower bound on the
specified fractions is uniform in the target. The constants in the
long-code estimates need only be uniform in blocklength.

\runin{Computation and products}
Section~\ref{sec:sat} keeps a prefix fixed while encoding satisfiability.
Sections~\ref{sec:aux}--\ref{sec:wits} pass from single channels to
auxiliary channels, mixed products and coloring. The equivalent
assertions of Theorem~\ref{thm:five} remain open here.

\runin{Proofs and reproducibility}
Appendices~\ref{sec:single} and~\ref{app:pair} give additional proofs.
Appendix~\ref{sec:audit} identifies the Lean statements. The library
includes the detailed discrete estimates and finite constructions
summarized in the longer arguments. Numerical certificates are separated
from the general theorems.
\clearpage

\section{Predicting capacity from a finite prefix}\label{sec:statement}

For a finite nonempty simple graph $G$, write
\[
  \al jG=\alpha(G^{\str j}),\qquad
  \Rate jG=\al jG^{1/j},\qquad
  \MaxR kG=\max_{1\le j\le k}\Rate jG,\qquad
  \Theta(G)=\sup_{j\ge1}\Rate jG .
\]
Here two distinct words are adjacent in the strong power if in each
coordinate their letters are equal or adjacent. An independent set
is a zero-error code. Thus $\alpha_j$ counts messages and $R_j$ measures
effective alphabet size per channel use. Concatenating codes gives
$\alpha_{i+j}\ge\alpha_i\alpha_j$, so the supremum above is the
asymptotic rate in Shannon's convention \cite{shannon}.

Alon and Lubetzky \cite[Section 4, Question 5]{prefix} asked, for fixed
$k\ge2$, whether every graph of order $N$ satisfies
\begin{equation}\label{eq:q}
  \Theta(G)\le N^{1/k+o(1)}\MaxR kG .
\end{equation}
An obstruction at a later power need not be a jump between consecutive
powers. In fact deleting one position gives $R_{k+1}/M_k\le N^{1/(k+1)}$.
We will see that for every $k\ge3$ the very next position, $k+2$, can already
violate \eqref{eq:q} by a fixed power of $N$.

For positive integers $k$ and $j>k$, put
\[
   \gamma_k(j)=\min\left\{\frac{j-k}{j},\ \frac12\right\}.
\]
Write $G\subseteq H$ for inclusion of edge sets on the same vertices.
The symbol $\vartheta$ denotes the Lov\'asz number in the convention
$\alpha(G)\le\Theta(G)\le\vartheta(G)$ \cite{lovasz}.

\begin{theorem}[Simultaneous separation]\label{thm:sim}
For every $k\ge1$ and $\eps>0$ there is an $N_0$ such that for every
$N\ge N_0$ there are connected graphs $G\subseteq H$ of order $N$
and an integer $1\le L<N^\eps$ satisfying
\begin{align}
 \vartheta(G)&=\vartheta(H),\qquad \Theta(H)=L, \label{eq:theta}\\
 \al iH&=L^i \quad(i\ge1),\qquad
 \al iG=L^i \quad(1\le i\le k), \label{eq:flat}\\
 \Rate jG&>L N^{\gamma_k(j)-\eps}\qquad\text{for every }j>k. \label{eq:all}
\end{align}
\end{theorem}

In particular the identity of the two prefixes persists even when all
powers of the smaller-capacity graph follow a perfect geometric progression.
The larger-capacity graph can be chosen before deciding which of several
auxiliary graph parameters to match, as made precise in
Section~\ref{sec:theta}.

\begin{corollary}[Question 5]\label{cor:five}
For every fixed $k\ge3$, \eqref{eq:q} is false. The least $j>k$ for which
$R_j(G)/M_k(G)$ can exceed $N^{1/k+\delta}$ for some fixed $\delta>0$ at
arbitrarily large orders is $j=k+2$. At $j=2k$ the ratio can exceed
$N^{1/2-\eps}$ for any fixed $\eps>0$.
\end{corollary}
\begin{proof}
For $k\ge3$ one has $2/(k+2)>1/k$. Apply \thmref{thm:sim} with
$\eps=(2/(k+2)-1/k)/2$ and use $M_k(G)=L$. For the claim about
$k+1$ use Lemma~\ref{lem:puncture} below. The statement at $2k$
follows directly from \eqref{eq:all}.
\end{proof}

\begin{figure}[htbp]
\centering
\includegraphics[width=.96\linewidth]{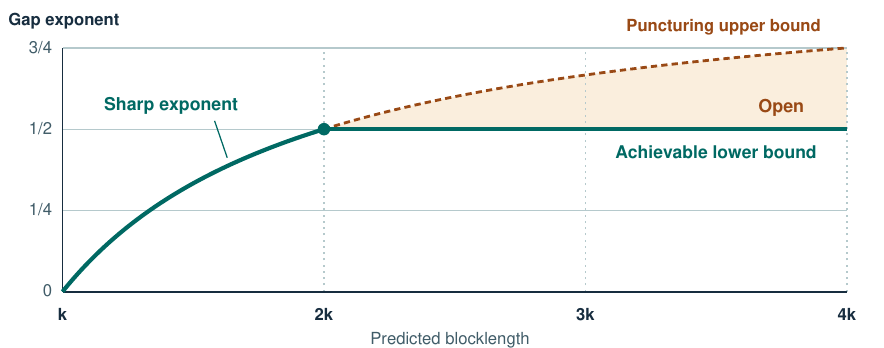}
\caption{Exponent of the ratio $R_j/M_k$. The curve is drawn continuously
to display the formulas at integer blocklengths. The lower curve is
attained up to $\eps$ in the exponent by one graph. The upper curve
comes from puncturing. The shaded interval beyond $2k$ is unresolved here.}
\label{fig:curve}
\end{figure}

The construction does not settle \eqref{eq:q} for $k=2$. Nor does it settle
the older square-root discrepancy problem for $k=1$ \cite{ao}, or the
linear and polynomial prefix conjectures in \cite[Conjectures 3 and 4]{prefix}.
Throughout, $k$ is fixed before $N$ grows. We do not compute the exact
value of $\Theta(G)$ for the larger-capacity graph.

\subsection{Optimal prediction at a finite blocklength}

An estimator may be an arbitrary function of $N,\alpha_1,\ldots,\alpha_k$
and $\vartheta$. Its two-sided factor for a positive target $T$ and a
positive output $z$ is $\max\{z/T,T/z\}$. Nonpositive outputs cannot
give a finite guarantee. We allow the function to depend on $N,k$ and
the target blocklength.

\begin{lemma}[Puncturing]\label{lem:puncture}
For every graph of order $N$ and $j=k+s$ with $s\ge1$,
\[
 \al kG\le \al jG\le N^s\al kG,\qquad
 \Rate jG\le N^{s/j}\Rate kG.
\]
\end{lemma}
\begin{proof}
Append fixed letters for the lower bound. For the upper bound, partition
a code by its last $s$ letters. In each part the first $k$ letters are
a code. Take roots and use $R_k\ge1$.
\end{proof}

\begin{theorem}[Prediction]\label{thm:prediction}
Fix $1\le s\le k$ and $j=k+s$. The optimal worst-case two-sided
factor for $R_j$ on connected graphs of order $N$ is
$N^{s/(2j)+o(1)}$. More precisely,
\begin{equation}\label{eq:mid}
   z=\al kG^{1/j} N^{s/(2j)}
\end{equation}
guarantees factor $N^{s/(2j)}$, whereas for every $\eps>0$, for all
sufficiently large $N$, every estimator fails to guarantee
$N^{s/(2j)-\eps}$. For $\Theta$ the corresponding impossibility holds
with exponent $1/4-\eps$ for every fixed $k\ge1$.
\end{theorem}
\begin{proof}
The value in \eqref{eq:mid} is the geometric mean of the two endpoint
bounds on $R_j$ in Lemma~\ref{lem:puncture}. For the converse use
\thmref{thm:sim} with $2\eps$. The estimator has the same value on both
graphs. If a factor $F$ works for both, their target values differ by
at most $F^2$. This contradicts \eqref{eq:all}. For the last assertion take
$j=2k$ and use $\Theta(G)\ge R_{2k}(G)$.
\end{proof}

The impossibility concerns the information supplied to the estimator.
An algorithm given the entire adjacency matrix receives additional data.
The argument gives no computational hardness result for such algorithms.

\subsection{Relation to earlier constructions}

Alon and Orlitsky \cite{ao} obtained a discrepancy of order
$N^{1/2-o(1)}$ between one use and asymptotic communication.
Alon \cite{union} showed that the capacity of a disjoint union can
greatly exceed the sum of the capacities. Keevash and Long
\cite{kl} bounded the normalized capacity of a union of two graphs of
small normalized capacity. The number of channels matters in that result.
Our graph uses a complete join of many parts.

For a fixed $\nu$, Alon and Lubetzky \cite[Theorem 1]{prefix}
gave graphs with polylogarithmic $R_i$ for $i<\nu$ and $R_\nu\ge
N^{1/\nu}$. Their theorem about multiple jumps \cite[Theorem 2]{prefix}
is a different assertion. Their work on privileged users
\cite[Theorem 1.1]{privileged} assigns a field to each disallowed
coalition. That device, together with the fitting-matrix method
\cite{haemers,union}, is also the starting point here. A diagonal code
in the privileged-users construction carries one common symbol across
the users. Our code distributes many independent coefficients among
the positions. The real embeddings enter when testing whether two
such words could be confused.

Taking $\nu=k+1$ in the earlier jump construction gives a separation
with exponent $1/(k+1)-o(1)$ over the first $k$ measurements.
Theorem~\ref{thm:sim} keeps this prefix exactly equal across two
graphs, matches $\vartheta$ as well, and reaches exponent $1/2-\eps$
at $2k$ with the same pair that witnesses all other lengths $j>k$.
The negative answer concerns fixed $k\ge3$. It leaves open the
approximation questions for prefixes growing with the order
\cite[Conjectures 3 and 4]{prefix}.

There are two proofs below. Section~\ref{sec:elementary} gives an
elementary version sufficient for Question 5, including the earliest
possible counterexample length. Sections~\ref{sec:views}--\ref{sec:complete}
prove the simultaneous theorem and attain the puncturing bound over
its entire first range. The last appendix gives a fixed, compressed
integer certificate that can be checked separately from the existence
proof.

\section{Shared tools for the two constructions}\label{sec:tools}

We write $\zero n=\{0,\ldots,n-1\}$. The complete join $X\join Y$
puts in all cross edges, leaving each part unchanged. The disjoint
union $X\union Y$ puts in no cross edges. A letter is confusable with
itself by convention, independently of the loopless graph notation.
A pair of letters is \emph{separated} if they are distinct and nonadjacent.

\subsection{A finite choice of primes}

\begin{lemma}[Avoidance]\label{lem:avoid}
Let $I$ and $W$ be finite and let $P$ be a finite set with $|P|>|W|$.
For each $w\in W$ suppose a set $\bad_w\subseteq P^I$ has a distinguished
coordinate $a(w)$ such that fixing every other coordinate leaves at most
one possible value in that coordinate. There is a point of $P^I$
belonging to none of the $\bad_w$.
\end{lemma}
\begin{proof}
If $W$ is empty the assertion is immediate. Otherwise each set has at
most $|P|^{|I|-1}$ points. Sum this bound over $W$. Equivalently, if the
sets cover, assign to each tuple a covering witness and replace the
distinguished coordinate by an arbitrary extra element of $P$. The
witness and the new tuple recover both the original tuple and the extra
element, which would give $|P|^{|I|+1}\le |W|\,|P|^{|I|}$.
\end{proof}

For any constant $K$ there exist arbitrarily large integers $a$ with
more than $K$ primes between $a$ and $2a$. Indeed, otherwise the sum of
the reciprocals of primes from any sufficiently large $a$ on would be
bounded by $\sum_{i\ge0} K/(2^ia)=2K/a$, contradicting divergence.
We take $m=2a$ and use such a pool $P$. In particular every selected
prime satisfies
\begin{equation}\label{eq:prime}
        p\le m\le 2p .
\end{equation}
The number $K$ of possible obstructions will be independent of $m$.
Repeated prime values at different coordinates are permitted.

\subsection{A rank certificate for short codes}

Over a field, a fitting matrix for a graph has diagonal entries one and
zeros at every separated pair. No symmetry is needed. A code restricts
the tensor product of fitting matrices to an identity submatrix, giving
the usual product-of-ranks bound \cite{haemers}. If different alphabets
use the same field, their fitting matrices of rank at most $R$ can be
used together on a complete join at cost $R$. Factor each matrix as a
row map times a column map and extend both maps by zeros to dimension
$R$. Use those maps on the respective parts. There are no required
zeros between parts.

For integer vectors $u,v$ of length $m$, put $d(u,v)=\sum_i(u_i-v_i)^2$.
The matrix over $\FF_p$ with entry
\begin{equation}\label{eq:rank}
   1-d(u,v)^{p-1}
\end{equation}
is one on the diagonal and zero if $p\nmid d(u,v)$. For $p\le m$
its rank is at most
\[
        1+\binom{m+p}{p-1}\le 4^m.
\]
In fact $d=\|u\|^2+\|v\|^2-2\sum_i u_i v_i$ has $m+2$ terms, each a
function of $u$ times a function of $v$. Group the expansion of its
$(p-1)$st power by multiplicities. There are $\binom{m+p}{p-1}$
multiplicity vectors. The final inequality follows by summing all
binomial coefficients of order $m+p$ and reserving the constant term.
This argument works in characteristic two as well.

Here is the application we use. Take $a_0$ parts called \emph{roles}
and put all edges between different roles. Suppose for every list of
$k$ roles, repetitions allowed, there is a prime such that within
each listed role every separated pair is detected by at least one of
$u_0$ tests of the form $p\nmid d$. A test uses a specified map from
letters to integer vectors of length $m$. It follows that the graph $X$
on these roles satisfies
\begin{equation}\label{eq:short}
 \al iX\le (a_0 R)^i\quad(1\le i\le k),
       \qquad R=4^{m u_0}.
\end{equation}
Partition a code by its role word, extend that word to length $k$, and
use the prime of the extended list. Within the part a tensor product of
the tests \eqref{eq:rank} gives the bound $R^i$. Only after this step
do we sum over at most $a_0^i$ words. In particular the proof never
multiplies matrices over different fields.

\subsection{Making the prefix exact}

\begin{lemma}[Hiding lemma]\label{lem:hide}
Let $E_L$ be the edgeless graph on $L\ge1$ vertices. If a nonempty graph
$X$ has $\al iX\le L$, then $\alpha_i(E_L\join X)=L^i$.
\end{lemma}
\begin{proof}
The words over $E_L$ give the lower bound. For a code $\mathcal C$ in
the join consider the map from $\mathcal C\times\zero L$ to $\zero L^i$
that replaces every $X$-letter of a word by the supplied letter $a$.
Fix a fibre. If only one message occurs, the fibre has size at most $L$.
Otherwise two distinct messages in the fibre must be separated at a
position in which both use $X$, since the surviving $E_L$ letters agree
and cross pairs are edges. Hence their supplied letters agree. Comparing
with two distinct messages shows that the supplied letter is constant
on the whole fibre. Replace every $E_L$ letter by one fixed letter of
$X$. This preserves a separating position for every pair, so the fibre
has size at most $\alpha_i(X)\le L$. Counting gives
$|\mathcal C|L\le L^{i+1}$.
\end{proof}

Adding any number of universal vertices to a nonempty graph preserves
every $\alpha_i$. Replace all new letters by a fixed old letter. A
separating position never uses a universal letter. Adding at least one
such vertex also ensures connectedness.

\subsection{A common choice of scales}\label{sec:scales}

Both arguments first fix all structural parameters, including an integer
overhead $C\ge1$ and a number $f\ge1$ of digits. There are $a_0$ roles.
For a large constant integer $d$ let
\begin{equation}\label{eq:Y}
 Y\ge\max\{2,C,a_0,(a_0\,4^f)^k\},\qquad B=Y^d,\qquad D=CB .
\end{equation}
The alphabet has $D^t$ letters per role, with $m u_0=f t$ in
\eqref{eq:short}. The integer $t$ will be a positive multiple of a
constant $t_0$ chosen after $D$ and before the requested order $N$.
Put $L=Y^t$. Then for $1\le i\le k$,
\[
      (a_0\,4^{ft})^i\le (a_0\,4^f)^{kt}\le L .
\]
Thus the complete join with $E_L$ has exactly the desired prefix.

For every sufficiently large $N$ choose a positive multiple $t$ of $t_0$
with
\begin{equation}\label{eq:order}
   Y^{(d+3)t}<N\le Y^{(d+4)t}.
\end{equation}
For instance take the largest such multiple satisfying the strict lower
inequality. The next multiple fails it, and $(d+3)(t+t_0)\le(d+4)t$
as soon as $t\ge(d+3)t_0$. Since
\[
     L+a_0D^t\le Y^{(d+3)t},
\]
we have room for a positive number of universal vertices. Denote the
resulting graph by $G$. It contains the long code of $X$,
$\alpha_i(G)=L^i$ for $i\le k$, and $L<N^{1/(d+3)}$.
The strict inequality at the lower end of \eqref{eq:order} avoids any
rounding issue even when $N$ is an exact power of $Y$.

\section{An elementary disproof of the proposed bound}\label{sec:elementary}

The code in this section uses only integer polynomials and prime fields.
It explains why a common modulus protects the short codes without
forcing the long code to be diagonal.

\begin{proposition}\label{prop:scalar}
Suppose $k,r\ge1$ and
\begin{equation}\label{eq:room}
     k+r\le\ell,\qquad
     2(r-1)+k<\ell\quad\text{or}\quad4(r-1)<\ell .
\end{equation}
For every $\eps>0$ and every sufficiently large $N$ there are a connected
$G$ on $N$ vertices and an integer $L\ge1$ with $\alpha_i(G)=L^i$ for $1\le i\le k$,
$L<N^\eps$, and $R_\ell(G)>L N^{r/\ell-\eps}$.
\end{proposition}

\begin{proof}
Use $\ell$ roles indexed by $i\in\zero\ell$. To each list $a$ of $k$
roles assign a prime $p_a$ from \eqref{eq:prime}. A pair of vectors
$u,v\in\zero D^m$ in role $i$ is confusable if
\begin{equation}\label{eq:scalarconf}
    \text{some list $a$ contains $i$ and } p_a\mid d(u,v) .
\end{equation}
Take $q$ parallel copies within each role. All $q$ vector pairs must
be confusable and their witnessing lists may differ. Put all edges
between different roles. The prime attached to any list of $k$ roles
works on every listed role. Thus \eqref{eq:short} applies with $u_0=q$.

For one copy, use messages $x\in\zero B^{m\times r}$. In slot $i$
transmit the vector of the $m$ row evaluations
\[
     F_{x,j}(i)=\sum_{h=0}^{r-1}x_{jh}i^h .
\]
All entries fit in $\zero D$ with $C=1+r\ell^r$. For two distinct
messages, the squared distances are values of the same polynomial
\[
     P(Z)=\sum_{j=1}^m(F_{x,j}(Z)-F_{y,j}(Z))^2,\quad
                    \deg P\le 2(r-1).
\]
More than $k$ values are positive. Indeed, if all positive values lay
in one list of at most $k$ roles, then the row polynomials would agree
at at least $r$ distinct positions.

Suppose that confusion holds everywhere, and select witnessing lists
$a_i$ as in \eqref{eq:scalarconf}. Then
\[
       P(i)=p_{a_i} u_i,\qquad 0\le u_i\le 2D^2,
\]
by \eqref{eq:prime}. At least two different lists occur at positive
entries. Mark a positive entry $i_*$ whose list $a_*$ labels at most
half of all positions. Such a choice is possible because the groups
are disjoint. Its group also has size at most $k$, since a list
labelling $i$ must contain $i$. Consequently more than $2(r-1)$
positions lie outside this group by \eqref{eq:room}.

For a fixed pattern $(a_i,u_i,i_*)$ consider assignments of the primes
for which such a polynomial exists. Fix all primes except $p_{a_*}$.
The unaffected values determine the polynomial uniquely. The marked
equation with $u_{i_*}>0$ determines the last prime. Thus each pattern
forbids at most one value on each line in its distinguished direction.
There are at most
$\ell(\ell^k(2D^2+1))^\ell$ patterns. Choose the prime pool larger
than this number and apply Lemma~\ref{lem:avoid}. This proves the code
is valid for one copy. Independent repetitions give
\[
              \alpha_\ell(X)\ge B^{rmq}.
\]

Use Section~\ref{sec:scales} with $f=1$, $a_0=\ell$ and $t=mq$.
The ratio $R_\ell(G)/L$ is at least $Y^{t(dr/\ell-1)}$.
Taking $d$ large makes $(dr/\ell-1)/(d+4)>r/\ell-\eps$
and $1/(d+3)<\eps$, as required.
\end{proof}

For $r=2,\ell=k+2$ the second alternative of \eqref{eq:room} holds as
soon as $k\ge3$. This gives the first possible violation by affine row
polynomials alone. For a fixed $k$, taking $\ell=2r+k$ and then
$r$ large makes the exponent arbitrarily close to $1/2$. This latter
argument needs a long final block. The next construction attains the
same exponent already at $2k$.

\section{Reordering evaluation points by a real embedding}\label{sec:views}

The previous proof required many unchanged values after one prime was
varied. At the doubled length we may have only $r$ unchanged values of
a polynomial of degree $2r-2$. We replace uniqueness from that many
values by a signed interpolation identity.

\begin{lemma}[Interlacing]\label{lem:interlace}
Let $y_1<x_1<y_2<x_2<\cdots<y_r<x_r$ be real numbers. If a real
polynomial $Q$ has degree at most $2r-2$ and
\[
           Q(y_h)=0,\qquad Q(x_h)\ge0\qquad (1\le h\le r),
\]
then $Q(x_h)=0$ for all $h$.
\end{lemma}
\begin{proof}
Let $S$ be the set of the $2r$ nodes. Compare the coefficient of
$Z^{2r-1}$ in the Lagrange interpolation formula to obtain
\[
    0=\sum_{z\in S} \frac{Q(z)}{\prod_{w\in S\setminus\{z\}}(z-w)} .
\]
At $x_h$ the number of negative factors is $2(r-h)$. All surviving
terms are nonnegative and each has positive weight.
\end{proof}

\begin{figure}[htbp]
\centering
\includegraphics[width=.96\linewidth]{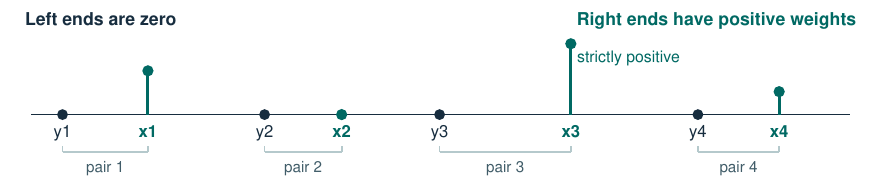}
\caption{A forbidden pattern for a polynomial of degree at most six.
The left endpoints are fixed when a prime varies. At the right endpoints
the resulting differences have the same weak sign, with one strict.}
\label{fig:sign}
\end{figure}

We need to choose these pairs \emph{after} seeing which distances were
assigned to which primes. A single real ordering of the evaluation nodes
would give no such freedom. Instead store the coefficient vector of a
polynomial in an auxiliary variable $T$. A common irreducible polynomial
allows the vector to be read in many different real embeddings.
The actual graph tests only integers.

\begin{lemma}[Real orders]\label{lem:orders}
Fix integers $n\ge2r\ge2$. There exist an integer $f\ge2$, a monic
irreducible $P\in\ZZ[T]$ of degree $f$, and polynomials
$z_i(T)\in\ZZ[T]$, $i\in\zero n$, with the following property.
For any ordered list of $2r$ distinct indices
$i_1,\ldots,i_{2r}$ there is a real root $\xi$ of $P$ for which
\[
         z_{i_1}(\xi)<z_{i_2}(\xi)<\cdots<z_{i_{2r}}(\xi).
\]
At every such root, evaluation is injective on integer polynomials of
degree less than $f$.
\end{lemma}
\begin{proof}
Choose $f$ large enough to index all the lists by distinct elements
of $\zero f$. Take a table of integers $0\le s_{bi}\le w=2r$, so that
each list appears in the desired order in its assigned row. Only
comparisons within that list are prescribed. Choose an integer
$c>fw+1$, set $a_b=2cb$, and use
\[
       P(T)=2+\prod_{b\in\zero f}(T-a_b).
\]
All nonleading coefficients are even and the constant term is exactly
two. Eisenstein's criterion and Gauss's lemma prove irreducibility over
$\QQ$. The degree assertion gives the injectivity.

On $[a_b-1,a_b+1]$ the product $Q_b(T)=\prod_{h\ne b}(T-a_h)$
has absolute value at least two. The continuous map
$T\mapsto a_b-2/Q_b(T)$ sends this interval to itself, and a fixed
point $\xi_b$ is a real root of $P$. Let $W_h=Q_h^2$ and put
\[
              z_i(T)=\sum_{h\in\zero f}s_{hi}W_h(T).
\]
At $\xi_b$ we have $W_b>0$ and
\[
  W_h/W_b=\left((\xi_b-a_b)/(\xi_b-a_h)\right)^2\le c^{-2}
          \quad(h\ne b).
\]
Thus $s_{bi}W_b\le z_i(\xi_b)<(s_{bi}+1)W_b$. All strict comparisons
in row $b$ are realized.
\end{proof}

\subsection{Encoding and measuring integer digits}

Fix $n,r$ and the polynomials given by Lemma~\ref{lem:orders}. In this
section $i$ denotes one of $n$ virtual slots. A message consists of
$m$ rows of $r$ elements of $\ZZ[T]/(P)$, each represented with $f$
digits from $\zero B$. In row $j$ its polynomial in the main variable
$Z$ is
\[
         F_j(Z)=\sum_{h=0}^{r-1}
               \left(\sum_{s=0}^{f-1} x_{jhs} T^s\right) Z^h .
\]
For slot $i$, evaluate at $z_i(T)$ and reduce modulo $P$. Record the
$f$ integer coefficients in the remainder of degree less than $f$.

This is an integer linear map fixed independently of $B$ and $m$.
Indeed its columns are the coefficient vectors of the remainders of
$T^s z_i(T)^h$. If $A$ bounds the sum of the absolute values in each
matrix row, each output lies in $[-AB,AB]$. Add $AB$ to each coefficient.
All entries now belong to $\zero D$, with
\[
                      C=2A+1,\qquad D=CB .
\]
The resulting $m$-by-$f$ array is called a packet. The offset cancels
in every comparison. At a real root $\xi$ the difference of two row
evaluations is exactly the difference read from their packets by
weighting digit $s$ by $\xi^s$. Reduction modulo $P$ does not change
this value.

For packets $U,V$ let $\Delta_s$ be their column difference in digit
$s$ and define the $f^2$ ordinary integer tests
\begin{equation}\label{eq:digits}
          d_{st}(U,V)=\|\Delta_s+\Delta_t\|^2,\qquad 0\le s,t<f .
\end{equation}
These are squared distances on vectors with entries in $\zero{2D}$
before subtraction. The diagonal tests are included. For an array
$u=(u_{st})$ define a real linear functional
\begin{equation}\label{eq:polar}
 \Lambda_\xi(u)=\sum_{s,t=0}^{f-1}
        \xi^{s+t}\frac{4u_{st}-u_{ss}-u_{tt}}{8}.
\end{equation}
Polarization gives
\[
       \Lambda_\xi(d(U,V))=\left\|\sum_s\xi^s\Delta_s\right\|^2 .
\]
This number is positive whenever $U\ne V$ by the last assertion of
Lemma~\ref{lem:orders}. For packets $U_i,V_i$ of two messages the
numbers $\Lambda_\xi(d(U_i,V_i))$ are evaluations at $z_i(\xi)$ of
the real polynomial
\begin{equation}\label{eq:distance}
       Q_\xi(Z)=\sum_j (F_j^\xi(Z)-\widetilde F_j^\xi(Z))^2 ,
                   \qquad \deg Q_\xi\le2r-2 .
\end{equation}
The superscript means that the coefficients have been evaluated at
$\xi$. In particular the packet encoding is injective as a length-$n$
word. Indeed, equality at all nodes gives equality at $2r$ distinct real nodes
in one embedding, so all row coefficients agree, and then all digits
agree.

\subsection{One list of primes works for every message pair}

\begin{lemma}[Slot code]\label{lem:slot}
Let $K,r\ge1$ and $n\ge\max(2r,K+r)$. Fix $B\ge1$ and use the
digit encoding above. There are an integer $m$ and primes $p_a$
satisfying \eqref{eq:prime}, indexed by all lists $a$ of $K$ virtual
slots, such that the following rule separates all $B^{mfr}$ messages
at length $n$. In slot $i$, packets $U,V$ are confusable if
\begin{equation}\label{eq:common}
 \exists a\text{ containing }i\quad
           \forall s,t\qquad p_a\mid d_{st}(U,V).
\end{equation}
\end{lemma}
\begin{proof}
A confusable pair of different messages would yield a pattern consisting
of one list $a_i$ for each slot $i$, arrays of nonnegative integers
$u_{i,st}$, and a marked slot $i_*$ with distinct packets. Here
\[
       d_{st}(U_i,V_i)=p_{a_i}u_{i,st},\qquad
       0\le u_{i,st}\le 2(2D)^2 .
\]
The bound follows from $d_{st}\le m(2D)^2$ and \eqref{eq:prime}.
In particular the number of patterns is bounded by
\[
                n \left[n^K (8D^2+1)^{f^2}\right]^n,
\]
independently of $m$. Choose a prime pool larger than this bound.

Fix a pattern and write $a_*=a_{i_*}$. A necessary condition on any
assignment of primes realizing the pattern is that for every real root
$\xi$ of $P$,
\begin{align*}
    & \Lambda_\xi(u_i)\ge0\text{ for every }i,\qquad
                     \Lambda_\xi(u_{i_*})>0,\\
    & \text{some real }Q_\xi\text{ of degree at most }2r-2
       \text{ has } Q_\xi(z_i(\xi))=p_{a_i}\Lambda_\xi(u_i)
                 \text{ for all }i .
\end{align*}
This follows from \eqref{eq:polar}--\eqref{eq:distance} and positivity
of the primes. Note the single modulus in \eqref{eq:common} for all
tests in one packet.

Choose $r$ positions outside the list $a_*$, which is possible since
$n-K\ge r$. Call these the left positions. Choose another $r$ positions
including $i_*$ and disjoint from the left positions. This uses $n\ge2r$
and the fact that $a_*$ contains $i_*$. By Lemma~\ref{lem:orders} choose
a single root $\xi$ ordering these positions as the left and right ends
of $r$ interlaced pairs.

Suppose that two assignments meet the necessary condition and agree
except at $a_*$. Subtract the polynomial for the smaller value of
$p_{a_*}$ from the polynomial for the larger value, at this same root.
At each left end the difference is zero, since a list labelling a left end
contains that position, so cannot be $a_*$. At each right end it is
nonnegative, and at $i_*$ it is strictly positive. This contradicts
Lemma~\ref{lem:interlace}. The forbidden set for each pattern is
therefore thin in its marked coordinate, in the precise sense of
Lemma~\ref{lem:avoid}. Applying that lemma proves the assertion.
\end{proof}

The proof never reduces an algebraic real number modulo a prime.
It uses integral tests to obtain a finite pattern, then reads that
pattern at one suitable real root. The bound on the quotients is
essential for choosing $m$ after fixing the obstruction count.

\section{Packing slots into physical positions}\label{sec:complete}

We now give the construction for a single graph. The following simpler
case helps explain the parameter choices. If only the blocklength
$j=k+s$ is required, take $b$ slots per letter, $n=jb$, $K=kb$, and
$r=\min(sb,\lfloor jb/2\rfloor)$. Partition the virtual slots into $j$
roles of $b$ consecutive slots. In a role, two letters are confusable
when each of their $b$ packets is confusable in its own virtual slot.
Any list of $k$ roles has a list of $K$ slots, hence a common fitting
field by \eqref{eq:common}. The slot code gives $B^{mfr}$ messages in
$j$ uses. With $q$ independent copies the alphabet has $D^{mfbq}$ letters
per role and the number of messages is $B^{mfrq}$. Thus the exponent of
the rate before the overheads is $r/(jb)$. Taking $b=2$ makes this
exactly $\gamma_k(j)$, even for odd $j$.

The preceding construction allows the graph to depend on $j$. We next
allow repetitions of a slot in different packet positions of a physical
letter. This removes that dependence.

\subsection{A fixed set of roles}

Fix $k\ge1$ and choose
\[
      b=(4k)!,\qquad K=kb,\qquad n=2kb,\qquad r=kb .
\]
The choice of $b$ is deliberately generous. Every integer in
$[2k,4k)$ divides $n$. Apply Lemma~\ref{lem:slot} after fixing the
nodes, $C$, and then $B,D$ as in \eqref{eq:Y}. A role consists of
two maps
\[
    \sigma:\zero b\longrightarrow\zero n,\qquad
    \tau:\zero n\longrightarrow\zero b .
\]
All $a_0=n^b b^n$ roles are present. A letter in this role contains $q$
arrays of $n$ packets each. Entry $u$ of each array uses virtual slot
$\sigma(\tau(u))$. Two letters in one role are confusable if in every
entry of every array the packet pair is confusable by \eqref{eq:common}.
The witnessing list may vary from packet to packet. Different roles
are joined completely. This defines $X$.

A list of $k$ roles determines a list of $K$ slots by concatenating the
lists of values of the $k$ maps $\sigma$. Its prime works in every
entry in all the chosen roles. Indeed, if every one of the $f^2$
tests in a packet is divisible by that prime, the packet pair is
confusable. Thus for the short-code bound \eqref{eq:short} and the
choice of scales we have
\[
        t=mfqn,\qquad u_0=qnf^2,\qquad
        R=4^{ft},\qquad |V(X)|=a_0 D^t .
\]
In particular $t_0=mfn$ is fixed before the order $N$ is requested.

\subsection{Codes at every long blocklength}

Let $2k\le j<4k$. Write $n=jv$, so that $v\le b$. Identify the $n$
slots with a $j$-by-$v$ array. In position $i$ use a role for which
$\sigma$ lists the $v$ slots in row $i$, repeating arbitrary values
if needed to reach $b$ entries. Arrange $\tau$ to use the row $j$ times
in succession. Each physical letter has exactly $jv=n$ entries per
array.

For each of $q$ copies take $j$ independent messages for the slot code.
In position $i$, for each message put its $v$ packets from row $i$ into
the corresponding occurrence of that row. If any message changes,
Lemma~\ref{lem:slot} supplies a separating packet somewhere in its
length-$n$ code. That packet occurs in one of the $j$ transmitted
positions. Hence
\begin{equation}\label{eq:large}
      \al jX\ge (B^{mfrq})^j=(B^{t/2})^j .
\end{equation}

\begin{figure}[htbp]
\centering
\includegraphics[width=\linewidth]{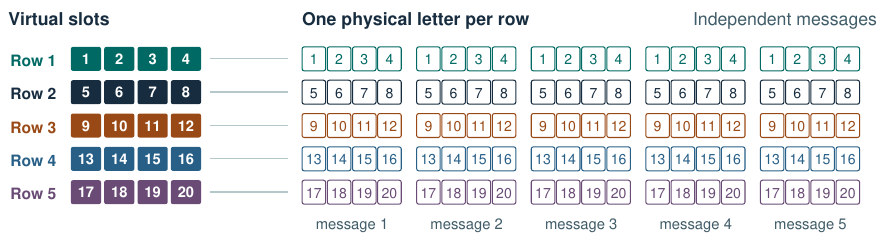}
\caption{Allocation at $k=2$, $j=5$ with $b=5$ and $n=20$ for this
individual length. Each physical letter uses four distinct slots.
The five independent messages fill its twenty entries. The simultaneous
construction chooses $b$ large enough to allow all required divisions.}
\label{fig:layout}
\end{figure}

To write an integer at least $2k$ as a sum of integers in $[2k,4k)$,
subtract $2k$ repeatedly while the remainder is at least $4k$.
Concatenation therefore gives \eqref{eq:large} for all $j\ge2k$
on the same graph. In particular neither the set of roles nor $q$
depends on the blocklength in this assertion.

\subsection{From the long codes to the full curve}

Choose an integer $h>1/\eps$, $h\ge1$, and take $d=12h$ in
\eqref{eq:Y}. Form $G$ by Section~\ref{sec:scales}. With $A=B^{t/2}$
(an integer as $n$ is even) we have
\[
       L^h<N,\qquad L^{2h}N^{h-1}< A^{2h}.
\]
For the second inequality, use $N\le Y^{(d+4)t}$ and compare exponents
after dividing by $t$. The difference is
$dh-2h-(d+4)(h-1)=d+4-6h>0$.
In particular $L<N^\eps$ and
\begin{equation}\label{eq:base}
       A > L N^{1/2-\eps/2}.
\end{equation}
Since $X$ is induced in $G$, \eqref{eq:large} and \eqref{eq:base}
give \eqref{eq:all} for $j\ge2k$. For $k<j<2k$, puncture a length-$2k$
code instead. By Lemma~\ref{lem:puncture},
\[
  \al jG\ge \frac{\alpha_{2k}(G)}{N^{2k-j}}
      > L^{2k}N^{j-k-k\eps}
      \ge L^j N^{j-k-j\eps}.
\]
Taking $j$th roots proves \eqref{eq:all} at every remaining length.
The prefix equality was already proved in Section~\ref{sec:scales}.

\section{Matching auxiliary information}\label{sec:theta}

To complete \thmref{thm:sim}, we need a second graph on exactly the
same vertices. We record a stronger property because it identifies
why extra side information can be ineffective.

\begin{lemma}\label{lem:preserve}
There is a partition of $G$ into $a_0$ classes with all possible cross
edges such that for any list of $k$ classes there is a connected
supergraph $H$ unchanged inside those classes with $\alpha_i(H)=L^i$
for all $i\ge1$.
\end{lemma}
\begin{proof}
Use the roles as classes and put the baseline $E_L$ and the padding
vertices in the first class. Complete each unlisted role to a clique
without changing $E_L$ or the padding. The common prime of the list
gives a representation of rank at most $R$ on every retained role by
\eqref{eq:rank}. Use rank one on the completed roles, and use the
identity matrix of size $L$ on the baseline. All of these fit in
dimension $L$ over that one field since $R\le L$. The complete-join
argument gives $\alpha_i(H)\le L^i$, and the baseline supplies equality.
Connectedness follows from that of $G$.
\end{proof}

Call a real-valued observation \emph{local to a class} at $G$ if its
value is unchanged in every supergraph on the same vertices that
preserves the induced graph on that class. By Lemma~\ref{lem:preserve},
any $k$ observations, each local to some class, can be matched
simultaneously. This includes parameters monotone decreasing under
edge addition which take the maximum of their values on a complete
join and are monotone increasing under passage to larger induced
supergraphs. For those parameters take a maximizing class.
An adaptive sequence of at most $k$ such queries gives the same
conclusion by choosing the witnesses along its transcript on $G$.

\begin{lemma}\label{lem:theta}
The Lov\'asz number is local to a class on every nonempty finite
complete join.
\end{lemma}
\begin{proof}
We give the argument in the form used by the formalization. The
handle formulation \cite{lovasz} has the equivalent affine form
\begin{equation}\label{eq:thetaaff}
 \vartheta(F)=\inf\{t\ge0:\ \exists (u_x)_{x\in V(F)},\
   1+\|u_x\|^2\le t,\quad 1+u_x\cdot u_y=0
        \text{ for separated }x,y\}.
\end{equation}
The $u_x$ may be in any common finite-dimensional real space. To see
the equivalence, divide each vector of a unit-vector representation
with finite handle cost by its inner product with the handle.
The result has handle component one. Conversely normalize $(1,u_x)$
and take the first coordinate direction as handle. For feasibility, with $n=|V(F)|$ use $(n e_x-\mathbf 1)/\sqrt n$.
Edge addition can only relax the constraints.

Suppose no class is a witness. For each class $i$ choose a supergraph
$H_i$ retaining that class with $\vartheta(H_i)<\vartheta(G)$.
Choose feasible vectors at cost $t_i<\vartheta(G)$ for each $H_i$.
On class $i$ keep its vectors and place their $u$ coordinates in a
separate block of the direct sum, sharing the same handle coordinate
across the classes. Every separated pair lies within one class and is
still separated in its chosen supergraph. Hence the assembled vectors
are feasible for $G$ at cost $\max_i t_i<\vartheta(G)$, a contradiction.
\end{proof}

Apply Lemma~\ref{lem:preserve} with the class from
Lemma~\ref{lem:theta}, repeating it if necessary. The resulting graph
has $\Theta(H)=L$ and \eqref{eq:theta}--\eqref{eq:flat} hold. Together
with Section~\ref{sec:complete} this proves \thmref{thm:sim}.
\hfill\qedsymbol

The matching is a statement about numerical observations. For example,
the maximizing-class argument applies to a fixed-field minimum rank
by the complete-join factorization, and to the clique partition number
by reusing the same clique indices across the parts. We do not conclude
that the two adjacency matrices or the optimizing representations for
$\vartheta$ are indistinguishable.

\section{The attainment problem}

Consider a memoryless channel with a finite nonempty set of inputs.
Connect two distinct inputs if their possible outputs intersect. Every
finite simple graph $G$ can be used in this model, for instance by taking
the edges incident to a vertex and its own private symbol as its possible
outputs. Two letters are \emph{distinguishable} if they are distinct and
nonadjacent. A code is a set of words in which each distinct pair is
distinguishable in at least one position. Maximum size at length $n$ and
Shannon capacity in alphabet units \cite{shannon} are
\[
  \alpha_n(G)=\alpha(\pow Gn),\qquad
  \Theta(G)=\sup_{n\ge1}\alpha_n(G)^{1/n}.
\]
The strong product $\str$ makes two different tuples adjacent exactly
when each coordinate pair is equal or adjacent. The empty product has
one vertex. Put
\[
  \Len(G)=\{n\in\NN:\alpha_n(G)=\Theta(G)^n\},\qquad
  \NN=\{0,1,\ldots\}.
\]
The empty word gives $0\in\Len(G)$. Concatenation proves
$\alpha_{n+m}\ge\alpha_n\alpha_m$, so $\Len(G)$ is closed under addition.

The pentagon has capacity $\sqrt5$ and first attains it at length
two \cite{lovasz}. Lubetzky \cite{lub} recorded the lack of examples
requiring a larger finite blocklength. Large jumps between finite
powers, as in \cite{prefix}, leave open whether a later power does
even better. Lavi and Sason \cite[\S8, Question~3]{ls} explicitly
ask for a graph attaining capacity at a finite length but at neither
one nor two. Theorem~\ref{thm:joint} answers this question.

There is a useful comparison with the ordered semiring of real numbers
at least one \cite[Example~2.16]{wz}. There the subrank of $x^n$
is $\lfloor x^n\rfloor$. Taking $x=2^{1/k}$ gives first equality at
$k$ by integrality alone. In finite graphs the construction below
allows even an integer capacity, so integrality imposes no restriction
on the equality lengths. The restrictions come from the composition
of each codeword.

\begin{theorem}\label{thm:joint}
Let $S\subseteq\NN$ contain zero and be closed under addition. Let
$y>0$ be real algebraic. The following are equivalent.
\begin{enumerate}
\item There exist a finite connected simple graph $G$ and a positive
integer $c$ with $\Theta(G)=cy$ and $\Len(G)=S$.
\item For every $n\in S$ one has $y^n\in\QQ$.
\end{enumerate}
If $S\ne\{0\}$, condition (ii) already forces algebraicity.
\end{theorem}

\begin{corollary}\label{cor:degrees}
Every additive submonoid of $\NN$ is $\Len(G)$ for a connected graph
of integer capacity. For each $k\ge1$, a connected graph has
$\Len(G)=k\NN$ and capacity of degree exactly $k$ over $\QQ$.
\end{corollary}
\begin{proof}
Take $y=1$ for the first assertion. For the second take $y=2^{1/k}$.
Eisenstein's criterion at $2$ gives degree $k$ for $y$, and multiplication
by a nonzero rational preserves the field it generates.
\end{proof}

For example, $\langle4,7\rangle$ is possible. A code attaining capacity
at seven need not be built by repeating a code at the first attaining
length. The set $\{0\}$ also occurs at integer capacities. In that case
even the integrality of all target sizes fails to force a single exact
code.

\runin{Related work and scope}
The proof combines a positive semidefinite bound of Lov\'asz type
\cite{lovasz} and a fractional rank bound \cite{haemers,bc}.
Interpolation of capacity bounds has precedents in the asymptotic
spectrum, including recent work on categorical products \cite{zeiss}.
Here we retain enough information to test equality on \emph{each word}
of a code, including codes that use different parts of a join in
different patterns. Our nonattainment construction is related to graph
polynomials and sums \cite{prefix,sch,ls}. We discuss the rational
example in Section~\ref{sec:odd} separately because the capacity formula
there already follows from \cite[Theorem~7.7]{ls}. We make no assertion
that every graph capacity is algebraic. The integer multiplier in
Theorem~\ref{thm:joint} is existential. Theorem~\ref{thm:prefix} gives unscaled results
for sufficiently large targets.

\section{Two inequalities for arbitrary codes}\label{sec:test}

Write $aG$ for the disjoint union of $a$ copies of $G$. The
\emph{join} of several graphs adds all edges between different parts.
A pair of letters from different parts of a join can never distinguish
two words at that coordinate.

\begin{lemma}[Word weights]\label{lem:mass}
Suppose a finite alphabet is equipped with positive weights $m(x)$.
Either certificate below implies that every length-$n$ code $C$ obeys
\begin{equation}\label{eq:mass}
       \sum_{w\in C}\prod_{i=1}^n m(w_i)\le1 .
\end{equation}
\begin{enumerate}
\item A real symmetric matrix $K$ satisfies $K-J\succeq0$ for the
all-ones matrix $J$, vanishes on distinguishable pairs and has
$K_{xx}=1/m(x)$.
\item Over a field, assign to $x$ two $D\times d_x$ matrices $U_x,V_x$
such that $U_x^{\mathsf T}V_x=I_{d_x}$ and $U_x^{\mathsf T}V_y=0$
on distinguishable pairs. Take $m(x)=d_x/D$.
\end{enumerate}
\end{lemma}
\begin{proof}
In (i), expanding the tensor product of $J+(K-J)$ shows that the
tensor kernel dominates $J$. On a code the kernel is diagonal with
entries $1/p_w$, where $p_w=\prod_i m(w_i)$. Testing on the vector
$(p_w)$ gives $(\sum p_w)^2\le\sum p_w$.
In (ii), tensor the matrices for each word and concatenate their columns
over the words. The product of the first resulting matrix transposed
with the second is the identity of size $\sum_w\prod_i d_{w_i}$ and has
rank at most $D^n$.
\end{proof}

Both forms allow tensor products of different alphabets with the
weights multiplied and the same field in (ii). In the discrete alphabet of
size $a$, use $aI$ in (i) and the coordinate lines in (ii).
Thus passing from $G$ to $aG=\D a\str G$ divides weights by $a$.
A join preserves the weights within all its parts. For (i) place ones
between the parts, making $K-J$ block diagonal. For (ii) take the tensor
product of all ambient spaces, using the prescribed matrices in the
selected part and identity matrices on every other factor. This last
step places \emph{all} words in the same ambient space.

\subsection{An explicit pair}

Write $V=\FF_2^4\times\FF_2$. Encode $(x,s)$ by the integer
$x_0+2x_1+4x_2+8x_3+16s$. Set
\[
 Q(x)=x_0x_1+x_2x_3,\qquad
 M_{(x,s),(z,r)}=(-1)^{Q(x+z)+s+r}.
\]
Let $P$ have edges where distinct vertices have $M=1$, and let
$H=\overline P$. The following table lists the reciprocal weights
(one-letter upper bounds) used throughout.
\begin{center}
\begin{tabular}{@{}lrrr@{}}\toprule
Alphabet & Real kernel & Binary matrices & $\alpha_1$\\\midrule
$P$ & $8$ & $6$ & $6$\\
$H$ & $4$ & $32/6$ & $4$\\\bottomrule
\end{tabular}
\end{center}

The underlying pair is the binary orthogonality example of
Zeiss \cite[Appendices E.1 and G.1]{zeiss}. In the strong-product
convention used here $H\cong U_6$ and $P\cong\overline{U_6}$.
We give the change of coordinates in the proof. The reason to keep
both certificates is to test equality word by word when several
products of this pair occur in a join.

\begin{lemma}\label{lem:five}
All four certificates in the table exist, and for $p,q\in\NN$,
\begin{equation}\label{eq:mixed}
   \alpha(\pow Pp\str\pow Hq)
    = 32^{\min(p,q)}6^{(p-q)_+}4^{(q-p)_+}.
\end{equation}
\end{lemma}
\begin{proof}
Set $B_{xz}=(-1)^{Q(x+z)}$. The polar form of $Q$ is nondegenerate,
so distinct rows of $B$ have zero inner product by character
orthogonality. Thus $B^2=16I$, and $4I\pm B$ are positive semidefinite.
For a matrix $A$ on four-bit strings write
$A^\pm_{(x,s),(z,r)}=(-1)^{s+r}A_{xz}$, and write $A^\circ$ for its
pullback without the sign. Use
\[
 K_P=J+\tfrac15\big(4(4I+B)^\pm+(16I-J)^\circ\big),
 \qquad K_H=J+(4I-B)^\pm .
\]
Each dominates $J$. Their diagonals are $8$ and $4$, respectively.
For $x\ne z$ the entries are $4(1+M)/5$ and $1-M$. At $x=z$ with
opposite signs they are $0$ and $-2$. In particular taking absolute
values in the second kernel would require a new positivity proof.

Over $\FF_2$, let $A_{uv}=1+Q(x+z)+s+r$ for $u=(x,s),v=(z,r)$.
Expansion of $Q$ shows the column space is spanned by at most the
six functions $1,x_0,x_1,x_2,x_3,Q(x)+s$. Now
\[
   \fives=\{0,3,13,18,21,25\},\qquad F=\{0,1,4,5\}
\]
are independent in $P,H$ respectively, as follows by substitution.
The principal matrix of $A$ on $\fives$ is the identity. Its columns
indexed by $\fives$ are therefore a basis, and
$A=A_{*,\fives}A_{\fives,*}$. In particular the map
\[
 \phi(u)=(A_{ue})_{e\in\fives}\in\FF_2^6
 \quad\text{satisfies}\quad
 \phi(u)\cdot\phi(v)=A_{uv}.
\]
All images have odd weight since $A_{uu}=1$. Equal images would give
equal rows of $A$. Comparing the linear terms in $z$ recovers $x$
by nondegeneracy of the polar form, and the constant term then
recovers $s$. Thus the map is injective and hits all 32 odd-weight
vectors. Orthogonality is precisely adjacency in $H$, proving the
claimed identification. The factorization gives a one-column representation
of $P$ in dimension six. For $H$ assign to $u$ the six unit vectors
indexed by $u+\fives$ in dimension 32. Intersecting translates force
either equality or adjacency in $H$, since every translate of $\fives$
is a clique there.

The two bounds for the mixed product are $8^p4^q$ and $6^p(32/6)^q$.
Pair $\min(p,q)$ coordinates of opposite kinds. In each pair the
32 diagonal words $(u,u)$ form a code by complementarity. Use
$\fives$ or $F$ in the remaining coordinates. This meets the smaller
of the bounds.
\end{proof}

\section{Exact attainment with a prescribed set of lengths}

Choose finitely many positive integers $k_j=d_j+1$, a nonempty
list. With positive integer multiplicities $a_j,b$ form a join
\begin{equation}\label{eq:join}
 G=\left(\bigvee_j a_j\pow P{d_j}\right)\join bH.
\end{equation}
Assign the number $d_j$ to every vertex of part $j$ and $-1$ to every
vertex of the last part. Denote this assignment by $\delta$ and put
$\Delta(w)=\sum_i\delta(w_i)$.

\begin{proposition}[Balance]\label{prop:balance}
Suppose $6<t<8$ and
\begin{equation}\label{eq:price}
       R=a_j t^{d_j}\quad\text{for all }j,\qquad Rt=32b.
\end{equation}
Then $\Theta(G)=R$ and $\Len(G)$ is exactly the monoid generated by the
$k_j$. At any length $n$, every code of size $R^n$ consists exclusively
of words of total $\Delta$ equal to zero.
\end{proposition}
\begin{proof}
Multiply \eqref{eq:mass} by $R^n$ for each certificate of
Lemma~\ref{lem:five}. Equation~\eqref{eq:price} gives
\[
  \sum_{w\in C}(t/6)^{\Delta(w)}\le R^n,\qquad
  \sum_{w\in C}(t/8)^{\Delta(w)}\le R^n .
\]
Choose $0<\lambda<1$ so that
$\lambda\log(t/6)+(1-\lambda)\log(t/8)=0$.
The corresponding convex combination of the summands is at least
one by strict convexity of the exponential, with equality only for
$\Delta(w)=0$. Thus $|C|\le R^n$. Equality forces the stated condition
on each word. For such a word with $m_j$ occurrences of part $j$,
the number of final-part positions is $\sum_j m_jd_j$, so its
length equals $\sum_j m_j k_j$.

Conversely, at length $k_j$ use one position from part $j$ and
$d_j$ from the last part. Pair each $P$ coordinate with a separate
$H$ coordinate, as in Lemma~\ref{lem:five}. Use the copy labels freely.
The code size is
\[
      a_j(32b)^{d_j}=R^{k_j}.
\]
There is at least one such length, so the capacity is $R$.
Concatenation proves the assertion at every generated length.
\end{proof}

\begin{proof}[Proof of Theorem~\ref{thm:joint} when $S\ne\{0\}$]
Necessity holds for every $S$, since $y^n=\alpha_n(G)/c^n$ for
$n\in S$. To prove sufficiency, let $k$ be the least positive member
of $S$. Take $k$ together with the least positive representative in
$S$ of each other residue class modulo $k$ that occurs. Every positive
member of $S$ is one of these representatives plus a nonnegative
multiple of $k$. Call the resulting list $k_j$.
Choose rational $r$ strictly between $6y$ and $8y$. For a common
positive denominator $c$ put
\[
   t=r/y,\qquad R=cy,\qquad
   a_j=c\,y^{k_j}/r^{k_j-1},\qquad b=cr/32 .
\]
The hypothesis makes the multiplicities positive integers.
Proposition~\ref{prop:balance} applies. The join has at least two
nonempty parts and is connected.
\end{proof}

\runin{An example with gaps}
To obtain $\langle4,7\rangle$, take $t=7$, $R=32\cdot7^6$,
$a_1=32\cdot7^3$, $a_2=32$, $b=7^7$. The two independent equations
on a word with $i,j$ positive-part positions and $h$ negative ones
are $3i+6j=h$ and $i+j+h=n$. At $n=8$ they admit $i=2,j=0$.
At $n=9,10$ there is no solution. This example uses a large alphabet
to keep the calculation transparent.

\section{A concrete answer on 1,280 vertices}\label{sec:cubic}

The capacity and first equality in this example have a short
spectral explanation. In the notation below, the two bounds on $P$
are $6$ and $8$, with corresponding bounds $32/6$ and $4$ on $H$.
After passing from OR to strong products by complementation,
spectral interpolation \cite[Lemma~2.1]{zeiss} between the fractional
Haemers point over $\FF_2$ and the Lov\'asz point gives a single
spectral point with values at most $t$ and $32/t$ for any $6<t<8$
\cite{bc,vrana}. Its bound on $\pow P2\join 8H$ is
$\max\{t^2,256/t\}$. The balanced choice gives the three-use
diagonal bound with equality. Integrality then excludes all lengths
outside $3\NN$. The extra calculation here determines the exact
two-use optimum even when different words use different part patterns.

Set $A=\pow P2$, $B=8H$, $G=A\join B$. Take $t=\sqrt[3]{256}$
and $R=t^2=32\sqrt[3]2$ in Proposition~\ref{prop:balance}.
Then $|V(G)|=32^2+8\cdot32=1280$, $\Theta(G)=R$ and
$\Len(G)=3\NN$. In fact the first three optimal code sizes are
\begin{equation}\label{eq:cubic}
          \alpha_1(G)=36,\quad \alpha_2(G)=1536,\quad
          \alpha_3(G)=65536 .
\end{equation}

\begin{proof}
The first is $\max(6^2,8\cdot4)$ and the third is $R^3$.
At length two the words
\[
       \big((x,e),(i,x)\big),\quad x\in V,\ e\in\fives,\ 1\le i\le8
\]
give the desired lower bound. For the upper bound, project any code
onto the two part labels. Any two label words must agree in a position.
If two disagree in the first, they agree in the second and every other
word must have that same second label. Hence some fixed position has
constant label. Move it first.

If the first label is $A$, the binary bound gives
$36\max(36,8\cdot32/6)=1536$. If it is $B$, partition according to
its eight copy labels. Within one class the code lives in $H\str G$.
Split this class according to the second letter's part into $U$ over $A$
and $W$ over $B$. Their first-coordinate projections are pairwise
distinguishable across the two classes. By Lemma~\ref{lem:five},
\[
   |U|\le192,\qquad |W|\le128.
\]
Each distinguishable $r$-set in the first projection of $W$ permits
padding $U$ by $36r$ words in $H\str A$, using a full one-letter $A$
code on each of these $r$ symbols. Likewise a distinguishable $s$-set
in the first projection of $U$ allows padding $W$ by $32s$ words.
If $|U|\le36$, the sum is at most 164. If $0<|W|\le32$, padding with
$r=1$ gives at most $192-36+32$. The empty case $W=\varnothing$ is
immediate. Otherwise $|U|>36$ and $|W|>32$, so both projections must
contain a distinguishable pair. Padding both ways gives
$|U|+|W|\le192-72+128-64=184$. Thus the sum never exceeds 192.
Multiplying by eight proves \eqref{eq:cubic}.
\end{proof}

This calculation checks the two-use optimum without requiring a fixed
part pattern for the code. The three-use code is explicitly
$((x,y),(i,x),(j,y))$ with both copy labels free.

\begin{figure}[htbp]
\centering\includegraphics[width=.96\linewidth]{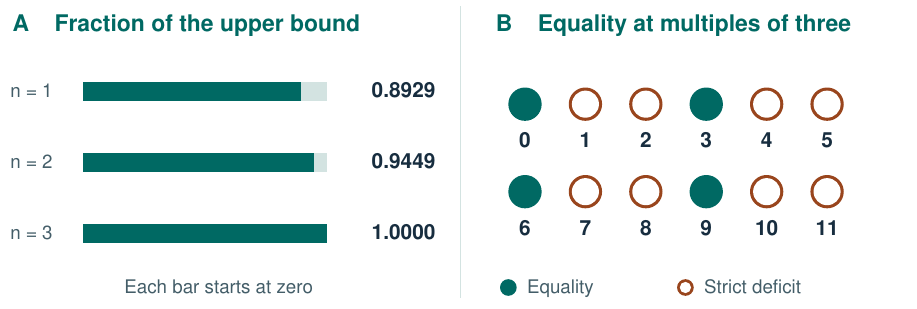}
\caption{The first three normalized code sizes for the graph in \eqref{eq:cubic}. The right panel records only the truth of equality, including length zero. No values of $\alpha_n$ beyond length three are inferred from the drawing.}\label{fig:cubic}
\end{figure}
\section{Capacities that are never attained}\label{sec:stat}

Now use \emph{disjoint union} across different exponents. Given
$C(X)=\sum_{i=0}^D c_i X^i\in\NN[X]$ with $c_0>0$, form
\[
       U(C)=\bigsqcup_{i=0}^D c_i(\pow Pi\str H).
\]
Write $z_+=\max(z,0)$. For every $n\in\NN$, the exact formula is
\begin{equation}\label{eq:sum}
 \alpha_n(U(C))=
 \sum_{p=0}^{Dn} [X^p]C(X)^n\,32^{\min(p,n)}6^{(p-n)_+}4^{(n-p)_+}.
\end{equation}
Indeed, a pattern specifies the disjoint component in each position,
including its copy index. Distinct patterns are distinguishable. A fixed
pattern with $p$ total $P$-coordinates has value \eqref{eq:mixed} with
$q=n$.

\begin{proposition}\label{prop:stat}
If $6<t<8$ and $tC'(t)=C(t)$, then
\[
 \Theta(U(C))=32C(t)/t=:R,\qquad \Len(U(C))=\{0\}.
\]
Furthermore there are constants $0<c\le C_*<\infty$ independent of $n$
such that
\begin{equation}\label{eq:prefactor}
        c\frac{R^n}{\sqrt{n+1}}
        \le\alpha_n(U(C))\le C_*\frac{R^n}{\sqrt{n+1}} .
\end{equation}
The same assertions hold after adding a universal vertex.
\end{proposition}

\begin{proof}
Let $Z$ take $i-1$ with probability $c_i t^i/C(t)$ and let $S_n$
be the sum of $n$ independent copies. It has mean zero by the
stationarity equation. Its step variance $\sigma^2$ is positive since
$\Pr(Z=-1)>0$. Dividing \eqref{eq:sum} by $R^n$ gives
\begin{equation}\label{eq:walk}
   \frac{\alpha_n(U(C))}{R^n}=\EE f(S_n),\qquad
   f(s)=(6/t)^{s_+}(t/8)^{(-s)_+}.
\end{equation}
The all-$(-1)$ walk has positive probability and incurs a strict loss
for every $n>0$. It remains to show \eqref{eq:prefactor}. We include a
direct argument that does not require the walk to have span one.

For a bounded function $g$ define
\[
     W_g(x)=\EE[Z(g(x+Z)-g(x))].
\]
By exchangeability of the $n+1$ steps and $\EE Z=0$,
\begin{equation}\label{eq:identity}
     (n+1)\EE W_g(S_n)=\EE[S_{n+1}g(S_{n+1})].
\end{equation}
For the upper bound take $g(x)=\sum_{j\in\ZZ,\,j\le x} f(j)$.
This is increasing and bounded by geometric summation.
The contribution of $Z=-1$ gives $W_g(x)\ge\Pr(Z=-1) f(x)$ at
integers, with the other terms nonnegative. Cauchy--Schwarz bounds
$\EE|S_{n+1}|$ by $\sigma\sqrt{n+1}$.

For the lower bound take $g=\op{sgn}$ with $g(0)=0$. Then
$W_g(x)\ge0$ and $W_g(x)=0$ for $|x|>\max |Z|$, where the maximum
is over the finite support. Hence $W_g(x)\le K f(x)$ on the integers
for a fixed $K$. For $m\ge1$,
\[
 \EE S_m^2=m\sigma^2,\qquad
 \EE S_m^4=m\EE Z^4+3m(m-1)\sigma^4 .
\]
These follow by expanding and discarding products with singleton
indices. H\"older gives
$\EE|S_m|\ge(\EE S_m^2)^{3/2}/(\EE S_m^4)^{1/2}\gg\sqrt m$.
Equation~\eqref{eq:identity} now yields the lower bound. Taking
$n$th roots gives capacity $R$.

Finally a universal vertex can be replaced everywhere in a code by
any fixed old letter. All distinguishing positions survive, since
a universal vertex never distinguishes. This preserves every
$\alpha_n$ and makes the graph connected.
\end{proof}

For example $C(X)=49+X^2$ and $t=7$ give an integer capacity 448
with no positive attaining length. Odd lengths have no balanced
patterns at all, illustrating the need to allow a period in
\eqref{eq:prefactor}.

\section{Positive rational interpolation}\label{sec:jets}

The following is the arithmetic step in realizing arbitrary algebraic
numbers. Congruences use derivatives of the \emph{outer} polynomial
before substitution.

\begin{lemma}\label{lem:jets}
Let $K\subseteq\RR$ be a number field of degree $d$. For finitely many
$a_j\in K$ with $a_j>0$, there is a common $u\in K$, $u>0$, and
polynomials $P_j\in\QQ[T]$ of degree $2d$ with all coefficients
strictly positive such that
\[
               P_j(u)=a_j u,\qquad P_j'(u)=a_j .
\]
One can require that $\QQ(u)=K$ and $6<u<8$.
\end{lemma}
\begin{proof}
Write $K=\QQ(y)$ by the primitive element theorem and $a_j=w_j(y)$
for rational polynomials $w_j$. Let $m\in\QQ[X]$ be the monic
minimal polynomial of $y$, and $M=m/(X-y)\in\RR[X]$. For a real
polynomial $f$ of degree at most $d$, consider the conditions
\begin{equation}\label{eq:jets}
     P_j(f)\equiv w_j f,\qquad P'_j(f)\equiv w_j\pmod m ,
\end{equation}
together with a prescribed coefficient of $T^{2d}$. Equating
coefficients in the two remainders gives $2d$ linear equations.
We first find a point where this system is nonsingular and the
coefficients in degrees $1,\ldots,2d$ can all be made positive.

Take $L>0$ large enough that $M(T+L)$ has all coefficients positive.
Each is a polynomial in $L$ with positive leading coefficient.
Since $m$ is separable, $M(y)\ne0$, and we can take
\[
        f_0(X)=X-L+\frac{L-y}{M(y)}M(X).
\]
This is zero at $y$ and equals $X-L$ modulo $M$. The images of the
$d$ roots of $m$ under $f_0$ are distinct, since $M(L)>0$.
A polynomial annihilating both homogeneous congruences must vanish
with its derivative at all these images. Hence it is divisible by
\[
              Q(T)=T^2 M(T+L)^2 .
\]
This monic polynomial has degree $2d$, proving nonsingularity after
fixing the top coefficient. The solution at top coefficient zero
has linear coefficient $a_j$ by evaluation at $y$. Increasing the
top coefficient adds that multiple of $Q$, whose coefficients in
all degrees $2$ through $2d$ are strictly positive. Fix sufficiently
large positive integer top coefficients for all $j$.

The system matrix and right sides are polynomial in the coefficients
of $f$. Nonsingularity and strict positivity in all positive degrees
persist in a neighborhood of $f_0$. Inside it choose $f\in\QQ[X]$
with $u=f(y)>0$. This is possible by a small upward change in the
constant coefficient followed by rational approximation. Each solution
is now rational. At $y$ equations \eqref{eq:jets} imply
\[
      [T^0]P_j=\sum_{i=2}^{2d}(i-1)([T^i]P_j)u^i>0 .
\]
The images of the $d$ conjugates of $y$ remain distinct by shrinking
the neighborhood, so $u$ generates $K$. Finally replace $u$ by
$ru$ and $P_j(T)$ by $rP_j(T/r)$ with positive rational $r$ chosen
so that $6<ru<8$. Both identities survive.
\end{proof}

\begin{proof}[Completion of Theorem~\ref{thm:joint}]
When $S=\{0\}$ apply Lemma~\ref{lem:jets} to the single value $y$
in $\QQ(y)$. Choose a positive integer $D$ clearing all coefficients
and put $C=DP$. Proposition~\ref{prop:stat} gives a connected
realization with capacity $32Dy$ and no positive attaining length.
The necessity argument of the proof for nonzero monoids also covers this case.
\end{proof}

The coordinate change in Lemma~\ref{lem:jets} is useful when $y$
has a larger positive conjugate. There is no ordering hypothesis on
the conjugates of $y$. The perturbation preserves the equations at
all conjugates while controlling positivity at the chosen embedding.

\section{A rational capacity in twenty vertices}\label{sec:odd}

Lavi and Sason \cite[\S8, Question~1]{ls} ask about nonintegral rational
capacities. We give the following elementary application of the
graph--complement method. The lower bound also follows directly from
their Theorem~7.7 by taking the rational frequencies specified below.
Related estimates for sums and products appear in \cite{sch,mergen}.
We include the argument to distinguish this consequence of existing
bounds from the interpolation theorem.

\begin{proposition}\label{prop:odd}
Let $q\ge2$, let $B$ be the disjointness graph on the $q$-subsets of
$[2q+1]$, and set $A=\overline B$. Then
\[
    \Theta(A\union B)=a+b,\qquad
    a=(2q+1)/q,\qquad b=\binom{2q}{q-1}.
\]
This has reduced denominator $q$. At $q=2$ it gives $13/2$.
\end{proposition}
\begin{proof}
Let $N=\binom{2q+1}q=ab$. For $A$ the matrix with entries
$(2q+1)|x\cap z|/q^2$ dominates $J$ by centering the incidence
vectors and has diagonal $a$. For $B$ let $D$ be its adjacency matrix.
The matrix $N(qI+D)/(2q+1)$ has diagonal $b$ and row sum $N$.
Its positivity on the space orthogonal to the constants follows
from $\lambda_{\min}(D)\ge-q$. Indeed, writing $v_S(x)=\ind_{S\subseteq x}$
for $|S|=i\le q$, we have
\[
 Dv_S=(q+1-i)\sum_{T\subseteq S}(-1)^{|T|}v_T .
\]
In order of increasing subset size these spanning vectors exhibit
a triangular action with possible eigenvalues $(-1)^i(q+1-i)$.
This proves the bound. Scaling the two diagonal blocks by
$(a+b)/a$ and $(a+b)/b$, respectively, gives a block diagonal kernel
dominating $J$ by weighted Cauchy--Schwarz. Thus capacity is at most
$a+b$.

At length $n$, in any pattern with $j\le n/2$ positions of type $A$,
use the diagonal code on $j$ opposite pairs and the $b$ subsets
containing a fixed point on each leftover $B$. The size is
$N^j b^{n-2j}=a^j b^{n-j}$. Since $b\ge a$, reflecting $j$ to $n-j$
shows these patterns contribute at least $(a+b)^n/2$. Taking roots
finishes the proof. Equivalently, the pattern with frequency
$a/(a+b)$ for $A$ yields the required type bound in \cite{ls}.
The reduced denominator follows from $\gcd(2q+1,q)=1$.

For clarity, at $q=2$ the Petersen graph $B$ and its complement $A$
have bounds $4$ and $5/2$. In \cite[Theorem~7.7]{ls} take the
frequencies of $(A,B)$ to be $(5/13,8/13)$ and use blocklength 13.
Five diagonal pairs and three unpaired stars give
\[
 \Theta(A\union B)\ge
 2^{h_2(5/13)}(10^5\,4^3)^{1/13}=13/2,
\]
where $h_2$ is binary entropy in bits. The matching upper bound is
$5/2+4$. Thus this instance of their Question~1 is already a
consequence of their type inequality and the classical graph bounds.
\end{proof}

\noindent
No nonintegral rational has a positive integral power, so none of these
graphs attains capacity. Adding a universal vertex preserves this
conclusion.

\section{The inverse problem}\label{sec:theorems}

For a finite nonempty simple graph $G$ let
\[
   \alpha_n(G)=\alpha(G^{\str n}),\quad
   \Theta(G)=\sup_{n\ge1}\alpha_n(G)^{1/n},\quad
   \Len(G)=\{n\in\NN:\alpha_n(G)=\Theta(G)^n\}.
\]
The input letters of a zero-error code are vertices. A distinguishing
position in two words has distinct nonadjacent letters. Each distinct
pair in a code must have such a position. Strong powers encode this
convention, with the empty word giving $\alpha_0=1$.
We work in alphabet units as in Shannon \cite{shannon}. Write
$F_n=\alpha_n(G)/\Theta(G)^n$ for the normalized code profile.
Concatenation gives $F_{i+j}\ge F_i F_j$. Thus $\Len(G)$ is an
additive submonoid of $\NN=\{0,1,\ldots\}$.

Lov\'asz's pentagon theorem \cite{lovasz} is an exact radical example.
Work on extremal growth of the initial powers \cite{prefix} and on
attainment \cite{ls} motivates the inverse problem. Which prescribed
numbers can occur at the same time? Theorem~\ref{thm:joint} showed that any
attainment monoid occurs, and gave a classification along algebraic
rays, allowing an integer scaling. Here we remove the scaling in
ranges where the target is large.

The term universality can refer to different questions here.
Luchnikov, Wittebol and Zuiddam \cite{lwz} embed countable partial
orders into the asymptotic graph homomorphism order. Our data are
integer code sizes of a single graph at specified finite lengths.
Theorem~\ref{thm:prefix} couples these integers to the exact capacity
and all equality lengths. Theorem~\ref{thm:jointloss} additionally
prescribes a polynomial order of loss when no positive length attains
capacity. The thresholds and the lower bound on the normalized
prefix are part of both assertions.

\begin{theorem}[Exact roots]\label{thm:roots}
For every $k\ge1$ there are $M_k,B_k$ such that for each integer
$m\ge M_k$ there exists a finite connected graph $G$ with
\[
  \Theta(G)=m^{1/k},\qquad
  \alpha_k(G)=m,\qquad
  \Len(G)=k\NN,\qquad |V(G)|\le B_k m^{1/k}.
\]
\end{theorem}

No condition on the prime factors of $m$ is required. For large prime
$m$ the degree is $k$ by Eisenstein. For $m$ a perfect $k$th power the
first attaining length is still $k$. Since $\alpha_n(G)\le |V(G)|^n$,
the exponent in the order bound is optimal. The constants in this
paper can be extremely large.

\begin{definition}[Feasible prefix]\label{def:data}
Fix $T>0$, $N\in\NN$ and an additive submonoid $S$ of $\NN$. A real
table $(F_n)_{0\le n\le N}$ is feasible if
\begin{align}
  &F_0=1,\quad 0<F_n\le1,\quad
    F_iF_j\le F_{i+j}\quad(i+j\le N),\label{eq:law}\\
  &T^nF_n\in\NN,\quad F_n=1\ \Longleftrightarrow\ n\in S
      \qquad (0\le n\le N),\label{eq:agree}\\
  &T^s\in\NN\qquad(s\in S).\label{eq:pow}
\end{align}
The last condition includes lengths outside the table.
\end{definition}

\begin{theorem}[Exact prefix and full attainment set]\label{thm:prefix}
Fix $N,S$ as above and $\eps>0$. In each of the following regimes
there exists $B\ge1$ such that, for every allowed $T\ge B$ and
\emph{every} table with $F_n\ge\eps$ through $N$, feasibility is
equivalent to the existence of a finite connected graph satisfying
\begin{equation}\label{eq:target}
 \Theta(G)=T,\quad \Len(G)=S,\quad |V(G)|\le BT,\quad
 \alpha_n(G)=T^nF_n\quad(0\le n\le N).
\end{equation}
The regimes are
\begin{enumerate}
\item $S\ne\{0\}$, with arbitrary real $T$.
\item Any $S$, with $T^k\in\NN$ for a fixed positive integer $k$.
\item Any $S$, with $T=b+\sum_{j=1}^h n_j a_j$, where $n_j\in\NN$,
$b$ is real algebraic, and $a_j$ are fixed positive real algebraic
numbers. The offset $b$ is fixed as well.
\end{enumerate}
The bound may depend on the fixed data, including the family in
(ii) or (iii). It is independent of the individual table, target
and multiplicities $n_j$.
\end{theorem}

The necessity of the conditions follows directly from code sizes and
concatenation. Theorem~\ref{thm:roots} follows from (i) with $N=0$,
$S=k\NN$, $\eps=1$ and $T=m^{1/k}$. For (iii) one must fix the family
before taking the threshold. It gives no uniform conclusion on algebraic
numbers of unrestricted height or degree.

\begin{theorem}[Entire profiles]\label{thm:all}
Suppose $F:\NN\to\RR$ has finite range and $F_k=1$ at some $k>0$.
There exists $B=B(F)\ge1$ such that for every $T\ge B$ there is
a connected graph of order at most $BT$ and capacity $T$ with
$\alpha_n(G)=T^nF_n$ for \emph{all} $n$ if and only if
\eqref{eq:law} holds at every length and $T^nF_n\in\NN$ for all $n$.
\end{theorem}

For example, put $F_{2j}=1$ and $F_{2j+1}=1/3$. Every sufficiently
large multiple $T$ of three supports this entire sequence.
The return to one matters. Theorem~\ref{thm:all} does not address
arbitrary nonattaining sequences.

\runin{Proof strategy}
The finite-field input is presented in Section~\ref{sec:pairs} and
proved in Appendix~\ref{app:pair}. Three alphabets give a common
arithmetic expansion at every needed degree. A code using several
different alphabets simultaneously is controlled by summing six
bounds on individual words. Equality makes its length a sum of
permitted lengths. Two further alphabets permit a large component
to supply the exact capacity even when we forbid attainment.

\section{Fractional rank bounds with real weights}\label{sec:rank}

A fractional representation of an alphabet, over a field of prime
characteristic $\ell$, gives each letter $x$ two $D\times d_x$
matrices $U_x,V_x$ over $\FF_\ell$, with $U_x^{\mathsf T}V_x=I_{d_x}$
and $U_x^{\mathsf T}V_y=0$ whenever $x,y$ are distinguishable.
Allow $d_x=0$. The letter has weight $d_x/D$. We call the reciprocal
of a constant positive weight the \emph{cost} of the representation.
This is a form of the fractional Haemers bound \cite{haemers,bc}.
In this paper a graph construction may use a separate representation
for each field.

\begin{lemma}\label{lem:rules}
For any code $C$ at length $n$ and any weights $\mass(x)$ furnished
by a representation or a finite convex combination of representations
in one field,
\begin{equation}\label{eq:kraft}
       \sum_{w\in C}\prod_{j=1}^{n}\mass(w_j)\le1.
\end{equation}
Strong products multiply weights. A complete join preserves the
weights within each part. For a disjoint union of parts $A_i$, one
may use any probability vector $(\lambda_i)$ and give $x\in A_i$
the weight $\lambda_i\mass_i(x)$. If all choices have positive
probability and \eqref{eq:kraft} is tight, then every choice of the
constituent representations in the $n$ positions gives equality.
\end{lemma}

\begin{proof}
For fixed representations at the positions, concatenate over all words
the tensor products of their columns. The two column families are
biorthogonal. Thus $\sum_w\prod_j d_{j,w_j}\le\prod_j D_j$. Choose
the representations independently at each position and average.
If the average is one then all supported outcomes have value one.
Tensor products implement strong products. For a complete join,
take the tensor product of the ambient spaces of the different parts,
using identity matrices on unselected factors. For a disjoint union,
choose part $i$ with probability $\lambda_i$ and use zero columns
everywhere else. This also proves the rules for nested combinations.
\end{proof}

A useful consequence of equality is the following. At each disjoint
union in the construction prescribe one positive-probability branch.
Make all these choices at every position, including independent
choices inside different parts of a join. An attaining code contains
a word consistent with these choices wherever the corresponding
letters occur. Indeed the conditional sum is one, so some word has
positive conditional weight.

\section{Complementary alphabets}\label{sec:pairs}

We use pairs $P,H$ on the same $L$ letters. Any two different letters
are distinguishable in at least one member of the pair. This gives
$L$ diagonal messages in $P\str H$. Each pair has a distinguished
prime $p$ and integers $a,b>0$ with $ab<L$. Require the following costs
in all prime fields.
\begin{center}
\begin{tabular}{@{}lcc@{}}\toprule
Field & $P$ & $H$\\\midrule
$\ell=p$ & $a$ & $L/a$\\
$\ell\ne p$ & $L/b$ & $b$\\\bottomrule
\end{tabular}
\end{center}
Taking parallel copies raises $L,a,b$ to the same positive integral
power and preserves the diagonal property. In particular $L/(ab)$
and $L/b$ can both be made arbitrarily large.

\begin{lemma}\label{lem:pairs}
There is such a pair with $(p,L,a,b)=(2,63,7,7)$. For each prime
$p\equiv1\bmod4$ there is one with $L$ a power of two.
\end{lemma}

The first pair uses the symplectic graph on 63 vertices and the $E_7$
root lines \cite{leung}. The second uses quarter-orthogonality graphs,
modular polynomial bounds and Hadamard matrices
\cite{frankl,briet,xia}. Appendix~\ref{app:pair} supplies the details
including the auxiliary characteristic-two case. These families
are used for their different characteristics and coprime orders.

\subsection{Six tests}

Use five pairs indexed by $i=0,\ldots,4$ with distinct primes
$2,5,13,17,29$, in that order. The set of test characteristics is
$\pr=\{2,3,5,13,17,29\}$. Fix a large $Z>6$. By taking powers assume
$L_i/(a_i b_i)>(2Z)^6$. Allow a real parameter $t_i$ in the interval
\begin{equation}\label{eq:band}
   I_i=\left(\frac{L_i}{2Zb_i},\,\frac{L_i}{Zb_i}\right).
\end{equation}
In particular $1<t_i<L_i$. Assign a letter in $P_i$ the vector $e_i$
and value $t_i$, and a letter in $H_i$ vector $-e_i$ and value
$L_i/t_i$. The value is an accounting device. The actual rank weight
in characteristic $\ell$ is the reciprocal of that value times
$\chg_\ell(e_i)$ or $\chg_\ell(-e_i)$, respectively, where
\[
 z_{i,\ell}=\begin{cases}
     t_i/a_i& \ell=p_i,\\
     t_i b_i/L_i&\ell\ne p_i,
 \end{cases}\qquad
 \chg_\ell(s)=\prod_{i=0}^4 z_{i,\ell}^{s_i}\quad(s\in\ZZd).
\]
Under products the vectors add and the values multiply. In a disjoint
union of parts of positive values $v_j$, use probabilities proportional
to $v_j$. Its value is $\sum_j v_j$ and the vector depends on the
selected part. The formula for the weight remains valid with the new
value. A complete join keeps the values and vectors of each part.

\begin{lemma}[Detection]\label{lem:detect}
For $s=0$ we have $\sum_{\ell\in\pr}\chg_\ell(s)=6$.
For every other integral vector the sum is at least $Z$.
\end{lemma}
\begin{proof}
When all entries are nonpositive, take $\ell=3$. Every negative entry
contributes at least $Z$. Otherwise let $s_j$ be a largest entry,
positive, and take $\ell=p_j$. Factor $j$ contributes at least
$(2Z)^{5s_j}$, and each other factor contributes at least
$(2Z)^{-s_j}$. The result follows since $s_j\ge1$.
\end{proof}

\section{An arithmetic expansion with three factors}\label{sec:digits}

Choose a maximum degree $D$ and a lower bound $\eta>0$. The next
lemma permits every needed alphabet size to be integral even when
$T$ is irrational.

\begin{lemma}\label{lem:digits}
The first three pairs can be fixed, depending only on $Z$, so that
for all sufficiently large real $T$ there exist integers $r_0,r_1,r_2$
satisfying
\[
    L_i\mid r_i,\qquad t_i=r_i/T\in I_i,\qquad
    T\le r_i\le CT ,
\]
where $C$ is fixed. For every $0\le d\le D$, every integer
$m\ge\eta T^{d+1}$ has a representation
\begin{equation}\label{eq:radixdigits}
        m=\sum_{u\in U}\prod_{j=1}^d r_{i(u,j)},\qquad
        i(u,j)\in\{0,1,2\}.
\end{equation}
Repeated terms are allowed. When $m\le T^{d+1}$, $|U|\le T$.
The threshold can depend on $Z,\eta,D$.
\end{lemma}

\begin{proof}
The first order $L_0$ is odd. Fix $u_0\in I_0$. By taking the next
two powers sufficiently large, choose positive odd integers $c_1,c_2$
such that $c_i u_0\in I_i$. Indeed the intervals have lengths
exceeding $2u_0$. In particular $\gcd(c_2 L_0,L_2)=1$.
Fix a large integer $H_0$ to be chosen below. Take $r_0$ a multiple
of $L_0$ in $[u_0T,u_0T+L_0 L_2]$ such that $L_2\mid c_2r_0+1$.
Put
\[
   r_2=c_2r_0+1,\qquad r_1=c_1r_0+h,\qquad
   H_0\le h\le H_0+L_1,\quad L_1\mid r_1 .
\]
Then $r_i/T$ lie in the required intervals for all large $T$.
One may take $C=\max_i L_i$ over these three orders, independent
of $H_0$.

For $d=0$, take $m$ empty products. For $d\ge1$ write the least
nonnegative residue of $m$ modulo $r_0$ as $hq+s$ with $0\le s<h$.
The integer
\[
       u=q r_1 r_2^{d-1}+s r_2^d
\]
has the same residue and is a sum of degree-$d$ products. It satisfies
\[
       u\le(CT/H_0+H_0+L_1)(CT)^d.
\]
Given the current tolerance $\eta'$, choose $H_0$ large and then
$T$ sufficiently large to make this at most $\eta'T^{d+1}/2$.
For $m\ge\eta'T^{d+1}$ the quotient $(m-u)/r_0$ is a nonnegative
integer at least $(\eta'/(2C))T^d$. Represent the quotient recursively
and prepend $r_0$ to each product. Only finitely many tolerances
$\eta/(2C)^j$, $0\le j\le D$, occur, so one choice works for them
all. Finally each degree-$d$ term is at least $T^d$, giving the
claimed count.
\end{proof}

\runin{Why use two corrections}
Using $r_2\equiv1\bmod r_0$ alone could require nearly $r_0$ terms.
Their cost could exceed a small admissible target. The second
residue $h$ reduces the coefficient of $T$ in the correction to
an arbitrarily small fixed constant.

\section{Realizing the prescribed lengths}\label{sec:construction}

We first specify a finite list of positive lengths $j$ with target
integers $m_j=T^j f_j$, $\eta\le f_j\le1$. Here $\eta\le1$ and
$Z\eta>6$. Take $D$ at least the largest $j-1$ and apply
Lemma~\ref{lem:digits} once for the entire list. We form a complete
join of the following parts. Different copies in a disjoint union
are distinguishable. Letters in different parts of the join are
confusable.

\begin{enumerate}
\item For $i=0,1,2$, take $(r_i/L_i)$ disjoint copies of $H_i$ as
a single part. Its value is $T$, its vector is $-e_i$, and its
assigned length is zero.
\item For each $j$ expand $m_j$ by \eqref{eq:radixdigits} with $d=j-1$.
Take one part
\begin{equation}\label{eq:offer}
       A_j=\bigsqcup_{u\in U_j}\ \mathop{\boxtimes}_{l=1}^{j-1} P_{i(u,l)} .
\end{equation}
Its value is $\sum_{u}\prod_l t_{i(u,l)}=m_j/T^{j-1}=Tf_j$.
In component $u$ the vector is $\sum_l e_{i(u,l)}$. The assigned
length is $j$. The product at $j=1$ has one letter.
\end{enumerate}

For a letter $x$ write $s(x)$ for its vector, $j(x)$ for its assigned
length and $f(x)$ for the factor in its value $Tf(x)$. For a word $w$
put
\[
   s(w)=\sum_i s(w_i),\qquad f(w)=\prod_i f(w_i).
\]
Write $d(s)=s_0+s_1+s_2+s_4$. We reserve the unused coordinates
3 and 4 for Section~\ref{sec:never}. For all letters,
\begin{equation}\label{eq:account}
           d(s(x))=j(x)-1 .
\end{equation}

\begin{lemma}[Bound and equality]\label{lem:bound}
Every code $C$ in the join satisfies
\begin{equation}\label{eq:code}
 \sum_{w\in C}\frac{\sum_{\ell\in\pr}\chg_\ell(s(w))}{f(w)}
        \le6T^n .
\end{equation}
It has size at most $T^n$. If equality holds in the size bound then
every word is balanced, meaning $s(w)=0$, and has $f(w)=1$. In
addition the conditional equality conclusion of Lemma~\ref{lem:rules}
applies in every characteristic.
If every balanced word has $f(w)\le F_n$ where $\eta\le F_n\le1$,
then $|C|\le T^n F_n$.
\end{lemma}
\begin{proof}
Sum \eqref{eq:kraft} for the six characteristics and multiply by
$T^n$. This is \eqref{eq:code}. A balanced word contributes $6/f(w)$.
An unbalanced word contributes at least $Z>6/\eta$ by
Lemma~\ref{lem:detect}. This proves all size bounds. Equality at $T^n$
forces equality termwise and in each of the six original inequalities.
\end{proof}

\begin{lemma}[Exact codes]\label{lem:codes}
There is a code of size $m_j$ at every listed length $j$.
The entire join has order at most $(3C+J C^D)T$ for $J$ listed lengths,
taking $C\ge\max_{i\le2} L_i$.
\end{lemma}
\begin{proof}
In the first coordinate use $A_j$. For its component $u$, pair
its $l$th factor with a letter from the negative part indexed by
$i(u,l)$ in position $l+1$. Use the same underlying symbol in both
members of each pair, and all copy labels. This gives
$\prod_l r_{i(u,l)}$ messages. The first position distinguishes
different $u$. Thus these counts add exactly, even though the later
part labels may depend on $u$. For the order bound the negative parts
contain $\sum_i r_i$ letters in total, and each $A_j$ uses at most
$T$ products with at most $C^D$ letters each.
\end{proof}

\begin{proof}[Proof of Theorem~\ref{thm:prefix}(i)]
List all lengths $1,\ldots,N$ with the specified factors $F_j$, and
include a finite positive generating list for $S$ with factors one.
To obtain generators, take a positive $k\in S$ and the least occurring
positive element of each residue class modulo $k$, along with $k$.
Repeated lengths need only be listed once by \eqref{eq:agree}.
The required integrality holds by \eqref{eq:agree}--\eqref{eq:pow}.
Use $\eta=\min(\eps,1)$.

For $n\le N$, in a balanced word \eqref{eq:account} implies
$\sum_i j(w_i)=n$. The positive assigned lengths thus lie in the
prefix and \eqref{eq:law} gives $f(w)\le F_n$. Lemmas
\ref{lem:bound} and \ref{lem:codes} give the exact prefix.
Every listed generator attains $T$ in root units, hence the capacity
is $T$ and $\Len(G)$ contains $S$. Conversely, equality at any length
requires a balanced word all of whose factors are one. Its assigned
lengths belong to $S$ and sum to that length. This proves equality
of the two monoids. Adding a universal vertex, if needed, preserves
all code sizes as in Section~\ref{sec:jets}. Enlarging $B$ absorbs its cost and all
thresholds.
\end{proof}

\begin{proof}[Proof of Theorem~\ref{thm:all}]
When \eqref{eq:law} holds, $F_{n+k}\ge F_n$. In each residue class
modulo $k$ choose the first occurrence of each value taken in that
class. There are finitely many, so some $D\ge k$ satisfies
\begin{equation}\label{eq:return}
 \forall n\ \exists r\le D,\ j\ge0,\qquad n=r+jk,\quad F_n=F_r.
\end{equation}
Take the positive minimum of $F$ as $\eta$. List all lengths
$1,\ldots,D$. At any $n$, a balanced word has factor at most $F_n$
by the full supermultiplicative inequalities. Lemma~\ref{lem:bound}
applies at this length. For the reverse inequality concatenate the
code for $r$ (empty at zero) with $j$ copies of the code for $k$.
Since $F_k=1$, its size is $T^nF_n$. This proves sufficiency with a
bound uniform in $F$ if $k,D,\eta$ in \eqref{eq:return} are fixed.
If the laws fail, necessity already rules out every realization.
\end{proof}

\section{Forbidding every positive attaining length}\label{sec:never}

Assume $S=\{0\}$, so all prescribed positive factors are strictly below
one. Keep the low parts for the lengths $1,\ldots,N$ and the three
negative parts. We need additional letters that force the capacity to
be $T$ in the limit. A new part must obey three restrictions.
Its contribution to \eqref{eq:code} must still have the stated form.
It must preserve \eqref{eq:account}, and each new assigned length must
be zero or exceed $N$. Finally there must be a supported choice in the
conditional equality argument which rules out every balanced positive
length word of factor one.

\subsection{A disjoint union at a stationary parameter}\label{sec:stage}

For one of the pairs $P_i,H_i$ let $C(X)=\sum_j c_j X^j\in\NN[X]$
with $c_0>0$. Form
\begin{equation}\label{eq:stage}
      U_i(C)=\bigsqcup_j c_j(\pow{P_i}j\str H_i),\qquad
      V_i=L_i C(t_i)/t_i .
\end{equation}
This part has value $V_i$ and vector $(j-1)e_i$ in a term of degree
$j$. Give each individual component probability
$t_i^j/C(t_i)$ as in Section~\ref{sec:pairs}. If
$t_i C'(t_i)=C(t_i)$, the capacity of $U_i(C)$ is $V_i$.
Here and below the index $i$ for these additional parts is either
3 or 4.

To prove this assertion, use Lemma~\ref{lem:bound} with value $V_i$
in place of $T$ and all factors one for the upper bound. For a
lower bound draw $n$ components independently with the indicated
probabilities. Write $s$ for the total of their degrees minus $n$.
Then $s$ has mean zero and variance $O(n)$. For any pattern with
that total, pair as many $P_i,H_i$ coordinates as possible on the
diagonal. The code size is at least $L_i^{\min(n,n+s)}$. Dividing
by the product $L_i^n t_i^s$ of the individual component values
gives at least $L_i^{-|s|}$ since $1\le t_i\le L_i$.
Patterns are mutually distinguishable. Chebyshev's inequality puts
at least half their probability on $|s|\le A\sqrt n$ for some fixed
$A$. The resulting code has size at least
$V_i^n L_i^{-A\sqrt n}/2$, which suffices.
For fixed degree bound $D'$ the order obeys
\begin{equation}\label{eq:ord}
       |V(U_i(C))|\le V_i L_i^{D'+1},
\end{equation}
since each component has value at least one.

For every integer $K\ge2$ we can make the only degrees $0,K$ with
integer value $V_i$. Choose rational $t_i\in I_i$ and scale the
polynomial $(K-1)+(X/t_i)^K$ by a positive integer so that both
its coefficients and the value $V_i$ are integral. Stationarity is
immediate. In particular the choice of degree zero has positive
probability.

\subsection{The radical case}

Fix $k\ge1$ with $T^k$ integral. Put $K=k(N+1)$ and $d=K-1$,
so $K>N$ and $T^K$ is integral. On pair 3 take a fixed stationary
graph $U=U_3(C)$ of degrees $0,2$ and positive integer value $c$.
Take the arithmetic expansion with
$\eta=\min(\eps,1/2)$, $Z>6/\eta$ and degree bound at least $d$.
Since $r_0\le CT$ (here $C$ denotes the order bound of
Lemma~\ref{lem:digits}), the integer
\[
        m=T^K-c r_0^d
\]
is at least $T^K/2$ for all large $T$. Construct the part \eqref{eq:offer}
for this $m$ at length $K$ and adjoin to it, by disjoint union, one
exceptional component $\pow{P_0}d\str U$. Its additional value is
$c t_0^d$. Thus the combined part has value
\[
        m/T^d+c t_0^d=T.
\]
Every letter in it has assigned length $K$ and factor one. The
exceptional vectors are $d e_0+(j-1)e_3$, so \eqref{eq:account}
continues to hold. Use this combined part in the complete join.

The bound on the prefix is unchanged because an assigned length $K$
cannot occur in a balanced word of length at most $N$. At equality in
the full bound, make the supported choice of the exceptional component
and degree zero in $U$ at every position. Some word must survive this
choice. It has no positive low letter since all such letters have
factor below one. Each use of the combined part contributes $-1$
on coordinate 3, and no other letter of this word contributes there.
Balance excludes all such uses. Only assigned lengths zero remain,
impossible for a balanced word of positive length.

To establish the lower bound on capacity, use the $K$ positions as
one block. The ordinary components supply $m$ mutually distinguishable
words. Pair the exceptional $d$ factors with the corresponding negative
parts and leave the $U$-letter free. This realizes $r_0^d$ disjoint
copies of $U$, distinguishable from the ordinary words. The graph
$\overline K_m\union r_0^d U$ has capacity $m+r_0^d c$.
Indeed for any nonempty $X$ and integers $a,b\ge0$ with $a>0$,
\begin{equation}\label{eq:padding}
 \alpha_n(\overline K_b\union aX)=
   \sum_{j=0}^n\binom nj b^{n-j}a^j\alpha_j(X).
\end{equation}
This follows by partitioning words according to the selected positions
and copy labels. Substituting the upper bound $\Theta(X)^j$ and, for
any $0<r<\Theta(X)$, the lower bound $c_r r^j$ with $c_r>0$ gives
capacity $b+a\Theta(X)$. The latter lower bound follows by repeating
a single block with root rate above $r$ and padding a bounded remainder.
Hence the $K$-block construction gives capacity at least
$(m+r_0^d c)^{1/K}=T$. The exceptional component has fixed order.
The other parts have linear order by Lemma~\ref{lem:codes}. This
proves Theorem~\ref{thm:prefix}(ii), including $N=0$.

\subsection{The affine algebraic case}\label{sec:affine}

Here the arithmetic input is the following strengthened form of the
positive interpolation in Section~\ref{sec:jets}. We give its proof now to specify
precisely why the family in Theorem~\ref{thm:prefix}(iii) is fixed.

\begin{lemma}[Integral tangency]\label{lem:tangent}
Let $I$ be an open interval in the positive reals, $b$ real algebraic,
and $a_1,\ldots,a_h$ positive real algebraic with $h>0$. There are a
single $t\in I$ and fixed integers $D,M$ such that for
$T=b+\sum n_j a_j$, $n_j\in\NN$, $\sum n_j\ge M$, there exists
$C\in\NN[X]$, $\deg C\le D$, $C(0)>0$, with
\[
            C(t)=tT,\qquad C'(t)=T.
\]
\end{lemma}
\begin{proof}
Use the number field $K$ generated by the data and the simultaneous
interpolation of Lemma~\ref{lem:jets}. Rational rescaling puts the
common generator $u$ in $I$. Write $D_0=2[K:\QQ]$. We have rational
$P_j$ of degree $D_0$, positive in every coefficient, with
$P_j(u)=u a_j$, $P'_j(u)=a_j$. For each $v\in\{b,a_1,\ldots,a_h\}$
choose $G_v\in\QQ[X]$ of degree below $D_0$ with
$G_v(u)=v,\ G'_v(u)=0$. For instance, if $m$ is the minimal polynomial
of $u$ and $g(u)=v$, add $m h_1$ to $g$ where
$h_1(u)=-g'(u)/m'(u)$, then reduce modulo $m^2$.
Let $H=m^2$ with $m$ monic. Fix a positive integer $A$ clearing
$H$ and every $G_v$.

Take a large integer $s$ divisible by $A$, put $B=As$, $\delta=1/B$,
and $t=u+\delta\in I$. The rational polynomials
\[
      P_j^*(X)=P_j(X-\delta)+\delta G_{a_j}(X-\delta)
\]
are still positive in every degree through $D_0$ for sufficiently
large $s$. At $t$ their value and derivative are $t a_j$ and $a_j$.
Clear all their denominators by a common integer $L$, obtaining
$V_j=LP_j^*$.

We next obtain signed integer polynomials with the unscaled slopes.
The polynomial $B^{D_0}H(X-1/B)$ is integral and congruent
coefficientwise to $(-1)^{D_0}$ modulo $s$. Indeed the leading
term gives $(BX-1)^{D_0}$, and every lower term involves at least one
factor $B$ with denominator dividing $A$. Consequently
\[
 J(X)=\frac{1-(-1)^{D_0}B^{D_0}H(X-1/B)}s\ \in\ZZ[X],\qquad
 J(t)=1/s,\qquad J'(t)=0 .
\]
Set $E=(s/A)J$ and $\Delta=(s/A)J^2$. They take values $1/A$ and
$\delta$ at $t$, both with derivative zero. Thus
\[
         U_v(X)=X E(X)\,(A G_v)\big(X-\Delta(X)\big)
\]
has integer coefficients, $U_v(t)=t v$ and $U'_v(t)=v$.
Starting from the highest coefficient down to degree $D_0$, remove
any negative coefficient by adding a suitable nonnegative integral
multiple of $X^{i-D_0} B^{D_0}H(X-\delta)$. This preserves both
identities and higher coefficients. Call the corrected polynomials
$W_v$. Their degrees are bounded independently of the multiplicities.

Finally write $n_j=q_j L+r_j$ with $0\le r_j<L$. Use
\begin{equation}\label{eq:repair}
       C=W_b+\sum_j r_j W_{a_j}+\sum_j q_j V_j.
\end{equation}
The first two terms range over a finite set. They are nonnegative
from degree $D_0$ up. At all lower degrees, the final sum dominates
every possible negative coefficient strictly once $\sum n_j$ is
large, since all $V_j$ have positive integer coefficients there.
The asserted identities follow by linearity.
\end{proof}

\begin{proof}[Completion of Theorem~\ref{thm:prefix}(iii)]
It remains to treat $S=\{0\}$. For a fixed $Z$ and the two extra pairs,
take $U_4$ of degrees $0,N+2$ and integer value $c$. Apply
Lemma~\ref{lem:tangent} in $I_3$ to the offset and slopes divided
by $cL_3$. For all sufficiently large allowed $T$ the sum of
multiplicities is large enough, since the slopes are fixed and
positive. If there are no slopes the large-target statement is vacuous.
Equation~\eqref{eq:stage} gives $U_3$ of value $T/c$ and order $O(T)$
by \eqref{eq:ord}. Add $U_3\str U_4$ as a part of the join with
the low and negative parts. Its value is $T$ and its capacity is
at least $T$ by product codes and the stationary estimates. Its
letters of degrees $(h,j)$ have vector $(h-1)e_3+(j-1)e_4$,
assigned length $j$ and factor one. This proves \eqref{eq:account}
and preserves the short-length bounds. Under conditional equality
select both zero degrees in this part. The surviving word cannot
use any positive low letter. All its assigned lengths would then
be zero. This is impossible at positive length. The bound on the
order and the universal vertex conclude the proof.
\end{proof}

\section{A scaling corollary}\label{sec:scaled}

\begin{corollary}\label{cor:scaled}
Let $y>0$ be real algebraic. For fixed $N,S$ and a table $F$ there
exist a positive integer $c$ and a connected graph of capacity $cy$
with $\Len(G)=S$ and $\alpha_n(G)=(cy)^n F_n$ for $n\le N$ exactly
when \eqref{eq:law} and the agreement in \eqref{eq:agree} hold and
\[
    y^n F_n\in\QQ\quad(n\le N),\qquad y^s\in\QQ\quad(s\in S).
\]
If $F$ has finite range, $F_k=1$ for some $k>0$ and $y>0$ is arbitrary,
an entire profile at capacity $cy$ exists for some positive integer
$c$ exactly when the laws and $y^n F_n\in\QQ$ hold at all lengths.
\end{corollary}
\begin{proof}
Necessity follows by dividing integer code sizes by $c^n$.
For the prefix take a common denominator of the finite table and
of $y^s$ for a finite set of generators of $S$. Any sufficiently
large multiple $c$ gives integral data at $T=cy$ (the zero-index
condition already holds). Apply Theorem~\ref{thm:prefix}(iii)
with the single slope $y$ and zero offset. For the full profile
use \eqref{eq:return} to clear denominators through $D$, including
$y^k$. At every later index the target is a product of one of the
cleared values and a power of $(cy)^k$. Theorem~\ref{thm:all} applies.
\end{proof}

Here is a useful special case of the first assertion. Any finite list
of positive integers $a_0,\ldots,a_N$ satisfying $a_0=1$ and
$a_{i+j}\ge a_i a_j$ within its domain is the initial profile of
a graph after replacing $a_i$ by $c^i a_i$ for a common integer $c$.
Choose a rational $y>\max_{1\le i\le N}a_i^{1/i}$ for $N>0$, put
$F_i=a_i/y^i$, and take $S=\{0\}$. For $N=0$ any positive rational
$y$ works.

\subsection{An integer construction with two coprime alphabets}
We record the arithmetic underlying the case of
Theorem~\ref{thm:prefix} for integral targets. It illustrates why divisibility by an
alphabet size need not survive as a restriction on $R$.
Fix a finite positive list generating $S$ and choose $D\ge1$ with
every listed length at most $D+1$. Use $A=63^D$, $B=128^D$.
For a generator $n$ and $R\ge(AB)^{D+1}$, the coprime sizes
$A^n,B^n$ give $R=uA^n+vB^n$ with $u,v\ge0$.
Indeed choose $u<B^n$ in the required residue class modulo $B^n$.

Partition the residues $0,\ldots,R-1$ into intervals of the chosen
lengths. For each interval starting at $a$ of length $C^n$, where
$C=A$ or $B$, take all offsets $\boldsymbol o\in(\ZZ/R\ZZ)^n$
of sum $a$. Use the boxes
\[
       \prod_{i=0}^{n-1}\{o_i+C^i j:0\le j<C\}.
\]
Summing coordinates recovers the interval, then the base-$C$ digits
recover the choices and offsets. These boxes are disjoint and fill
the torus, since there are $R^{n-1}$ offsets for each interval.
Only $O_D(R)$ one-coordinate labels occur. The two complementary
alphabet pairs on 63 and 128 points supply a diagonal code inside each
box. Their independent equality constraints force a saturated word to
balance each type of slot. Its length is consequently a sum of generator
lengths. The finite subspace and overlap certificates implementing this
last implication are in \code{TorusWeights.lean} through
\code{EventualAttainment.lean}. For the empty positive list the
$R+28$ construction in Section~\ref{sec:loss} suffices.

\section{Algebraic values from stationary mixtures}\label{sec:algebra}
Equation~\eqref{eq:sum} and Proposition~\ref{prop:stat} allow a direct
test of which algebraic values a stationary mixture can produce.
Here $Q$ denotes the polynomial $C$ of Section~\ref{sec:stat}.
\begin{example}[A smaller positive conjugate]
Take $Q=20672+3X^2+37X^3+X^4$ and $t=(\sqrt{969}-19)/2$.
The identity $t^2+19t=152$ gives $Q(t)/t=Q'(t)=5320-51t$.
The connected graph has $73\,111\,553$ vertices and capacity
\[
      185744-816\sqrt{969}.
\]
Its other conjugate $185744+816\sqrt{969}$ is positive and
strictly larger. In particular, an algebraic Shannon capacity need not
be the largest real root of its minimal polynomial.
\end{example}

\begin{theorem}[Affine algebraic families]\label{thm:affine}
Fix real algebraic $b$ and a finite nonempty list of positive real
algebraic $a_1,\ldots,a_r$. There is an integer $M$ such that for every
$\boldsymbol n\in\NN^r$ with $\sum_i n_i\ge M$ there is a connected
graph with
\[
 T=b+\sum_i n_i a_i,\quad \Theta(G)=T,\quad \att(G)=\{0\},
 \qquad \alpha_j(G)\asymp_G T^j/\sqrt{j+1}.
\]
Separately, all sufficiently large targets in the family have connected,
never-attaining realizations of order $O_{a,b}(T)$.
\end{theorem}
Section~\ref{sec:hierarchy} gives both properties on one graph. For example every
sufficiently large integer translate of $\sqrt2-\sqrt3$ occurs. So do
all $n\sqrt2+m\sqrt3-\sqrt6$ with $m+n$ sufficiently large, even on
the boundary $mn=0$. One common threshold covers the whole family.

\begin{proof}[Construction outline for the arithmetic step]
Call $U$ a tangent for $z$ at $t$ if
$U(t)=zt/32$ and $U'(t)=z/32$. Addition of tangents adds targets.
We explain how rational Hermite interpolation gives nonnegative
integral coefficients simultaneously for a cofinite set of count vectors.

Choose a primitive element $y$ of the field generated by the data,
of degree $d$, and write $a_i=w_i(y)$ and $b=v(y)$ with rational
polynomials. The interpolation construction uses a common point
$u=f(y)$ and degree $D=2d$. It gives rational polynomials $P_i$ with
positive coefficients through degree $D$, satisfying
$P_i(u)=a_i u$, $P_i'(u)=a_i$. It also gives $G_i$ with value $a_i$
and derivative zero, an analogous $W$ for $b$, and a monic $H$ of
degree $D$ vanishing doubly at $u$.

Here is the positivity argument. With $m$ the minimal polynomial of $y$,
work first over $\RR$ and prescribe $f(y)=0$ and
$f(X)\equiv X-L\bmod m(X)/(X-y)$ for a large $L$. The interpolation
nodes are distinct. The monic homogeneous solution is $X^2$ times the
square of the shifted cofactor, with strictly positive coefficients
from degree two upwards for large $L$. Add a sufficiently large common
integer multiple of this polynomial. The linear coefficients are
$a_i>0$. Perturb $f$ to rational coefficients with $f(y)>0$ small,
solving the two congruences modulo $m$ with fixed leading coefficient.
The system is nonsingular nearby. The constant term is positive by
$P_i(0)=\sum_{j\ge2}(j-1)[X^j]P_i\,u^j$. A rational rescaling puts
$u$ in $(6,8)$.

Clear the coefficients of $H,G_i,W$ with a common $A$. For a large
integer $K$ put $s=32AK$, $B=As$, $c=1/B$, $t=u+c$.
The small shift preserves positivity of
$P_i(X-c)+cG_i(X-c)$. A single denominator clearing yields positive
integral tangents $V_i$ for $L_0a_i$ with common integer $L_0$.
The key to removing $L_0$ is the integral polynomial
\[
       J(X)=\frac{1-(-1)^D B^D H(X-c)}s.
\]
Indeed only the monic term contributes modulo $s$, where its
contribution before the sign is $(-1)^D$. Also $J(t)=1/s$ and
$J'(t)=0$. Thus $E=KJ$ and $\Delta=32KJ^2$ have values $1/(32A)$
and $c$, with zero derivatives. The polynomial
\[
                  E(X)\,X\,(A G_i)(X-\Delta(X))
\]
is an integral, possibly signed, tangent for $a_i$ itself. Replace $G_i$
by $W$ for the offset. Add integral multiples of shifted copies of
the cleared double-root polynomial, in descending degree, so all
coefficients above degree $D$ are nonnegative. Denote the results
by $U_i$ and $U_b$.

Finally write $n_i=q_iL_0+r_i$, $0\le r_i<L_0$. The tangent
$U_b+\sum_i(q_i V_i+r_i U_i)$ has only finitely many possible negative
contributions through degree $D$. As soon as the total count is large,
the positive part dominates all of them. Apply Proposition~\ref{prop:stat}.
The linear-order realization follows independently from
Theorem~\ref{thm:prefix}(iii) with $N=0$ and $S=\{0\}$.
\end{proof}
\trackref{\code{Patterns.exact_count}, \code{Patterns.prefactor},
\code{Quadratic.example_graph}, \code{Quadratic.order}, \code{algebraic_semigroup},
\code{algebraic_progression}, \code{algebraic_multiples}, \code{linear_affine}.}

\section{Three scales of finite-length loss}\label{sec:loss}
For fixed capacity $R$ compare $F_n=\alpha_n/R^n$ across graphs.
It is possible for $F_n$ to converge to one, stay at a fixed rational
fraction, or decay at any positive half-integer polynomial order.

\subsection{A geometric deficit and all rational denominators}
Let $U$ be the disjoint union of $KG(2q+1,q)$ and its complement,
where vertices of the Kneser graph are $q$-sets with disjointness
as adjacency. For $q\ge2$ put
\[
       A=2+1/q,\quad B=\binom{2q}{q-1},\quad
       AB=\binom{2q+1}{q}.
\]
The two complementary classes have matching upper prices $A,B$
in the appropriate order, and the star of $q$-sets through a fixed
point supplies an independent set of size $B$ on the Kneser side.
The disjointness eigenvalue bound and the matching complementary
kernel give the upper prices. These examples also follow the
complementary-graph method in \cite{ls}.

For patterns with at least as many $B$ slots as $A$ slots, pair
opposite types diagonally and use stars on the rest. The uncovered
terms have total weight at most $(2\sqrt{AB})^n$, since each such
term is at most $(AB)^{n/2}$. Thus
\[
     0<(A+B)^n-\alpha_n(U)\le (2\sqrt{AB})^n .
\]
Strictness follows by the denominator $q$. This proves
$\Theta(U)=A+B$ with every reduced denominator $q\ge2$, including
$13/2$ on 20 vertices.

\begin{theorem}[Near equality at every length]\label{thm:fast}
For every integer $R\ge13$ there is a connected graph on $R+28$
vertices of capacity $R$ with $\alpha_1=R-1$ and
$0<R^n-\alpha_n\le d^n$ for all $n>0$, for some $0\le d<R$.
Alternatively the order can be bounded by $5R-24$ with $d\le5\sqrt R$.
\end{theorem}
\begin{proof}
For $q=2$ amplify the complementary pair by a positive integer $s$,
replacing the star side by $s$ disjoint copies and the other by its
complement. The prices are $5/2$ and $4s$, with product $10s$.
Take two disjoint copies of this union, $m$ isolated points and one
universal vertex. For any graph $X$, the disjoint union of $k$ copies
and $m$ isolated points has exact counts
\[
   \sum_{j=0}^n\binom nj k^j m^{n-j}\alpha_j(X).
\]
This follows by fixing the copy label in every position. Therefore
$R=8s+5+m$, the order is $40s+m+1$, and we may use
$d=4\sqrt{10s}+m<R$. The first count is $8s+4+m$.
Take $s=1$ for the first claim and $s=\lfloor(R-5)/8\rfloor$ for the
second, so $0\le m\le7$ in that case.
\end{proof}

\subsection{Constant fractions}
Write $A\mathbin{\mathrm{OR}}B$ for the graph on pairs in which an
edge in either coordinate suffices for adjacency. A public research
note \cite[entry of 3 December 2026, Claim~2]{mergengeneral} gives
the following identity for a vertex-transitive graph $A$ of order $M$.
With $J=A\mathbin{\mathrm{OR}}\overline A$,
\begin{equation}\label{eq:flatprior}
             \alpha_n(J)=\alpha(A)\omega(A)M^{n-1}\qquad(n\ge1).
\end{equation}
The note is marked unverified. We include the argument and spell out
the consequences for the clique partition used in Section~\ref{sec:sat}.

\begin{theorem}[Rational flat profiles]\label{thm:flat}
For every $0<p\le m$ in integers, some $c>0$ gives a connected graph
of order $(cm)^2+1$ with a partition into $R=cm$ cliques and
$\alpha_n=(p/m)R^n$ for every $n\ge1$.
\end{theorem}
\begin{proof}
An independent set of $J$ projects to an independent set and a clique
of $A$, and their Cartesian product attains the bound. The diagonal
is a clique of size $M$. A uniformly random automorphic image of
it contains each vertex with probability $1/M$. In a code, restrict
the first letter to this clique and delete that position. The
remaining words form a code of the same size as the restriction.
Averaging gives $\alpha_n(J)\le M\alpha_{n-1}(J)$ for $n\ge2$.

For equality, encode a path $z_0,\ldots,z_n$ by the successive pairs
$(z_{i-1},z_i)$. Choose $z_0$ in an independent set of maximum size,
$z_n$ in a maximum clique and all interior entries freely.
If two such words clash throughout, the first unequal path entries
must be nonadjacent in $A$. This holds at index zero by construction
and at any later first difference by the preceding pair. Once a
nonadjacent difference occurs, a clash forces another nonadjacent
difference at the next index. This contradicts the terminal clique
and proves \eqref{eq:flatprior}.

On $\ZZ/M\ZZ$ join residues at circular distance at least $a$, with
$2a\le M<3a$. A clique has size at most two by the gaps between
consecutive points, and a pair at distance $a$ attains two.
An independent set has size at most $a$. To see this, translate one
point to zero. All others lie among $\pm1,\ldots,\pm(a-1)$.
For each $1\le i<a$ at most one of $i$ and $i-a$ is allowed.
Consecutive residues attain $a$. Thus the ratio in
\eqref{eq:flatprior} is $2a/M$, including $4/5$ for the pentagon
\cite{mergenflat}.

Write $p/m=(4/5)^j s$ with $4/5<s\le1$. Express $s$ as $2a/M$
by clearing denominators. Form the lexicographic product of $j$
pentagons and this circular graph. Both independence and clique
numbers multiply by projecting to the outer graph and counting
inside each fibre. Coordinatewise translations act transitively.
The resulting order $R$ is divisible by $m$ after taking a further
lexicographic product with $K_m$ if needed, without changing the
ratio. Apply \eqref{eq:flatprior} to this product. Each fixed
difference of the two group coordinates defines a clique in $J$,
so these $R$ cliques partition it. Add a universal vertex to one
clique. It preserves all code sizes and gives connectedness.
\end{proof}

\subsection{Polynomial decay at a common integer capacity}
\begin{theorem}[Hierarchy and coexistence]\label{thm:hier}
For every $D\ge1$ and every sufficiently large integer $R$, there are
connected graphs $G_1,\ldots,G_D$ of that same capacity such that
for $1\le d\le D$
\[
        \att(G_d)=\{0\},\qquad
        \alpha_n(G_d)\asymp_{G_d} R^n(n+1)^{-d/2}.
\]
At the same $R$ one may also realize the geometric deficit of
Theorem~\ref{thm:fast}.
\end{theorem}
\begin{proof}[Counting outline]
Use $d$ complementary pairs with distinguished fields chosen separately.
A convenient family uses $q=p^2$ for primes $p\equiv1\bmod4$,
the $2^{4q-2}$ even words of length $4q-1$, and distance $2q$.
Over the distinguished field the coefficient
$[X^{q-1}](1+X)^{q-1+D'}$ detects the requisite distances $D'$.
Expanding by coordinate subsets bounds the rank by
$A=\sum_{j<q}\binom{4q-1}{j}$. In the other fields the companion
price is $B=4q$ using the Hadamard construction and translated
orthogonal sets. The proof checks these matrix identities separately
from the large-$q$ estimate $4^d AB\le 2^{4q-2}$.

Write $N_i$ for the alphabet sizes. The two role multiplicities
$(2B_i)^2$ and $N_i$ give equal central weights $M_i=2B_i N_i$.
A role pattern has imbalances $s_i$ given by the differences in the
two counts. Using the common field or the field of a largest positive
imbalance bounds its contribution by
$\prod_i M_i^n 2^{-|s_i|}$. For $|s_i|\le1$ diagonal matching gives at
least $\prod_i M_i^{n-1}$. Both the exponentially weighted sum and
the central window count for a single binary pattern are of order
$2^n/\sqrt{n+1}$ by central binomial estimates. The sums factor across
the $d$ roles. This gives $R_0=\prod_i 2M_i$ and the stated exponent.
Strictness follows from the strict penalty on a noncentral pattern.

To raise the capacity by one, add an isolated point and take a cone.
The binomial transform above preserves the order of the fraction,
since a binomial variable of parameters $n,R_0/(R_0+1)$ lies above
$n/2$ except with exponentially small probability. Strict deficit
persists at every length. Iterate for the finite list and take the
maximum starting threshold.
\end{proof}
\trackref{\code{Odd.every_denominator}, \code{Odd.thirteen_halves},
\code{Copies.exact_count}, \code{fast_nonattainment}, \code{small_nonattainment},
\code{flat_connected}, \code{polynomial_hierarchy}, \code{coexistence},
\code{OrderLoss.unique}.}

\section{One prefix and many orders of loss}\label{sec:hierarchy}
The preceding examples use different arithmetic inputs for different
rates of convergence. We now keep the scale, the entire set of
attaining lengths and the initial counts fixed simultaneously. Call a
table \emph{strictly feasible} if it satisfies Definition~\ref{def:data}
with $S=\{0\}$. Thus for $1\le n\le N$ one requires $F_n<1$.

\begin{theorem}[Joint realization]\label{thm:jointloss}
Fix $D,N\in\NN$ and $\eps>0$. Choose either of the following families,
with the indicated fixed parameters.
\begin{enumerate}[label=(\roman*)]
\item $T=b_0+\sum_{i=1}^r m_i a_i$ for nonnegative integers $m_i$,
positive real algebraic $a_i$ and real algebraic $b_0$. Allow $1\le d\le D$.
\item $T=(m/b)^{1/k}$ for $m\in\NN$ and fixed integers $k,b\ge1$.
Allow $0\le d\le D$.
\end{enumerate}
There is a constant $B\ge1$ such that for every $T\ge B$ in the chosen
family, every table with $F_n\ge\eps$ for $0\le n\le N$, and every
allowed $d$, strict feasibility is equivalent to the existence of a
finite connected graph $G$ with
\begin{align}
 |V(G)|&\le BT,\quad \Theta(G)=T,\quad \Len(G)=\{0\},\label{eq:strictone}\\
 \alpha_n(G)&=T^n F_n\qquad (0\le n\le N),\label{eq:stricttwo}\\
 \alpha_n(G)&\asymp_G T^n(n+1)^{-d/2}\qquad(n\ge0).\label{eq:strictthree}
\end{align}
\end{theorem}

For instance take $T$ an even integer and $F_n=1/2$ throughout the
positive observed lengths. This table passes every test. For all
sufficiently large such $T$, one graph keeps a positive fraction of
$T^n$ forever, another loses a factor of order $\sqrt n$, and a third
loses a factor of order $n$. All three give the very same integer
answers up to $N$. The first graph need not have a constant fraction.
The theorem does not assert uniformity as $N$ tends to infinity.

\begin{figure}[htbp]
\centering\includegraphics[width=.94\linewidth]{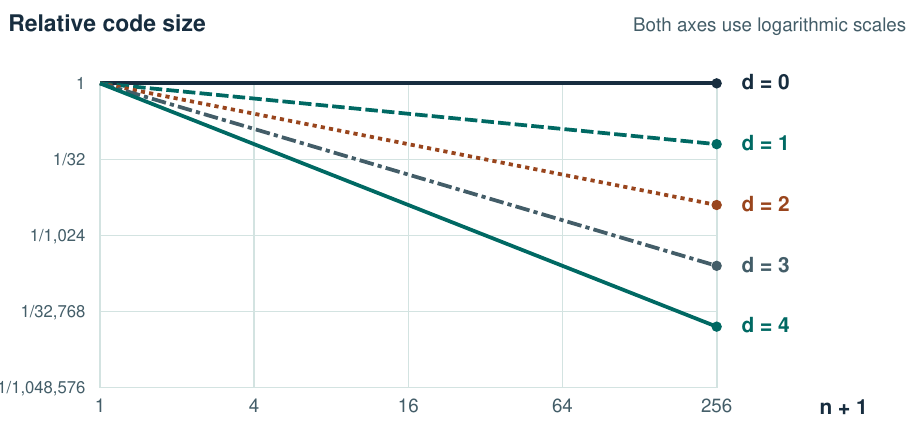}
\caption{Reference functions $(n+1)^{-d/2}$ for five choices of $d$.
They specify orders up to graph-dependent factors. The plotted values
are not measured code sizes. In particular, the horizontal reference
at one does not indicate an attaining graph.}
\end{figure}

We prove the theorem in stages. The arithmetic construction in the
second family has an additional requirement. For $d=0$ the growth
estimate alone leaves open the possibility of equality. We exclude
it by forcing the size of a subcode to be a noninteger if equality
were to hold.

\subsection{Combining the finite and asymptotic constraints}
Use the short alphabet of Section~\ref{sec:construction} with positive
assigned lengths at most $N$ and with the prescribed fractions. We
call it $X$. A second alphabet consists of a timing component with
scale $Y$ and $d$ independent stationary components, of scales $P_j$.
Use the strong product within this second alphabet and join it
completely to $X$. Set $T=Y\prod_jP_j$. The timing component is
balanced only at lengths divisible by a fixed $K>N$. It admits
codes of size at least $cY^n$ at every length. A single exact
$K$-block suffices for this bound by concatenation and truncating
to complete blocks. In case (ii) we use a separate construction
below which gives the bound directly.

Here are the estimates behind the combination. We spell them out
because a naive count of all choices of short positions would
introduce an exponential error. A stationary component has roles
$i$ with probabilities $p_i$ proportional to their prices. Its
integer step is the number of positive slots minus one. The mean
is zero by tangency, with nonzero variance. Distinct components
use distinct exceptional characteristics. For an assignment $u$ of
all roles in all $n$ positions let $\pi(u)$ be its product probability,
and let $S_j(u)$ be the sum of its steps in component $j$.
For a word $w$, define $K_u(w)$ by multiplying the following factors.
At a long letter require agreement with its role, using the indicator
as factor. At a short letter use the probability of the assigned
roles. In particular $\sum_u K_u(w)=1$.

Write $s(w)$ for the total vector of deviations in the fitting
bounds, including the timing and short coordinates. Let $P(w)$ be
the sum of $-\log F_l$ over positive lengths $l$ assigned to short
letters, counting multiplicity. With $q$ field tests, write $\ell_f$
for their linear scores. The conditional word bound is
\begin{equation}\label{eq:conditional}
 \sum_{w\in C}K_u(w)\exp\{P(w)+\ell_f(s(w))\}
 \le T^n\pi(u)
\end{equation}
for every independent code $C$. Indeed, at a long letter restrict
the fitting representation to the assigned cell, giving all other
cells zero weight. Divide by its role probability. At a short
letter use the original representation, which is independent of the
assignment. The join permits these two bounds at the same ambient
dimension. Tensor in the order of the positions and multiply back
by $\pi(u)$. This is the conditional form of the rank argument of
Section~\ref{sec:rank}.

The separation of the price intervals in Lemma~\ref{lem:detect}
can be increased with $d$ fixed. The resulting scores satisfy
$\max_f\ell_f(s)\ge c_0\|s\|_1$ with $q e^{-c_0}\le\eps$.
Summing \eqref{eq:conditional} over $u$ gives the ordinary word
bounds. Choose $e^{c_0}>q$. The uniform average of the weights is
at least one on every word, giving $\alpha_n\le T^n$. At lengths through $N$, a balanced word
contains no long letter by the timing condition. Its assigned lengths
sum to $n$, hence its penalty is at least $-\log F_n$ by
supermultiplicativity. For an unbalanced word the uniform average
over fields is at least $e^{c_0}/q\ge1/F_n$. Averaging the inequalities
uniformly therefore proves the upper bound in \eqref{eq:stricttwo}.
The short alphabet supplies the matching code. Strict feasibility
is necessary by concatenation, integrality and \eqref{eq:strictone}.

\subsection{The loss from completing the missing positions}
For $K_u(w)>0$, the difference between $S_j(u)$ and the actual
stationary displacement of $w$ comes entirely from short positions.
Let $L$ count these positions. The short length identity bounds $L$
by the sum of assigned short lengths plus $\|s(w)\|_1$. Since the
positive short fractions are strictly below one and the list is
finite, that sum is at most $C_1P(w)$. If the list is empty the
sum vanishes. Bounded steps now give
\[
 \sum_j |S_j(u)|\le \|s(w)\|_1+C_2 L
 \le C_3\big(P(w)+\max_f\ell_f(s(w))\big).
\]
Constants here may depend on the table. For each word choose a
maximizing field and majorize its contribution by the sum over all
fields. Equation~\eqref{eq:conditional} gives, with $\delta=1/C_3$,
\[
 \frac{|C|}{T^n}\le q\sum_u\pi(u)
      \exp\left(-\delta\sum_j |S_j(u)|\right)
   =q\prod_j\EE\exp(-\delta |S_j|).
\]
Each factor is $O((n+1)^{-1/2})$ by the point-mass estimate of
Section~\ref{sec:stat} and summation of a geometric series.
Conversely take product codes entirely on the long alphabet. Each
stationary component gives the corresponding lower bound by the
central-window estimate, and the timing component costs a constant
factor. This proves \eqref{eq:strictthree} and the capacity assertion.
For $d>0$, equality at any positive length would repeat at all its
multiples, contradicting the upper bound.

For family (i) choose a fixed timing pair with front length $N+1$
and a matching diagonal code. Fix $d-1$ stationary components and
divide the target by the product of their prices and the timing
price. The remaining target still belongs to a fixed affine algebraic
family. The integral interpolation of Section~\ref{sec:never}, with
the price interval chosen for the remaining characteristic, supplies
the last component. Its degree is bounded and the coefficient sum is
$O(T)$, hence its order is $O(T)$. The other factors have fixed
orders and $X$ has order $O(T)$. The join is connected.
\trackref{\code{PanelFamily}, \code{DeviceFit}, \code{DeviceLower},
\code{Missing}, \code{DeviceLoss}, \code{ExactLoss}, \code{UniformLoss}.}

\subsection{Rational prices over every field}
A graph is used here at price $z$ if it admits a fractional fitting
bound $z$ over every field and $\alpha_l\ge c z^l$ at every length
for some $c>0$. Both conditions are needed after taking products.
\begin{lemma}[Supply at a fixed denominator]\label{lem:supply}
For each $b\ge1$ there is $D_b$ such that every $m\ge D_b$ has a
graph at price $m/b$ on at most $m+D_b$ vertices.
\end{lemma}
\begin{proof}
For $b=1$ use $m$ isolated vertices. We first construct graphs for
$b\ge3$, then use a fixed half-integer price for $b=2$.

\runin{Denominators at least three}
Set $r=b\ge3$.
A row over a commutative ring $R$ is a biorthogonal basis
$(u_i,f_i)_{i=1}^r$, so $f_i(u_j)=\ind_{i=j}$. Suppose $r=0$ or
$r$ is a unit in $R$. We first construct a finite list of rows in
which every label occurs $r^2$ times and the number of labels is
$1\bmod r$. Different labels may carry the same vector and covector.

Work modulo $r^2$ with one coordinate for each point $(u,f)$ and
one further coordinate $*$. Quotient by the subgroup generated by
the incidence vectors of rows, each augmented by a one at $*$.
Write $\phi(u,f)$ for the image of a point and $W$ for the negative
of the image of $*$. Each row has sum $W$. A shear on two entries gives
\[
 \phi(u,f+tg)-\phi(u,f)=\phi(v,g)-\phi(v-tu,g).
\]
The left increment is unchanged if $f$ is replaced by $f+xg$.
Indeed use a third entry $(w,h)$. Starting after the shear of size
$x$, shear the third covector to $h+g$ and take the first increment
in direction $h+g$ with parameter $t$. Alternatively start at $x+t$
and take it in direction $h$ with parameter $t$. The final first
covectors coincide. The two right sides involve only $w,u,t$ and
$h+g$ or $h$, independently of $x$. Subtraction proves the assertion.
Thus the increment is additive in $t$. If $r=0$ in $R$, multiplying
the increment by $r$ kills it. If $r$ is invertible, write $t=r(t/r)$
and use that the quotient is killed by $r^2$.

Consequently $r\phi$ is invariant on each entry under shears. It is
also equal on the two entries. Shear the first by $-1$ and the second
by $1$ to obtain $(v+u,f)$ in the second position. Shearing the
second by $-1$ in the original row gives that point in the first
position. Thus $rW=r^2\phi(u,f)=0$. Lifting this relation gives a
list of rows with count $r\bmod r^2$ and point multiplicities divisible
by $r^2$. Negative coefficients can be replaced by nonnegative
residues. Split each point into labels of multiplicity $r^2$. Counting
entries proves the required label congruence.

Use two such tables over $\ZZ/r\ZZ$ and $\ZZ[1/r]$. At least one ring
maps to each field. On the product of their label sets, of size
$L\equiv1\bmod r$, define separation in the second alphabet by mutual
orthogonality in both tables. The first alphabet has the complementary
separation on distinct pairs. The second has fitting price $r$ by
projection to the available table. For the first, a pair of occurrences
is indexed by its two row numbers and its column difference modulo $r$.
A collision either identifies the same pair of occurrences or forces
orthogonality in both tables. Coordinate vectors at these indices thus
fit the first alphabet. There are $Lr^3$ indices and $r^4$ occurrences
per product label, giving price $L/r$.

Take the disjoint union of the first alphabet and $L$ copies of the
second. Pair opposite slots diagonally. In any pattern with at least
as many second slots as first, the remaining second slots have an
independent set of size $Lr$ from matching columns of two fixed rows.
These patterns account for at least half the binomial weight since
$Lr\ge L/r$. This gives a graph at price $(L+Lr^2)/r$ whose numerator
is coprime to $r$. Choose fewer than $r$ copies to match any numerator
modulo $r$, then add isolated letters to make up the difference.
The number of copies is bounded, so grouping all their positions
before using the lower bound costs a constant factor. Enlarging the
threshold gives the stated size estimate. More explicitly, if the
fixed graph has $v$ vertices and price $a/r$, choose $0\le j<r$
with $ja\equiv m\pmod r$. For $m\ge(r-1)a$, the number of isolated
letters is $(m-ja)/r$, so the order is at most $(r-1)v+m/r$.

\runin{Denominator two}
Let $F$ be the fixed graph of Example~\ref{ex:halfstock} below.
Its construction uses only the two-table argument just given.
It has $81\,648$ vertices, a fractional fitting bound $1135/2$ over
every field, and $\alpha_j(F)\ge (1135/2)^j/2$ for every $j\ge0$.
Take $D_2=81\,648$ and $m\ge D_2$. For even $m$, use $m/2$ isolated
vertices. For odd $m$, set $s=(m-1135)/2\in\NN$ and form
$X=F\union E_s$, where $E_s$ consists of $s$ isolated vertices.
The direct sum of fitting representations gives the bound
$1135/2+s=m/2$ over every field. At length $n$, first fix the $j$
positions occupied by letters of $F$. Different choices of positions
are separated, as are distinct assignments of isolated letters in
the remaining positions. Consequently
\[
 \alpha_n(X)\ge\sum_{j=0}^n\binom nj s^{n-j}\alpha_j(F)
 \ge \tfrac12(s+1135/2)^n=\tfrac12(m/2)^n .
\]
Thus $X$ has the required price, and its order satisfies
\[
 |V(X)|=81\,648+\frac{m-1135}{2}\le m+D_2 .
\]
The same $D_2$ works for both parities.
\end{proof}
\trackref{\code{ShearLine}, \code{Torsion}, \code{ModularRows},
\code{RegularTable}, \code{TablePair}, \code{UniversalPrices}.}

\begin{example}[An explicit half-integer price]\label{ex:halfstock}
Take two regular lists of bases
of dimension four with 63 and 18 labels, respectively. The first
works in characteristic two and the signed list in every other
characteristic. The arrays and row checks are in \code{checks/frames.py}.
The index construction above uses only uniform multiplicity within
each table. With $L=63\cdot18$ the two prices are $L/4$ and $4$.
Taking 71 copies of the second makes its total price $284\ge L/4$.
The fitting prices add to $L/4+284=1135/2$. The same matching
argument as above covers at least half the binomial weight at every
length. This proves the three properties of $F$ used in the proof,
including the order $72L=81\,648$. See \code{Frames.lower} in
\code{FrameGraph.lean} and \code{Frames.sharp} and \code{Frames.half}
in \code{Dyadic.lean}. The formal proof of the existence of $D_2$
uses the general residue argument \code{Stock.integral_grid}.
\end{example}

\subsection{The timing component and the obstruction to equality}
We finish case (ii) of Theorem~\ref{thm:jointloss}. The $d$ fixed
stationary components can have joint scale $2^e$ by the binary
construction in \code{BinaryPanel}. For an empty product take $e=0$.
Set
\[
 K=k(N+2),\qquad l=K-1,\qquad Y=T/2^e,\qquad Q=b^{N+2}2^{eK}.
\]
Then $K>N$, $l\ge1$ and $QY^K$ is integral. A timing block uses one
initial letter of type $i$ and $i$ and $l-i$ subsequent letters of two
respective kinds. The initial letter contains $i$ and $l-i$ forward
factors of two complementary pairs and an additional graph at price
$q_i$. The two subsequent alphabets supply the opposite factors.
The initial types form a disjoint union. The resulting three alphabets
are combined by complete join. Balancing the two coordinates forces
each balanced word to have exactly $n/K$ initial letters.

Here are details of the arithmetic choices in this step. Write
$Y=2^a U$, where the fixed $2^a$ absorbs both underlying alphabet
sizes. Use coprime integers $r,2s$ with $s$ odd and with $r/U,s/U$
in the two fixed admissible price intervals. One can take $r$ from
a geometric progression of ratio three with prime factors among
$3,5$, and $s\equiv1\bmod30$, using the wide intervals in the
complementary-pair construction. Put $W=Q2^w$, with $w>al$ fixed
sufficiently large. Expand
\[
 WYU^l-s^l=\sum_{i=0}^l a_i r^i(2s)^{l-i},\qquad
 c_i=2^{l-i}a_i+\ind_{i=0},\qquad q_i=c_i/W .
\]
The left side is integral. To see the size requirement, first subtract
a fixed minimum from all coefficients by subtracting the corresponding
multiple of the sum of the monomials. Successively choose the least
nonnegative residue of the next coefficient modulo $r$, subtract its
term and divide by $r$. Invertibility of $2s$ modulo $r$ permits every
step. The cost before the final coefficient is $O(U^{l+1})$ with
constant independent of $w$. Choose $w$ first to dominate this cost,
then $Y$ large to absorb the fixed minima from Lemma~\ref{lem:supply}
at denominator $W$. All coefficients are $O(Y)$.

The subsequent letters have total prices $2^a r$ and $2^a s$,
respectively. By the expansion,
\[
 \sum_i q_i(2^a r)^i(2^a s)^{l-i}=Y^K,\qquad
 q_0(2^a s)^l=\frac{c_0s^l}{Q2^{w-al}}.
\]
For the lower bound concatenate packets, grouping all occurrences of
a given initial type before choosing its inner code. A different
type pattern is already separated by the initial letters. For a fixed
pattern the diagonal codes and the copy labels supply all subsequent
factors, while each inner graph incurs its constant loss only once.
Summation over patterns gives at least a constant times $Y^{Kj}$
for $j$ packets. Filling the fewer than $K$ leftover positions
arbitrarily extends the estimate to all lengths. The price identity
normalizes the mixture of initial types in the conditional fitting
bound. Since $l$ is fixed, the order is $O(Y)$.

It remains to rule out equality for $d=0$. In a saturating code every
word must have zero deviation and zero penalty, since every other
word makes the average fitting bound strict. The bound on $L$ then
eliminates all short letters. Expand the initial-type mixture in each
position independently. Every resulting mass bound is at most one
and all mixture coefficients are positive. Equality in their average
forces equality even if type zero is selected everywhere. Only words
with all initial letters of type zero contribute to this last equality.
By balance, each contributes $[q_0(2^a s)^l]^{-n/K}$. Hence their
number must be $[q_0(2^a s)^l]^{n/K}$. At positive length this cannot
be integral, since both $c_0$ and $s$ are odd and $w>al$.

This proves strictness. For either family, taking the maximum of the
finitely many thresholds and order constants over the allowed $d$
gives a single $B$, completing the proof.
\trackref{\code{GridSupply}, \code{OddData}, \code{InterleaveSum},
\code{Saturation}, \code{GridPin}, \code{GridObstruction},
\code{StrictLoss}, \code{AllLoss}, \code{GridRadicals}, \code{Attainment.radical_hierarchy}.}

\section{Satisfiability encoded by equality lengths}\label{sec:sat}
Sections~\ref{sec:statement} and \ref{sec:theorems} leave two different
ways to hide information. The former hides the capacity behind an
identical prefix. The following construction keeps the capacity
\emph{and} that prefix fixed. A literal is a variable with a specified
truth value. A clause has three literal positions, and repetitions
are allowed.

\begin{theorem}[Two exact profiles from one formula]\label{thm:sat}
Given a three-literal CNF formula with odd $m\ge5$ clauses, there is
a connected graph on $m^2+3m+1$ vertices partitionable into $m$ cliques.
Its capacity is $m$. For every $n>0$,
\[
 \alpha_n=
 \begin{cases}
      m^n &\text{if the formula is satisfiable},\\
      (m-1)m^{n-1}&\text{otherwise}.
 \end{cases}
\]
\end{theorem}
\begin{proof}
Make a graph of literal occurrences, joining positions in one clause
and contradictory literals across clauses. Its independence number
is the maximum number of simultaneously satisfiable clauses. Take the
complete join with the ordered-pair construction of
Theorem~\ref{thm:flat} at $M=m$, $a=(m-1)/2$, then add a universal
vertex. The two clique partitions can share their $m$ labels in the
join. The one-letter maximum is $m$ or $m-1$. Fixing clique labels on
all but one position gives the corresponding upper bound. In the
first case use independent letters in every position. In the second
use the circle component. Both lower bounds reach the claimed counts.
\end{proof}

For $m=5$ the two possible triples of counts are $(5,25,125)$ and
$(4,20,100)$ on 41 vertices. At $m=7$ they become $(7,49,343)$ and
$(6,42,294)$ on 71 vertices. Both triples follow from the all-length identities.

\begin{corollary}[Gap version]
Fix integers $0<p<b$. A constant $c>0$ suffices for the following
construction. For $m>0$ clauses and repetition count $t$, put
$R=cbm^t$. The resulting connected graph has capacity $R$.
If all clauses can hold, $F_n=1$ at every positive length.
If no assignment satisfies more than $u$ clauses and $bu^t\le pm^t$,
then $F_n=p/b$ at every positive length.
\end{corollary}
\begin{proof}
Use ordered $t$-tuples of clauses with one choice of literal per
coordinate, retaining only internally consistent tuples. Join two distinct
choices if their clause lists agree or their literals conflict. For an independent family the chosen literals are
consistent, and under an assignment satisfying at most $u$ clauses
there are at most $u^t$ winning index tuples. A satisfiable formula
supplies all $m^t$ tuples. Amplify by $cb$ disjoint copies and take the
complete join with a flat graph of the claimed fraction at scale $cb$,
replacing each vertex of the latter by $m^t$ independent twins
(the lexicographic product with $E_{m^t}$). The same clique-label bound
applies. Add a universal vertex for connectivity.
\end{proof}

The two instances to distinguish below have the same supplied data
for a fixed clause count. The decision is whether some positive
length attains the given capacity. This reduction gives no hardness
claim for computing the capacity value itself.

\begin{theorem}[An arbitrary fixed delay]\label{thm:delay}
For each fixed $K\ge2$ there are positive integers $L<T$ and $C$ such
that a formula with $m>0$ clauses yields a connected graph on $Cm$
vertices satisfying
\begin{align*}
  \Theta(G)&=Tm, &\alpha_i(G)&=(Lm)^i\qquad(0\le i<K),\\
  \att(G)&=K\NN\quad\text{if satisfiable},&
  \att(G)&=\{0\}\quad\text{otherwise}.
\end{align*}
In particular, deciding finite attainment with the correct integer
capacity and all the first $K-1$ counts supplied admits a reduction from
3-SAT.
\end{theorem}
\begin{proof}[Construction outline]
Write $U=(K-1)R$, $Tm=KR$, $Lm=U+R/2$, with $R$ a sufficiently
divisible fixed even multiple of $m$. Join the edgeless alphabet of
size $Lm$ to the disjoint union of branches $X,Y$ of central prices
$U,R$. In $X$ take a complete join of an amplified occurrence graph
of price $U$ and a negative role of the same price. In $Y$ join a
positive role to another negative role of price $R$. The negative
roles use $H$ slots of a complementary pair and the positive role
uses $K$ paired-side slots together with one $H$ slot. Here the pair
comes from a sufficiently amplified finite-field construction.

Assign the occurrence and edgeless letters imbalance zero, the negative
letters $-1$, and the positive letters $K-1$. Two field tests penalize
nonzero total imbalance by more than $2^{K+1}$. At the full target
use branch probabilities $U/(Tm)$ and $R/(Tm)$. Every word reaching
equality must be balanced and avoid the edgeless alphabet. The all-$Y$
conditional test therefore forces $K\mid n$. The all-$X$ test leaves
only occurrences and forces a full occurrence code, hence a satisfying
assignment by the clique-label bound.

For $n<K$ use probabilities $U/(Lm)$ and $1-U/(Lm)$ instead. No
balanced word of this length can use a positive or negative role.
The penalty absorbs the factor $2^n$ from the changed price of $Y$.
This proves the early upper bound, which the edgeless alphabet meets.
At length $K$ a satisfying assignment supplies the all-$X$ pattern.
In every other pattern mark a single $Y$ as positive and fill the
rest with negative roles. Pairing the $K$ slots diagonally supplies
the product of the central prices, and summing over patterns gives
$(Tm)^K$. Independently of the formula the negative $X$ and positive
$Y$ components form a centered disjoint mixture of capacity $Tm$.
Thus the limiting value is the same on both inputs.
\end{proof}

For fixed $K$ all the slot tables are constants. The formula-dependent
tests are literal comparisons and clause indexing, so an explicit
adjacency matrix can be written in polynomial time. This last
complexity statement uses the usual finite-string encoding of 3-SAT.
The formal theorem concerns the map, vertex count and mathematical
equivalences, without a machine cost model.
\trackref{\code{sat_attainment}, \code{gap_family}, \code{sat_delay},
\code{Delay.Model.formula}, \code{Delay.Model.necessary},
\code{Delay.Model.sufficient}.}

\section{Using an auxiliary channel}\label{sec:aux}
The same graph can be used either many times on its own or in
parallel with a second channel. Define
\[
  \gain(G)=\sup_{H\ne\varnothing}
           \frac{\Theta(G\str H)}{\Theta(H)},\qquad
  \af(G)=\max\biggl\{\sum_x p_x:p_x\ge0,\
                   \sum_{x\in C}p_x\le1\ \text{for each clique }C\biggr\}.
\]
Call $G$ universal if $\Theta(G\str H)=\Theta(G)\Theta(H)$ for every
finite nonempty $H$. Since independent codes can be paired,
universality is equivalent to $\gain(G)=\Theta(G)$. Always
\begin{equation}\label{eq:auxbounds}
                  \Theta(G)\le\gain(G)\le\af(G).
\end{equation}
For the upper bound, project an independent set of $G\str H$ onto
$G$. Divide its fibre sizes by $\alpha(H)$. The resulting vector
is feasible because the fibres over a clique project to a single
independent set of $H$ without collisions. Apply this successively
to $n$ factors of $G$ with $H^{\str n}$ left over and take roots.
This is the bound in \cite[Section 8, (8.1)]{ls}.

Ac\'in, Duan, Roberson, Sainz and Winter \cite[conclusion]{acin}
considered this supremum and asked whether the upper bound
can be strict. Alipour, Gohari and Taziki \cite[Corollary~2]{agt}
study a more general ratio with denominator $\Theta(F\str H)$
for another fixed graph $F$. Taking $F=K_1$ gives $\gain(G)$.
Both terms in the ratio involve asymptotic capacity. Computing the
supremum alone does not establish that a finite auxiliary graph attains it.

\begin{theorem}[List test]\label{thm:dual}
For a nonempty finite list $x=(x_i)_{i\in I}$ of words of length $n$
over $G$, form the graph $D_x$ on $I$ joining $i,j$ exactly when
$x_i,x_j$ are separated in at least one position. Repetitions are
allowed. For $b\ge0$,
\[
 \gain(G)\le b\quad\Longleftrightarrow\quad
       |I|\le b^n\Theta(D_x)\quad\text{for all }n,I,x.
\]
\end{theorem}
\begin{proof}
The diagonal pairs $(x_i,i)$ form an independent set of
$G^{\str n}\str D_x$. Iterating the factor bound proves necessity.
Conversely, start with an optimal length-$n$ code over $G\str H$.
Project to its list of $G$ words and retain the corresponding $H$ words.
Every two distinct nonadjacent indices of $D_x$ must be separated by
the $H$ words. Substitution in any power gives $\Theta(D_x)\le\Theta(H)^n$.
The list test bounds the original size by $(b\Theta(H))^n$.
\end{proof}

\subsection{What a complete join does to a code}
Write $M_{a,b}=\mx ab$ and use the trivial one-point graph for a
zeroth power. The join $G\join H$ has every edge between the parts.
A pair of words can therefore be separated by a position in these
parts only if the part labels at that position agree.

The identity below also follows from spectral interpolation.
We first prove it directly by retaining polynomially many records
for a repeated code.

\begin{theorem}[Mixed product test and join factor]\label{thm:join}
For every graph $K$,
\begin{align}
 \Theta((G\join H)\str K)
   &=\sup_{a+b>0}\alpha(M_{a,b}\str K^{\str(a+b)})^{1/(a+b)},\label{eq:mix}\\
 \gain(G\join H)&=\max\{\gain(G),\gain(H)\}.\label{eq:maxfactor}
\end{align}
\end{theorem}
\begin{proof}
Prescribing one fixed sequence of part labels gives the lower bound
in \eqref{eq:mix}. For the converse let $R$ denote the supremum on
the right. Take $\ell$ successive rows from a length-$n$ code of size
$A$. Each of the $A^\ell$ arrays has a mask of $G$ and $H$ letters.
Sort the two types onto separate lists, scanning columns from left to
right and, within each column, rows in increasing order. Record the
cumulative numbers of each type before every column and at the end.
There are at most $(n\ell+1)^{2(n+1)}$ records. The $K$ array stays in
its original order.

Fix a record. For two distinct message arrays, consider the first row
on which their messages differ. If it is separated by the $K$ words,
there is nothing to prove. Otherwise there is a separating column with
the same part label. The two positions have the same index on their
sorted list because the cumulative counts agree before this column
and all earlier rows agree within it. Separation survives the sorting.
Thus each record class is a code in a single mixed product, so
\[
              A^\ell\le(n\ell+1)^{2(n+1)} R^{n\ell}.
\]
Taking $\ell$th roots and passing to the limit at fixed $n$ proves the
upper bound. To obtain \eqref{eq:maxfactor}, use the larger of the
two factors successively for the $a+b$ letters, leaving
$\Theta(K)^{a+b}$. Each part embeds in the join, giving equality.
\end{proof}

\runin{Derivation from the asymptotic spectrum}
Let $f$ range over spectral points for disjoint union and strong
product with the cohomomorphism preorder. These normalized monotone
semiring homomorphisms satisfy $\Theta(X)=\min_f f(X)$ by Zuiddam's
duality theorem \cite[Theorem~1.1]{zuiddam}. They also satisfy
$f(G\join H)=\max\{f(G),f(H)\}$. For two points $f,g$ and $p\in[0,1]$
there is a single point bounded above on all graphs by $f^p g^{1-p}$.
These facts follow from Vrana's probabilistic refinement \cite{vrana}
and the interpolation lemma of Zeiss \cite[Lemma~2.1]{zeiss}, translated
from OR products by complementation.

Put $A=G\str K$, $B=H\str K$. Form $C$ by adding the nonnegative
quadrant to the set of pairs $(\log f(A),\log f(B))$ and taking its
closure. Interpolation makes $C$ convex. The join and product rules give
\[
 \log\Theta((G\join H)\str K)
 =\inf_{(u,v)\in C}\max\{u,v\}
 =\sup_{0\le p\le1}\inf_f\{p\log f(A)+(1-p)\log f(B)\}.
\]
Indeed, if the first infimum is $t$, separate $C$ from the open
quadrant $(-\infty,t)^2$. The separating normal has nonnegative
coordinates and can be normalized to $(p,1-p)$. The reverse
inequality holds for every $p$. The inner infimum is continuous
in $p$ since the slopes are uniformly bounded. For rational
$p=a/(a+b)$ it equals
$\log\Theta(\pow Aa\str\pow Bb)/(a+b)$. Taking all multiples
of $(a,b)$ replaces the capacity by the supremum of the corresponding
roots of independence numbers, giving \eqref{eq:mix}. Applying the
auxiliary bound successively again gives \eqref{eq:maxfactor}.

\begin{corollary}
For an edgeless graph $E_L$, $\Theta(G\join E_L)=\max(\Theta(G),L)$.
\end{corollary}
\begin{proof}
In \eqref{eq:mix} take $K$ trivial and use
$\alpha(G^{\str a}\str E_L^{\str b})=\alpha_a(G)L^b$.
\end{proof}
\trackref{\code{Activation.controls_iff}, \code{Tape.join_iff},
\code{Tape.controls_join}, \code{Activation.join_factor}, \code{Activation.bounds}.}

\section{Exact factors on a circle}\label{sec:circle}
On $\ZZ/M\ZZ$, $2a\le M$, $a\ge1$, join distinct residues with
circular distance less than $a$ to form $G_{\rm near}$. Its complement
$G_{\rm far}$ is the circular complete graph of parameter $M/a$.
Set $k=\lfloor M/a\rfloor$.
Buys, Polak and Zuiddam \cite{bpz} study Shannon capacities of
fraction graphs through lattice packings. Here we optimize over an
auxiliary graph. In particular $\gain(C_7)=7/2$ below gives the
auxiliary factor and leaves the value of $\Theta(C_7)$ undetermined.

\begin{theorem}[Circular factors and strict improvement]\label{thm:circle}
For these two graphs
\[
\begin{array}{c|cc}
 &G_{\rm near}&G_{\rm far}\\ \hline
 \gain=\af & M/a & M/k\\
 \text{universal precisely when}& a\mid M & a\mid M
\end{array}
\]
When $a\nmid M$, both graphs satisfy
\[
       \Theta(G)\le \gain(G)-\frac{M}{2k^2a^2}.
\]
In particular for $k\ge2$ the respective factors of $C_{2k+1}$ and
its complement are $(2k+1)/2$ and $(2k+1)/k$. Each admits a strict
improvement over multiplying the two individual capacities.
\end{theorem}
\begin{figure}[htbp]
\centering\includegraphics[width=.89\linewidth]{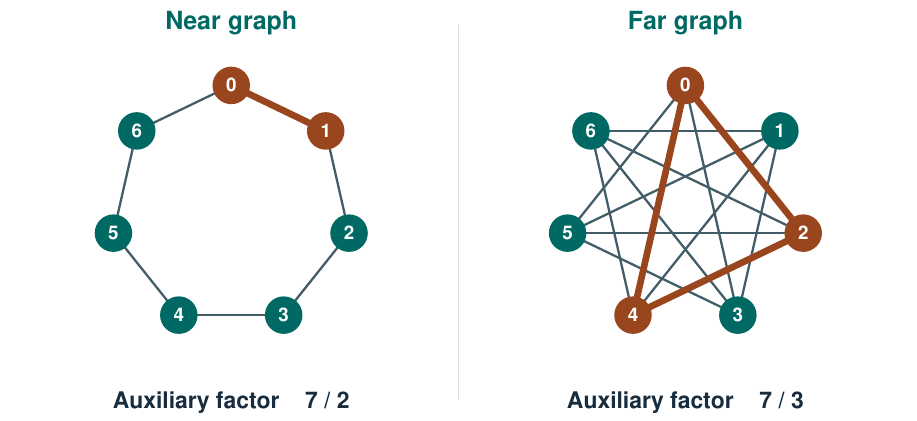}
\caption{Complementary graphs for $M=7$ and $a=2$. Thick edges mark a maximum clique. The values are auxiliary factors $\Lambda$, not claims about the individual capacities of the graphs.}\label{fig:circle}
\end{figure}

Here the optimal factor is a supremum. For example the pentagon has
capacity $\sqrt5$ \cite{lovasz} and optimal factor $5/2$. A factor
strictly above $\sqrt5$ therefore occurs with a finite auxiliary graph.

\begin{lemma}[Ordered fitting certificate]\label{lem:ordered}
Suppose a matrix over a field has rank at most $r$, diagonal one, and
an integer score $s:V(G)\to[0,B]$ such that a nonzero entry on an
edge $xy$ implies $s(x)<s(y)$. Then $\gain(G)\ge |V(G)|/r$.
\end{lemma}
\begin{proof}
In the $n$-fold tensor retain only entries with equal total scores.
This costs a factor at most $nB+1$ in rank by separating the diagonal
blocks. A nonzero off-diagonal entry cannot be a clashing pair in the
strong power, as a strict increase would occur in at least one slot.
The matrix therefore fits $D_n=\overline{G^{\str n}}$. By the rank
bound \cite{haemers}, $\Theta(D_n)\le(nB+1)r^n$. Apply
Theorem~\ref{thm:dual} to the list of all words and take roots.
\end{proof}

\begin{proof}[Proof of Theorem~\ref{thm:circle}]
Translating a clique of size $r$ bounds $\af$ by $M/r$. For the near
graph take $a$ consecutive points. For the far graph take
$0,a,\ldots,(k-1)a$. We construct ordered certificates of these ranks.

\runin{Near graph}
Put $u=M-a$ and work over a prime field of size at least $u$.
The column label of $y$ is $y\bmod u$. The row for $x$ evaluates
\[
         \prod_{j=1}^{a-1}(X-((x+j)\bmod u))
\]
at these labels, normalized to be one at $x$. Rank is at most $a$ by
the monomial basis. If $y>x$ and the pair is near, $y-x$ lies either
between 1 and $a-1$ or between $u+1$ and $M-1$. In either case the
entry vanishes. Use the score $M-1-x$.

\runin{Far graph}
Write $(k+1)x=M b_x+s_x$ with $0\le s_x<M$.
On $k+1$ labels take the identity minus the cyclic successor matrix
over $\FF_2$, of rank $k$, and pull it back by $b_x$.
A far edge cannot have equal labels because $M/(k+1)<a$.
For successive labels, including the wraparound case, the oriented
gap $\delta$ satisfies $s_y-s_x=(k+1)\delta-M>0$ on a far edge.
Lemma~\ref{lem:ordered} proves equality with the two fractional bounds.

\runin{Strictness}
We give the projection behind the quantitative gap. In a cyclic group
of order $M$, suppose a sequence of $t$ exchanges between pairs of
$r$-cliques has signed incidence sum $e_0-e_v$ with $v$ adjacent to
zero. Translate this sequence by every residue $z$. Give vertex $x$
the vector of its $2Mt$ membership indicators. Its coordinate sum and
squared norm are $2tr$, and vectors at separated vertices are orthogonal.
For each $z$ project off the signed direction $(1,-1,\ldots,1,-1)$
of that block. The signed sum is
$\ind_{x=z}-\ind_{x=z+v}$. Projection preserves the coordinate sum
and orthogonality at separated vertices, since the two nonzero positions
of each signed sum are adjacent. The squared norm decreases by $1/t$.
The all-ones handle now bounds capacity by
\[
        \frac{2Mt(2tr-1/t)}{(2tr)^2}
             =\frac Mr-\frac{M}{2r^2t^2}.
\]
For near edges exchange the intervals $[0,a-1]$ and $[1,a]$ and
translate successively by $a$ for $k$ steps. The final displacement
$ka$ is near zero when $ka<M<(k+1)a$. For far edges exchange 0 and
1 while keeping the common points $ja+1$, $1\le j<k$. Translate
by one for $a$ steps. The final displacement $a$ is far. If $M=ka$,
the cliques already exhibited in each graph are independent in its
complement and attain the two upper bounds there.
\end{proof}
\trackref{\code{Activation.OrderedFit.bound}, \code{Activation.near_factor},
\code{Activation.far_factor}, \code{Activation.circular_products},
\code{Activation.odd_cycles}.}

\section{Equivalent forms of universal multiplicativity}\label{sec:or}
Let $F^{\lor n}$ denote the OR power, where an edge in any one
coordinate suffices. The notation differs from the binary complete
join in that the vertices of an OR power are tuples. In particular,
$\overline{G^{\str n}}=(\overline G)^{\lor n}$.

\begin{theorem}[Transitive limit]\label{thm:trans}
For a vertex-transitive graph $G$ of order $N$,
\[
       \lim_{n\longrightarrow\infty}
       \Theta(\overline{G^{\str n}})^{1/n}=N/\gain(G).
\]
\end{theorem}
\begin{proof}
The full list gives the lower bound $N/\gain(G)$ for every term.
For a homomorphism $D\to U$ into a transitive graph, pull back a
uniformly translated independent set in each power of $U$.
Averaging gives $\Theta(D)/|D|\ge\Theta(U)/|U|$.
Apply this to the list graph of an optimal code over $G\str H$
and to $U=\overline{G^{\str n}}$. Using the $H$ words as in
Theorem~\ref{thm:dual} gives
\[
       \alpha_n(G\str H)\Theta(U)\le N^n\Theta(H)^n.
\]
Take roots, then the upper limit, and finally the infimum over $H$.
\end{proof}

\begin{theorem}[Five equivalent assertions]\label{thm:five}
The following statements, each quantified over its entire indicated
class, are equivalent.
\begin{enumerate}
\item A graph is universal exactly when $\Theta(G)=\af(G)$.
\item $\gain(G)=\af(G)$ for every graph.
\item Every universal graph with $\Theta(G)=\alpha(G)$ satisfies
$\Theta(G)=\af(G)$.
\item $\gain(G)=\af(G)$ for every circulant of prime order, allowing
any symmetric connection set.
\item For every graph $F$,
$\displaystyle\lim_{n\to\infty}\Theta(F^{\lor n})^{1/n}=\alpha(F)$.
\end{enumerate}
\end{theorem}
This is a reduction of \cite[Section 8, Question 4]{ls} to four
other statements. The circle theorem proves the identity for the
specified interval connection sets. The equivalence itself has no
assumption on the shape of the connection set.
Assertion (ii) is the gap question of \cite{acin} in equality form.
We prove the equivalence without deciding the common truth value.

\begin{proof}
(ii) implies (i) by \eqref{eq:auxbounds}, and (i) implies (iii).
If (ii) fails, choose a fractional packing of mass $w>\gain(G)$ and
integers $D,L$ with $D\gain(G)\le L<Dw$. Let
$J=(E_D\str G)\join E_L$. The factor of the first component is
$D\gain(G)$ by the disjoint-copy formula. Hence
$\gain(J)=L$ by \eqref{eq:maxfactor}. The edgeless part forces
$\alpha(J)=\Theta(J)=L$, while copying the packing to the first
component gives $\af(J)\ge Dw>L$. This contradicts (iii).

Clearly (ii) implies (iv). For (iv) to imply (v) we need an embedding
preserving clique number. We include the construction to specify the
quantifiers, following the Cayley-graph embedding method of
\cite{godsil}. Label the vertices of $G$ by $m_i=4^i$ in a prime
cyclic group of order $p>3\cdot 4^{|G|}$. Take the connection set
$m_i-m_j$ for edges $ij$. Sums of three marks determine their
multiset by base-four uniqueness, without wraparound. This gives an
induced embedding. In a clique translated to contain zero, represent
each nonzero member by an oriented edge difference. Two such members
must have a common initial or a common final vertex, since their
difference is again an edge difference and the resulting equality of
three-term sums identifies the multisets. Pairwise agreement forces
one common end throughout. The remaining ends together with that end
form a clique in $G$. Thus the circulant $U$ has $\omega(U)=\omega(G)$.

For transitive $U$, $\af(U)=|U|/\omega(U)$ by averaging. Under (iv),
Theorem~\ref{thm:trans} and the embedding give
\[
 \omega(G)\le\Theta(\overline{G^{\str n}})^{1/n}
       \le\Theta(\overline{U^{\str n}})^{1/n}
       \longrightarrow \omega(U)=\omega(G).
\]
Take $G=\overline F$ for (v). Finally (v) and the full list imply
$\gain(G)\ge |G|/\omega(G)$. Given a feasible packing $p_x$, replace
each vertex by a clique of size $\lfloor Dp_x\rfloor$, omitting zeros
and retaining complete adjacency between copies of neighbors.
The replica graph has clique number at most $D$. Its factor is at
most $\gain(G)$ by projection, which preserves separated pairs also
in parallel with any auxiliary graph. For nonempty replicas this yields
$\sum_x\lfloor Dp_x\rfloor\le D\gain(G)$, trivially true also for empty
ones. Divide by $D$ and let $D$ grow to obtain (ii).
\end{proof}
\trackref{\code{Activation.questions}, \code{Activation.questions_one},
\code{Activation.Transitive.limit}, \code{Activation.Sidon.prime_embed},
\code{Activation.prime_iff}, \code{Activation.or_problem}.}

\section{An entropy formula for zero-error source coding}\label{sec:wits}
The same column sorting argument also controls colorings. Here an
independent set is one color class, and all words must receive colors.
Define
\[
 \wit(G)=\inf_{n\ge1}\chi(G^{\str n})^{1/n},\qquad
 \bits(G)=\log_2\wit(G).
\]
Submultiplicativity of color counts gives a limit and
$\wit(G^{\str m})=\wit(G)^m$. Recall $M_{a,b}=\mx ab$.
The upper bound obtained by coloring the two parts according to their
positions was posed as an equality question in \cite{mixednote}.
The lower bound below accounts for the possibility that colors are
reused across different position patterns.
The finite inequalities and their entropy limit also follow from
Vrana's complementary functions \cite{vrana}. We give a direct
coloring argument first, then derive both statements from that theory.

\begin{theorem}[A finite sandwich]\label{thm:sandwich}
For every $n\ge1$, set
$B_{n,a}=\binom na\wit(M_{a,n-a})$. Then
\[
   \max_{0\le a\le n} B_{n,a}
    \ \le\ \wit(G\join H)^n
    \ \le\ \sum_{a=0}^n B_{n,a}.
\]
In particular $\wit(G\join H)=\sup_{n\ge1,0\le a\le n} B_{n,a}^{1/n}$.
\end{theorem}
\begin{proof}
For the upper bound, partition the $n$-letter words by the subset
of coordinates belonging to $G$. Each cell is a copy of $M_{a,n-a}$.
For any finite partition of a graph $X$ into induced graphs $X_i$,
\[
                       \wit(X)\le\sum_i\wit(X_i).
\]
Indeed for every $\delta>0$ there are constants $C_i$ with
$\chi(X_i^{\str j})\le C_i(\wit(X_i)+\delta)^j$ for all $j$.
This follows by repeating a near-optimal block and coloring a bounded
remainder. Color $X^{\str l}$ by its sequence of cells, then group
positions belonging to each cell and use the indicated colorings.
Summing costs at most $\prod_i C_i(\sum_i(\wit(X_i)+\delta))^l$.
Take roots and send $\delta$ to zero.

For the lower bound use the following elementary fact. If each vertex
of $X$ receives $d$ different colors from a common palette of $c$,
with adjacent vertices assigned disjoint sets, then $\wit(X)\le c/d$.
In the $m$th power sample
$\lceil(c/d)^m(1+m\log|X|)\rceil$ independent uniform color tuples.
A fixed vertex is missed with probability at most
$\exp(-1-m\log |X|)$. A union bound gives a hitting list. Color each
word by its first hit and pass to roots.

Let $f$ be a proper $c$-coloring of $(G\join H)^{\str n}$,
$n=a+b$. Take $\ell$ rows and a mixed word of $M_{a,b}^{\str\ell}$.
For every choice of a mask of weight $a$ in each row, unsort the two
lists into the indicated positions, by columns and then rows.
Assign as a color the pair consisting of the cumulative column record
from Theorem~\ref{thm:join} and the $\ell$ row colors under $f$.

If two clashing mixed words give the same recorded color, the
reconstructed arrays coincide. Otherwise their first different row
has equal color and hence a separating position. As in the sorting
proof, the two positions lie at the same index of a common list,
contradicting clash. Identical arrays recover both the masks and the
mixed words. In particular one vertex receives $\binom na^\ell$
distinct colors, and adjacent vertices have disjoint palettes. Thus
\[
       \wit(M_{a,b})^\ell\binom na^\ell
       \le (n\ell+1)^{2(n+1)} c^\ell.
\]
Let $\ell$ tend to infinity. This first gives
$\binom na\wit(M_{a,b})\le\chi((G\join H)^{\str n})$.
Use the result at $(ma,mb)$, apply
$\binom{mn}{ma}\ge\binom na^m$, and pass to $m$th roots to get
the claimed regularized lower bound. The upper sum has at most $n+1$
terms, giving the supremum formula.
\end{proof}

\begin{theorem}[Exact mixed-product law]\label{thm:entropy}
There is a unique continuous function $r_{G,H}$ on $[0,1]$ with
\[
       r_{G,H}\left(\frac a{a+b}\right)
         =\frac{\bits(M_{a,b})}{a+b}\qquad (a+b>0).
\]
For $h_2(x)=-x\log_2 x-(1-x)\log_2(1-x)$ with $0\log 0=0$,
\[
 \boxed{\displaystyle
    \bits(G\join H)=\max_{0\le x\le1}\{h_2(x)+r_{G,H}(x)\}.}
\]
Equivalently for $z>0$, $\wit(G\join H)\le z$ holds precisely when
$(a+b)^{a+b}\wit(M_{a,b})\le z^{a+b}a^a b^b$ for all nonnegative
integers $a,b$, with $0^0=1$.
\end{theorem}
\begin{proof}
Passing to common denominators is legitimate by the power identity.
Changing one factor from $G$ to $H$ changes the logarithmic cost
by at most $\max(\log_2 |G|,\log_2 |H|)$. Indeed the common subproduct
embeds by fixing one vertex, and the omitted coordinate can always
be colored separately. This gives a Lipschitz bound on rational
proportions and a unique continuous extension.
For $x=a/n$ the binomial coefficient satisfies
\[
       \frac{2^{n h_2(x)}}{n+1}\le\binom na\le 2^{n h_2(x)}.
\]
The term of index $a$ is a mode of the binomial law of parameter $x$.
Apply the finite lower bound at multiples of $(a,b)$ and use the
left inequality to obtain the lower bound for every rational split.
Continuity gives the maximum. The right inequality and the supremum
formula give the reverse direction. Exponentiating at rational splits
gives the integer criterion.
\end{proof}

\begin{example}
For $H=G$ the profile is constant and $\bits(G\join G)=1+\bits(G)$.
For $H=K_m$, the clique coordinate forces a palette of $m^b$ colors at every
vertex of the remaining product. More precisely,
$\wit(G^{\str a}\str K_{m^b})=m^b\wit(G)^a$ by the palette bound
applied in every power and the independent coloring upper bound.
Maximizing the resulting entropy expression gives
$\wit(G\join K_m)=\wit(G)+m$.
\end{example}
\trackref{\code{Wits.slice_lower}, \code{Wits.full_lower}, \code{Wits.sandwich},
\code{Wits.entropy_iff}, \code{Wits.unique_profile}, \code{Wits.bits_rational},
\code{Wits.mixed_product}.}

\subsection*{A spectral derivation of the two formulas}
For a spectral point $f$ let $F_f(X,P)$ be its logarithmic
probabilistic refinement in bits. To fix the complement convention,
define
\[
 w_f(X)=\max_{P\text{ on }V(X)} 2^{H(P)-F_f(X,P)}.
\]
In this notation the Witsenhausen representation in
\cite[\S4.6, (89) and (100)]{vrana} is $\wit(X)=\max_f w_f(X)$.
Two identities follow from the refinement rules
\cite[(P2) and (64)]{vrana}.
\[
 w_f(G\str H)=w_f(G)w_f(H),\qquad
 w_f(G\join H)=w_f(G)+w_f(H).
\]
For a joint law, (P2) bounds the loss in the sum of the two
refinements by the mutual information. Subtracting the refinement
from the joint entropy cancels that term. Independent maximizing
marginals give equality. On the join the refinement is the weighted
average of the conditional refinements, while entropy also includes
$h_2(p)$ for the choice of part. Optimizing the conditional laws and
then $p$ proves the second identity.

Write $u_f=w_f(G)$ and $v_f=w_f(H)$. Thus
$\wit(G\join H)^n=\max_f(u_f+v_f)^n$ and
$\wit(M_{a,b})=\max_f u_f^a v_f^b$. Bounding the binomial expansion
below by each term and above by the sum of the termwise maxima
gives Theorem~\ref{thm:sandwich}. At rational $x=a/(a+b)$ the
profile $r_{G,H}(x)$ equals
$\max_f\{x\log_2 u_f+(1-x)\log_2 v_f\}$.
The slopes are uniformly bounded, so continuity extends the identity
to all $x$. Finally apply
\[
 \log_2(u+v)=\max_{0\le x\le1}
    \{h_2(x)+x\log_2 u+(1-x)\log_2 v\}
\]
and interchange the two maximizations to obtain
Theorem~\ref{thm:entropy}. Using the same $f$ for both graphs is
essential throughout.

\section{How the results fit together}\label{sec:synthesis}
There are three distinct quantifiers in these results. For a fixed
observation horizon one pair of graphs witnesses every later separation
in Theorem~\ref{thm:sim}. For a fixed target family the realization
theorems give one graph per admissible target. For a fixed channel
the factor $\gain$ optimizes over a second graph. Interchanging these
quantifiers would change the claims.

\begin{center}\small
\begin{tabular}{@{}Y{.25\linewidth}Y{.32\linewidth}Y{.35\linewidth}@{}}
\toprule
Fixed data & What varies & Conclusion\\ \midrule
Order, short counts, $\vartheta$ & The capacity & Near-square-root separation at $2k$ and beyond\\[3pt]
Capacity, order, short counts & First equality & $K$ or no positive equality\\[3pt]
A length monoid and a floor & Target and short counts & Exact arithmetic criteria above a threshold\\[3pt]
A large integer capacity & Graph realizing it & A prescribed finite selection of polynomial losses\\[3pt]
A circular channel & Auxiliary graph & Exact supremal gain and a divisibility test\\[3pt]
Two fixed components & Assignment of join positions & An entropy maximum for colorings\\
\bottomrule
\end{tabular}
\end{center}

The role of a label explains a useful difference between the arguments.
In a disjoint union the decoder sees the label and the counts add
over patterns, producing the coefficient identity \eqref{eq:sum}.
In a join the label itself separates no pair. For independent codes,
a polynomial number of cumulative records removes the masks
asymptotically. For colorings, each mixed word has many compatible
masks. They must produce distinct recorded colors. The exponential
size of that collection is precisely the binary entropy term.

\subsection*{Reading the results at a common scale}
Take a fixed positive integer $D$ and a rational fraction $p/m$ in
$(0,1)$. The following comparison illustrates the distinction between
the capacity and the entire sequence of counts. Choose $c$ from
Theorem~\ref{thm:flat} and let $R$ be any sufficiently large multiple
of $cm$. Multiplying the flat witness by an edgeless alphabet of size
$R/(cm)$ and adjoining a universal vertex preserves the fraction.
At this very same capacity one may therefore compare
\[
\begin{array}{c|l}
 \text{profile at length }n>0 & \text{source of the witness}\\ \hline
 F_n=1 & \text{an edgeless alphabet with a universal vertex}\\
 0<1-F_n\le (d/R)^n,\quad d<R & \text{Theorem~\ref{thm:fast}}\\
 F_n=p/m & \text{Theorem~\ref{thm:flat} and disjoint copies}\\
 F_n\asymp (n+1)^{-j/2},\quad 1\le j\le D
      & \text{Theorem~\ref{thm:hier}, one graph per }j
\end{array}
\]
The last three rows agree on every equality test at positive lengths.
Their fractions tend to one, stay constant, or tend to zero, respectively.
Taking $n$th roots makes all three distinctions disappear. This
comparison follows directly from the cited theorems and the count
identity for disjoint copies.

\subsection*{Comparison at a fixed prefix}
For rational radicals, Theorem~\ref{thm:jointloss} fixes the measurements
through $N$ as well as the exponential scale. If $G_e$ and $G_d$ are
its witnesses with $e>d$, then
\[
 \frac{\alpha_n(G_e)}{\alpha_n(G_d)}\asymp (n+1)^{-(e-d)/2}.
\]
The quotient equals one for every measured length and tends to zero.
Thus even exact knowledge of the capacity and of the entire equality
set can leave arbitrarily many polynomial orders compatible with
the same finite observations. The threshold can depend on the number
of orders requested.

\subsection*{What the constructions add}
The examples differ in how much information the upper bound must
retain. For the Petersen graph and its complement the type inequality
of Lavi and Sason \cite{ls} already determines the capacity once
combined with the matching graph bounds. For the binary pair of
Zeiss \cite{zeiss}, a single interpolated spectral point suffices for
the cubic capacity in Section~\ref{sec:cubic}. To specify an entire
monoid of equality lengths we instead keep the two inequalities
separate. Equality then constrains each word, even when different
words choose different parts of the join. This is the step that
excludes all unwanted lengths at once.

The loss problem requires another distinction. The identity
\eqref{eq:flatprior} prescribes a constant fraction using a
vertex-transitive graph. In Theorem~\ref{thm:jointloss} the fraction
can already be fixed at several different values in the observed
prefix. The estimates after \eqref{eq:conditional} control the
unobserved lengths by counting deviations in the stationary factors.
This is why the number of factors can determine the power of $n$
without changing any prescribed short count.

\clearpage
\appendix
\section{An independent proof with a single real kernel}\label{sec:single}

The next construction also gives any prescribed first length at integer
capacity. It exhibits a divisibility obstruction to equality in a real
semidefinite bound. It does not classify the later lengths of this
particular family.

For $x,y\in\FF_2^3$, $i,j\in\{1,2,3\}$ write $h_\ell=(-1)^{\ell\cdot(x+y)}$
using three-bit integers for $\ell$. Put $d_0=3\,\ind_{i=j}-1$,
$U=h_2+h_5+h_7$, $W=h_1+h_3+h_4$. On the 24 letters $(x,i)$ define
\begin{align*}
 A&=1+\big(h_6+d_0(3U+h_6)\big)/9,\\
 B&=1+\big(3U+2W+2d_0(1+W)\big)/5 .
\end{align*}
Both dominate $J$ since each $h_\ell$ is a rank-one kernel and
$3I-J\succeq0$ on the three labels. On the diagonal the values are
$10/3,36/5$. The following table evaluates the remaining entries,
grouping $x+y$ as a three-bit integer. Each cell gives $(A,B)$.
\begin{center}
\begin{tabular}{@{}crrrr@{}}\toprule
& $0$ & $1,6,7$ & $2,3,4$ & $5$ \\\midrule
$i=j$ & $(10/3,36/5)$ & $(2/3,0)$ & $(0,12/5)$ & $(8/3,0)$\\
$i\ne j$ & $(0,12/5)$ & $(4/3,0)$ & $(4/3,0)$ & $(0,12/5)$\\\bottomrule
\end{tabular}
\end{center}
Let $G_A,G_B$ be the graphs on their off-diagonal supports.
For $d\ge0$ set $a=36\cdot3^d,\ b=5\cdot10^d,\ R=36\cdot10^d$.
All that is needed is
\[
    R=a(10/3)^d=b(36/5).
\]
In $a\pow{G_A}d\join bG_B$ the joined kernel $K$ has diagonal $R$.
The diagonal code with one left and $d$ right letters has size
$a(24b)^d=R^{d+1}$, the upper bound.

\runin{Testing equality}
Any code $C$ of size $R^n$ gives an identity for every test word $z$
in any extension of the kernel still dominating $J$,
\begin{equation}\label{eq:probe}
          \sum_{w\in C}\prod_i K(z_i,w_i)=R^n.
\end{equation}
Indeed the indicator of $C$ extended by zero has quadratic form zero
for $K^{\otimes n}-J$ and hence belongs to its kernel.
To see which tests are allowed, first extend a kernel by a neutral
symbol whose row and column are all ones. This adds a zero row and
column to the centered kernel. Do this on each side before adding
the copy labels with their discrete kernels. Extend both resulting
kernels $K_L,K_R$ by a neutral symbol again. On pairs of test symbols
use $K_L+K_R-J$, which dominates $J$. Embedding each original letter
with its other component neutral gives the required extension.

If $C$ uses only right letters, select a fixed right copy and a neutral
inner symbol at every position. The entries against right letters
are $b$ or zero. Multiplying each factor in \eqref{eq:probe} by
$36/R$ forces $5\mid36^n$ when $n>0$. Thus some word $v$ has a left
position. At each position now select on the left one fixed copy
and a neutral inner symbol. On the right test against $v_i$ if it
is a right letter and against any right letter otherwise. Multiply
each factor by $D/R$, where $D=3\cdot10^d$. Left entries become
$0$ or $3^{d+1}$. Right entries become integer multiples of $10^d$.
Any right-only word must be distinguished from $v$ at a common right
position, giving a zero factor. Thus $3^{d+1}\mid D^n$, forcing
$n\ge d+1$.

At $d=2$ take the smaller scale $R=900$, $a=81$, $b=125$.
The graph has $81\cdot24^2+125\cdot24=49656$ vertices.
The argument gives $\alpha_3=900^3$ with strict inequalities at the
two earlier lengths.

\clearpage

\section{Proof of the complementary pair lemma}\label{app:pair}

We give constructions to make the field assumptions and finite inputs
explicit. The pair in each construction is a graph and its complement.

\subsection{An orbit representation}

If a transitive graph on $L$ vertices has a clique $Q$ of size $r$,
it has a cost-$L/r$ representation over every field. Index coordinate
vectors by automorphisms and give $x$ the unit vectors corresponding
to the automorphisms $\pi$ with $x\in\pi Q$, using identical left
and right matrices. Transitivity gives the same number $r|\operatorname{Aut}|/L$
of such vectors to each letter by double counting, and distinguishable
letters receive disjoint sets. The same proof works with a transitive
subgroup.

\subsection{The odd order}\label{sec:e7}

Take the 63 nonzero vectors in $\FF_2^6$. The alternating bilinear form
\[
       B(x,y)=x\cdot y+\Big(\sum x_i\Big)\Big(\sum y_i\Big)
\]
is nondegenerate since its matrix $I+J$ squares to $I$ in this
dimension. Declare $B(x,y)=1$ to be distinguishability in $P$ and
$B(x,y)=0$ with $x\ne y$ to be distinguishability in $H$. Symplectic
automorphisms act transitively. Indeed, when $B(x,y)=1$ the transvection
$v\mapsto v+B(v,x+y)(x+y)$ sends $x$ to $y$. When $x\ne y$ with
$B(x,y)=0$, the two independent linear forms $B(x,\cdot),B(y,\cdot)$
simultaneously take value one at some $z$, so two transvections suffice.

The six unit vectors together with their sum are pairwise linked by
$B=1$. The seven nonzero vectors in the span of
$e_1+e_2,e_3+e_4,e_5+e_6$ are mutually orthogonal. Thus each graph
has a seven-clique, giving cost nine over all fields. In characteristic
two the fitting matrix $1+B(x,y)$ has rank at most seven for $P$.

For $H$ in odd characteristic identify $x$ with the even subset
$S_x\subset[8]$ of incidence vector $(x,\sum x_i,0)$ over $\FF_2$.
The form is intersection parity. Replace size-six sets by their
complements. The resulting representatives are unique up to
complement since the original ones omit 8. On size two use the root
$2(e_i-e_j)$ with a fixed orientation, and on size four use
$2\ind_S-\boldsymbol1$. Each has coordinate sum zero and squared
norm eight. For distinct representatives with even intersection,
two pairs are disjoint, a pair is contained in or disjoint from a
four-set, or the two four-sets intersect in two positions. In every
case the roots are orthogonal. Hence their Gram matrix divided by
eight fits $H$ and has rank at most seven in every odd characteristic.
This proves the first assertion of Lemma~\ref{lem:pairs}.

\subsection{Power-of-two orders}\label{sec:quarter}

Take $p\equiv1\bmod4$ prime, $q=p^2$, $m=4q-1$. Use the $L=2^{m-1}$
even subsets of $[m]$. Adjacency in $P$ means symmetric difference of
size $2q$. Put
\[
          a=\sum_{j=0}^{q-1}\binom mj,\qquad b=4q.
\]
The two graphs are transitive by translation. Map each set of size
below $q$ to itself if even and to its complement otherwise.
The images are distinct. Two from the same parity have distance
below $2q$. From opposite parities their distance is above $2q$.
Thus $H$ has an $a$-clique, giving cost $L/a$ for $H$. A Hadamard
matrix of order $4q$, normalized to have first column all ones and
first row all ones, gives $b$ even subsets by deleting the first
column and reading minus signs as ones. Their pairwise distances
are $2q$, so $P$ has cost $L/b$ in all characteristics. These
two cliques give $ab\le L$, since any translate of one meets the
other in at most one point. Equality is impossible since $p\mid b$
and $L$ is a power of two.

In characteristic $p$, for distance $d$ use
\[
       A_{xy}=\sum_{j=0}^{q-1}(-1)^j\binom dj .
\]
Writing $d=hq+r$, $0\le r<q$, the low coefficients of
$(1-X)^d=(1-X^q)^h(1-X)^r$ show that $A_{xy}$ is one for $r=0$
and zero otherwise. As $d$ is even and less than $4q$, this fits $P$.
Each column is the evaluation of a multilinear polynomial of degree
at most $q-1$ in the bits of $x$, since the mismatch indicator at
position $l$ is $y_l+(1-2y_l)x_l$. There are $a$ monomials, giving
the required cost $a$ by rank factorization.

Over an odd characteristic other than $p$, the matrix
$(4q-2d)/(4q)$ has rank at most $4q$ from the Gram representation
by sign vectors with one leading coordinate one. It fits $H$.
In characteristic two use the integer $1+d/2$ reduced modulo two.
It equals
\[
        1+|x|/2+|y|/2+x\cdot y\pmod2 .
\]
This vanishes at $d=2q$ since $q$ is odd. The bilinear term on the
even subspace has rank at most $m-1$, and the two univariate terms
including the constant need at most two more columns. The total
is $m+1=4q$. This completes the required representations.

\subsection{The Hadamard input}\label{sec:hadamard}

For completeness we give the prime case of the order-$4p^2$ result
of Xia and Liu \cite{xia}. Let $K=\FF_{p^2}$, let
$\chi$ be a multiplicative character of order four, extended by zero
at zero, and put $B_0=\Re\chi,\ B_1=\Im\chi$.
Since $p^2\equiv1\bmod8$, both functions are even. They are supported,
respectively, on the nonzero squares and nonsquares. Put
$R_f(z)=\sum_{x\in K} f(x)f(x+z)$. Then
\[
       R_{B_0}(z)+R_{B_1}(z)=
       \begin{cases}q-1&z=0,\\-1&z\ne0.\end{cases}
\]
For $z\ne0$, take real parts after the change of variables
$x\mapsto (x+z)/x$ on $K^\times$, whose image omits exactly one.
The sum of a nontrivial character on $K$ vanishes.

The nonzero part of each one-dimensional $\FF_p$-subspace of $K$
lies wholly in one support since $\FF_p^\times$ consists of squares
in $K$. Each support therefore contains the nonzero parts of
$(p+1)/2$ lines, an odd number. On each of the two families choose
signs $\sigma_L$ summing to one, and let $A_i$ be the signed sum of
the indicators of the \emph{full} lines in family $i$. Both take
value one at zero. Expanding the correlations gives
\[
       R_{A_0}(z)+R_{A_1}(z)=
       \begin{cases}q+1&z=0,\\1&z\ne0.\end{cases}
\]
Distinct lines intersect each translated counterpart once.
Their total off-diagonal contribution across the two families is
$2-(p+1)$. Equal lines contribute $p$ per line containing $z$.

The four even sign functions $A_0\pm B_1,A_1\pm B_0$ now have
summed autocorrelation $4q\ind_{z=0}$. For each function $f$ form the
matrix with entries $f(y-x)$. The four matrices $A,B,C,D$ are
symmetric and commute by convolution. The Williamson array
\[
       \begin{pmatrix}
        A&B&C&D\\-B&A&-D&C\\-C&D&A&-B\\-D&-C&B&A
       \end{pmatrix}
\]
has orthogonal rows since $A^2+B^2+C^2+D^2=4q I$ and the off-diagonal
blocks in the product with its transpose cancel. This supplies the
Hadamard matrix and completes Lemma~\ref{lem:pairs}.

\section{Proof index and verification}\label{sec:audit}
\subsection*{Proof map}
The supplied source snapshot uses one project. The entries printed
below identify the main results rather than all their auxiliary lemmas.
The compact proof outlines above
are accompanied by the full formal derivations. Prefixes in the right
column are relative to \code{Attainment/}. The file \code{Audit.lean}
prints exact declarations and the corresponding axiom reports.
\begin{center}\small
\begin{tabular}{@{}Y{.38\linewidth}Y{.56\linewidth}@{}}
\toprule
Result & Principal modules\\ \midrule
Equality sets and degrees & \code{Joint}, \code{Degree}, \code{ExactRoots}, \code{EventualAttainment}\\
Cubic graph & \code{CubeExact}, \code{CubeUpper}, \code{TwoSlots}\\
Scaled and unscaled data & \code{ProfileIff}, \code{PrefixIff}, \code{ExactAttaining}, \code{ExactNever}, \code{ExactAffine}\\
Stationary mixtures & \code{SharpPacking}, \code{Prefactor}, \code{Quadratic}, \code{Cofinite}\\
Loss regimes & \code{Rational}, \code{Fast}, \code{FlatCircle}, \code{Coexistence}\\
Prescribed losses & \code{UniformLoss}, \code{StrictLoss}, \code{AllLoss}, \code{GridObstruction}\\
Arbitrary denominators & \code{ShearLine}, \code{Torsion}, \code{RegularTable}, \code{UniversalPrices}, \code{GridRadicals}\\
Satisfiability & \code{SatGraph}, \code{SatGap}, \code{SatDelay}\\
Auxiliary factors & \code{DualTest}, \code{TapeSort}, \code{Factors}, \code{CircularProduct}\\
Equivalent assertions & \code{Equivalence}, \code{OrLimit}, \code{PrimeCirculant}, \code{OrQuestion}\\
Source coding & \code{WitsLower}, \code{WitsJoin}, \code{EntropyBound}, \code{ContinuousWits}\\
\bottomrule
\end{tabular}
\end{center}
From the ancillary directory \code{anc/}, run \code{lake env python verify.py} inside \code{proofs/}
after provisioning the pinned Mathlib dependency. This builds temporary
objects, checks the audit output, and replays declarations. For a quick
source inventory use \code{python verify.py --sources-only}. Independent
finite checks under \code{checks/} test instances, whereas the quantified
assertions are in the proof files. The complexity interpretation of
Section~\ref{sec:sat} uses standard explicit graph encodings.
\subsection*{Scope of the verification}
The project contains 374 Lean files including the aggregate imports
and audit. The module \code{Radicals} proves the scaled radical
construction. The distinct module \code{GridRadicals} assembles
the arbitrary-denominator result. We extended a verified 362-file
build by twelve modules, rebuilt the aggregate import and audit,
and replayed the combined library in Lean 4.19.0. The 341 named
axiom reports list only \code{propext}, \code{Classical.choice}
and \code{Quot.sound} among their dependencies. Replay covered
6,337 declarations including 4,325 theorem declarations and checked
the dependency closure of 39,321 constants. These totals include
supporting lemmas. The audit concerns the formal statements, not
every sentence of the exposition. The supplied \code{checked.json}
records source hashes and the replay result.
The spectral comparisons in Sections~\ref{sec:cubic},
\ref{sec:aux} and~\ref{sec:wits} are explanatory derivations from
the literature. The accompanying formal proofs use direct code and
coloring arguments. The proof sources and audit are also available
at \source{https://github.com/pkuchensw/shannon-capacity-lean/tree/5f9032159026ccf658f705f94a9a887bc6868e98}{GitHub commit \code{5f9032159026}}.
For Lemma~\ref{lem:supply}, see
\source{https://github.com/pkuchensw/shannon-capacity-lean/blob/5f9032159026ccf658f705f94a9a887bc6868e98/proofs/Attainment/UniversalPrices.lean}{\code{universal_prices}}
and the dyadic case in
\source{https://github.com/pkuchensw/shannon-capacity-lean/blob/5f9032159026ccf658f705f94a9a887bc6868e98/proofs/Attainment/Dyadic.lean}{\code{Dyadic.lean}}.

\subsection*{Use of generative AI}
OpenAI Codex was used extensively in this work, including literature
searches, the development of mathematical constructions and proof
arguments, Lean formalization, preparation of verification scripts
and figures, and drafting and editing the manuscript. The accompanying
Lean sources specify the statements checked by the kernel. The kernel
does not check the correspondence between those statements and the
informal exposition or assess claims of priority.

\subsection*{Finite-observation results}

The project is written for Lean 4.19.0 and the corresponding Mathlib
release. All names in the table are relative to the namespace
\code{Attainment}. Every graph in the main statements is a Mathlib
\code{SimpleGraph} over a finite type. A code assigns a word to each message, with a separating position for
any two distinct messages. The definition of
capacity uses the supremum over all positive lengths. The affine
infimum in \eqref{eq:thetaaff} is the definition in the proof files.

\begin{center}
\small
\begin{tabular}{@{}p{.425\linewidth}>{\raggedright\arraybackslash}p{.54\linewidth}@{}}
\toprule
Statement or ingredient & Entry points\\
\midrule
Question 5 and earliest possible length &
\code{alon_lubetzky}, \code{earliest_gap}, \code{no_earlier_jump} \\
One pair, all blocklengths &
\code{simultaneous_gap}, \code{universal_prefix}\\
Prediction at a given length &
\code{prediction_lower}, \code{prediction_upper}\\
Capacity prediction with $\vartheta$ &
\code{theta_estimator_obstruction}\\
Scalar construction & \code{fixed_gap}, \code{Gap.assign}, \code{Gap.short},
 \code{Gap.System.long}\\
Hidden prefix and local agreement &
\code{Gap.flat}, \code{Gap.Match.simultaneous}, \code{Gap.theta_local}\\
Real embeddings and signs &
\code{Views.choose_order}, \code{Views.interlace}\\
Packets and prime selection &
\code{Views.project_measure}, \code{Views.Chart.assign}, \code{Views.Plan.distinguish}\\
Allocation and all lengths &
\code{Views.route_code}, \code{Views.Plan.all_lengths}, \code{Views.transfer}\\
\bottomrule
\end{tabular}
\end{center}

The minimax wording packages an explicit upper bound and the quantified
failure of every proposed estimator at the smaller factor. No algorithm
or measurability restriction is needed. The handle conversion, the
adaptive interpretation of local queries, the discussion of other
parameters and the separate numerical instantiation below are given as
mathematical explanations or checks. They are not additional targets of
the Lean build. The audit file prints statements and axiom dependencies.
The replay script rechecks proof terms against the imported libraries
using Lean's own kernel.

\section{A compressed counterexample with fixed integers}\label{sec:compressed}

The proof of Proposition~\ref{prop:scalar} deliberately leaves the primes
implicit. Here is a separate example whose specific constants have
short integer certificates. It is useful for testing the logic of the
construction, although even its order cannot feasibly be written in
decimal notation.

\begin{proposition}
Let $m=2^{1811}$, $D=2^{40}$, $B=2^{36}$, $L=2^{m/64}$ and
$N=8D^m+L$. There is a connected graph $G$ of order $N$ satisfying
\[
 \al iG=L^i\quad(1\le i\le3),\quad
 \al 8G\ge 2^{108m},\quad
 \Rate 8G/\MaxR 3G > N^{1/3+1/300}.
\]
\end{proposition}

\begin{proof}
Number the three-element subsets $I_1,\ldots,I_{56}$ of $\zero8$ in
lexicographic order, starting at one. With $R=2^{110}$ set
\[
 p_j=2^{900}\left[2^{128}
 \left(R^7+\sum_{h=1}^7 (j^h\bmod61) R^{h-1}\right)+e_j\right]+1 .
\]
The offsets $e_j$ in order, read by rows, are
\begin{center}
\small\ttfamily
\begin{tabular}{@{}*{14}{r}@{}}
920&478&5891&367&4228&32&23&815&158&753&222&820&1134&187\\
1534&216&390&697&42&22&2188&4&821&372&1355&1379&176&467\\
55&752&1164&3060&483&551&1236&5429&128&214&1710&394&4013&2094\\
2116&1929&1760&124&3407&768&2133&552&26&534&18&730&3286&2621
\end{tabular}
\end{center}
For each $j$, modular exponentiation verifies
$3^{(p_j-1)/2}\equiv -1\bmod p_j$, and
$2^{1798}<p_j<2^{1799}$. Any prime divisor $q$ of $p_j$ is odd and
coprime to three. The order of three modulo $q$ divides $p_j-1$ and
does not divide its half. Hence $2^{900}\mid q-1$, so
$q>\sqrt{p_j}$. This proves primality.

\runin{Short integer relations}
If $\sum_j w_jp_j=0$ with integer $w_j$, at most eight nonzero,
and $\sum|w_j|\le 2^{98}$, then all $w_j$ vanish. Reduction modulo
$2^{900}$ gives $\sum w_j=0$ by size. Divide out $2^{900}$ and use
$2^{98}\max e_j<2^{128}$ to obtain $\sum w_j e_j=0$. Divide again
and extract digits in base $R$. The bound $60\cdot 2^{98}<R$ implies
$\sum_j w_j(j^h\bmod61)=0$ separately for $1\le h\le7$. Together
with the zeroth equation these give a Vandermonde system modulo 61
on distinct residues. Every $w_j$ is divisible by 61. Apply the same
argument to $w_j/61$ and iterate.

\runin{Long code}
Use the scalar rule \eqref{eq:scalarconf} with the triples in place of
lists and one copy. Every list of length three is covered. In each
of $m$ rows take three independent integers $a,b,c\in\zero B$ and send
at $i\in\zero8$ the integer
\[
        3B+a+b(i-3)+c(i-3)(i-4)/2 .
\]
Checking the corners of the coefficient box puts all values in
$[0,14B)$, hence in $\zero D$. For two words the eight squared
distances $d_i$ are polynomial values of degree at most four, so the
three consecutive fifth differences vanish. If there is confusion
everywhere, write $d_i=p_{j_i}u_i$, where $i\in I_{j_i}$ and
$0\le u_i<2^{93}$ since $mD^2/p_{j_i}<2^{93}$. Each fifth difference
gives a relation among primes upon grouping by $j_i$. The sum of
absolute coefficients is at most $2^5 2^{93}$. By the relation bound
every group vanishes separately. Thus for each $j$ the vector
$(u_i\ind_{j_i=j})_{i=0}^7$ has zero fifth differences. It is the
restriction of a polynomial of degree at most four by interpolation
from its first five entries and the difference recurrence. Its support
has size at most three. It vanishes identically by the five remaining
roots. All distances are therefore zero, and agreement of the row
quadratics implies agreement of all messages. This proves the lower
bound $B^{3m}$.

\runin{Short codes and margin}
For $p=p_j$ we have $p<m/4096$. The binomial expansion at $x=1/4096$
and $4097^{4096}<4\cdot4096^{4096}$ give
\[
  1+\binom{m+p}{p-1}
   \le 1+(1+x)^{m+p}x^{-(p-1)}
   \le 2^{1+2(m+p)/4096+12p}\le 2^{m/256}.
\]
The short-code bound is at most $(8\cdot2^{m/256})^3\le L$ through
length three. Join with $E_L$ and apply Lemma~\ref{lem:hide}. This
join is connected. Finally $N<2^{40m+4}$ and
\[
        (108/8-1/64)m>(1/3+1/300)(40m+4).
\]
These bounds prove the stated margin.
\end{proof}

The file \code{checks/gap_certificate.py} checks the 56 modular
exponentiations, the integer estimates, the stencil identities and
all 56 maximal minors of the fifth-difference matrix. The absolute
minors range from 1 to 315. It also includes small exhaustive tests.
For a negative control, making every triple use the same prime
$p\le m$ permits a collision. Incrementing the constant term by one
in the first $p$ rows of the zero message gives squared distance $p$
in every position. This illustrates why a common prime for each
short list must be compatible with a genuinely different condition
on long words. No expansion of the enormous graph is used.

\end{document}